%% file: main.tex
\documentclass[11pt,letterpaper]{article}

\usepackage[margin=1in]{geometry}
\usepackage[T1]{fontenc}
\usepackage{lmodern}
\usepackage{microtype}
\usepackage{amsmath,amssymb,amsthm,mathtools}
\usepackage{booktabs}
\usepackage{array}
\usepackage{multirow}
\usepackage{enumitem}
\usepackage{needspace}
\usepackage[dvipsnames]{xcolor}
\usepackage[hypertexnames=false]{hyperref}
\usepackage[capitalise,noabbrev]{cleveref}
\usepackage{algorithm}
\usepackage[noend]{algpseudocode}
\usepackage{tikz}
\usetikzlibrary{
  arrows.meta,
  positioning,
  fit,
  calc,
  backgrounds,
  decorations.pathreplacing,
  shapes.geometric,
  matrix,
  patterns
}
\usepackage{dtrt}

\setlist{topsep=4pt, itemsep=3pt, parsep=0pt}

\hypersetup{
  pdfauthor={Lizheng Wang, Yunhao Wang, Zihan Yu, Xilin Zheng},
  colorlinks=true,
  linkcolor=blue!55!black,
  citecolor=green!45!black,
  urlcolor=blue!55!black
}

\theoremstyle{plain}

\newtheorem{theorem}{Theorem}[section]
\newtheorem{lemma}[theorem]{Lemma}

\newtheorem{stepclaim}[theorem]{Claim}

\newtheorem*{informalcriterion}{Informal theorem}
\newtheorem*{editsrestated}{\Cref{thm:edits}(b)}
\newtheorem*{payloadrestated}{\Cref{thm:payload}(a)}
\newtheorem*{profilesrestated}{\Cref{thm:payload}(b)}

\theoremstyle{definition}
\newtheorem{definition}[theorem]{Definition}

\theoremstyle{remark}
\newtheorem{remark}[theorem]{Remark}
\newtheorem*{remark*}{Remark}

\crefname{informalthm}{Informal Theorem}{Informal Theorems}
\Crefname{informalthm}{Informal Theorem}{Informal Theorems}
\crefname{informalcor}{Informal Corollary}{Informal Corollaries}
\Crefname{informalcor}{Informal Corollary}{Informal Corollaries}
\crefname{stepclaim}{Claim}{Claims}
\Crefname{stepclaim}{Claim}{Claims}

\AddToHook{env/lemma/begin}{\crefalias{theorem}{lemma}}
\AddToHook{env/definition/begin}{\crefalias{theorem}{definition}}
\AddToHook{env/remark/begin}{\crefalias{theorem}{remark}}
\AddToHook{env/stepclaim/begin}{\crefalias{theorem}{stepclaim}}

\definecolor{boxbg}{gray}{0.985}
\definecolor{boxborder}{gray}{0.68}
\newsavebox{\schemeboxsave}

\tikzset{
  stage/.style={
    draw=black!75, rounded corners=2pt, align=center, inner sep=4pt,
    minimum height=0.58cm, font=\footnotesize, line width=0.55pt
  },
  data/.style={stage, fill=blue!11},
  proc/.style={stage, fill=gray!14},
  chan/.style={stage, fill=orange!14},
  outbox/.style={stage, fill=green!14},
  focal/.style={stage, fill=yellow!28},
  warn/.style={stage, fill=red!9, draw=red!45},
  arr/.style={-{Latex[length=1.5mm,width=1.15mm]}, semithick, draw=black!80},
  darr/.style={-{Latex[length=1.5mm,width=1.15mm]}, semithick, dashed, draw=red!55!black},
  lbl/.style={font=\scriptsize, text=black!65},
  dimlbl/.style={font=\scriptsize, text=black!60, fill=white, inner sep=1pt}
}

\let\paperqed\qed
\AtBeginEnvironment{proof}{\let\qed\relax}
\AtEndEnvironment{proof}{\let\qed\paperqed}

\title{\textbf{Exact Black-Box Thresholds for\texorpdfstring{\\}{ }Edit-Resilient Pseudorandom Codes}}
\author{%
  \begin{tabular}{@{}c@{\hspace{2.5em}}c@{}}
    Lizheng Wang & Yunhao Wang \\
    Shanghai Jiao Tong University & Yale University \\[0.6em]
    Zihan Yu & Xilin Zheng \\
    Yale University & Shanghai Jiao Tong University
  \end{tabular}}
\date{}

\begin{document}
\pagenumbering{roman}
\maketitle
\thispagestyle{empty}

\input{macro}

\begin{abstract}
Pseudorandom codes (PRCs) combine error correction with codewords that are
computationally indistinguishable from uniform. Motivated by undetectable watermarking for generative models, we study how to extend PRC robustness from independent random deletions to adversarial edits.

Consider length-$n$ secret-key PRCs over an alphabet of size
$2\le q\le\poly(n)$. Given budgets of $n-k$ deletions and $i$ insertions,
let $R=(n+i)/k$ be the \emph{length ratio}. We show that in the
classical explicit-tape fully black-box model,
\[
  \log R=o(\log q)
\]
is the exact threshold for edit-robust zero-bit PRCs (i.e., detecting edited codewords).
To be more specific,
\begin{itemize}[leftmargin=1.4em]
  \item
  \emph{(Black-box separation.)}
  If $\log R \neq o(\log q)$, there exists no fully black-box transformation from even ideal substitution and universal sto\-chastic-edit PRCs to a zero-bit PRC surviving a polynomial-time
  \emph{oblivious} edit channel.

  \item
  \emph{(Black-box construction.)}
  If $\log R = o(\log q)$,
  there exists a fully black-box transformation from any binary random-deletion zero-bit PRC to a zero-bit PRC achieving detection against every channel that chooses its edits after observing a single codeword.
\end{itemize}

We also construct secret-key PRCs of rate $1-o(1)$ with deterministic
entire-ball unique recovery. Our construction works for every prescribed sublinear bound on the total number of insertions, deletions, and substitutions. The only cryptographic primitive we need is a pseudorandom function, which we derive directly from the source PRC. Alternatively, one-way functions alone suffice.

Our separation relies on a new \emph{fixed-table criterion} for
approximate-search oracles,
which is a general framework that lifts two channel-dependent statistical bounds to a nonuniform separation relative to a single fixed oracle table.
We establish these bounds for a multiscale oblivious edit channel that injects edits across multiple block scales.
We believe this framework is of independent interest.

\end{abstract}

\clearpage
\begingroup
\pagestyle{empty}
\setcounter{tocdepth}{2}
\fontsize{9.3pt}{10.5pt}\selectfont
\makeatletter
\renewcommand*\l@section[2]{\ifnum\c@tocdepth>\z@
  \addpenalty{-\@highpenalty}\addvspace{2.6pt}%
  {\bfseries\@dottedtocline{1}{0pt}{1.6em}{#1}{#2}}\fi}
\renewcommand*\l@part[2]{\addpenalty{-\@highpenalty}\addvspace{5pt}%
  {\normalsize\bfseries\@dottedtocline{-1}{0pt}{1.8em}{#1}{#2}}}
\makeatother
\NewCommandCopy{\tocCref}{\cref}
\renewcommand*{\cref}{\tocCref*}
\tableofcontents
\clearpage
\endgroup
\pagenumbering{arabic}

\input{sections/01_intro}
\Needspace{14\baselineskip}
\input{sections/02_overview}
\Needspace{10\baselineskip}
\input{sections/03_preliminaries}
\input{sections/04_framework}

\clearpage
\input{sections/05_criterion}
\input{sections/06_edits}
\input{sections/07_constructions}
\input{sections/disclosure}

\clearpage
\bibliographystyle{alpha}
\bibliography{refs}

\clearpage
\appendix
\addtocontents{toc}{\protect\setcounter{tocdepth}{1}}
\crefalias{section}{appendix}
\crefalias{subsection}{subappendix}

\input{sections/app_A_sources}
\input{sections/app_B_prf}
\input{sections/app_C_multibit}

\end{document}

%% file: macro.tex
\newif\ifnotes
\notestrue
\definecolor{yunhaocolor}{rgb}{0.22, 0.16, 0.62}   
\definecolor{lizhengcolor}{rgb}{0.20, 0.29, 0.42}  
\ifnotes
  \newcommand{\yunhao}[1]{\dtcolornote[Yunhao]{yunhaocolor}{#1}}
  \newcommand{\lizheng}[1]{\dtcolornote[Lizheng]{lizhengcolor}{#1}}
  \newcommand{\todo}[1]{\dtcolornote[TODO:]{red}{#1}}
\else
  \newcommand{\yunhao}[1]{}
  \newcommand{\lizheng}[1]{}
  \newcommand{\todo}[1]{}
\fi

\newcommand{\E}{\mathbb{E}}
\newcommand{\N}{\mathbb{N}}
\newcommand{\R}{\mathbb{R}}
\newcommand{\Z}{\mathbb{Z}}
\newcommand{\poly}{\mathrm{poly}}
\newcommand{\negl}{\mathrm{negl}}
\newcommand{\TV}{\mathrm{TV}}
\newcommand{\Var}{\mathrm{Var}}
\newcommand{\corr}{\mathrm{corr}}
\newcommand{\supp}{\mathrm{supp}}
\newcommand{\dH}{d_{\mathrm{H}}}
\newcommand{\HS}{\mathrm{HS}}
\newcommand{\BSC}{\mathrm{BSC}}
\newcommand{\U}{\mathsf{U}}
\newcommand{\Ch}{\mathsf{Ch}}
\newcommand{\Chhat}{\widehat{\mathsf{Ch}}}
\newcommand{\Gen}{\mathsf{Gen}}
\newcommand{\Enc}{\mathsf{Enc}}
\newcommand{\Dec}{\mathsf{Dec}}
\newcommand{\Read}{\mathsf{Read}}
\newcommand{\Find}{\mathsf{Find}}
\newcommand{\QBF}{\mathsf{QBF}}
\newcommand{\EvalG}{\mathsf{EvalG}}
\newcommand{\Search}{\mathsf{Search}}
\newcommand{\Break}{\mathsf{Break}}
\newcommand{\gap}{\mathrm{gap}}
\newcommand{\hist}{\mathbf{h}}
\newcommand{\ind}[1]{\mathbf{1}_{\{#1\}}}
\newcommand{\norm}[1]{\left\lVert #1 \right\rVert}
\newcommand{\abs}[1]{\left\lvert #1 \right\rvert}
\newcommand{\ip}[2]{\left\langle #1, #2 \right\rangle}

%% file: sections/01_intro.tex
\section{Introduction}
\label{sec:intro}

\emph{Pseudorandom codes} (PRCs), introduced by Christ and Gunn~\cite{CG24},
combine error correction with a cryptographic notion of pseudorandomness.
In the secret-key setting, even polynomially many encodings of adaptively
chosen messages under the same key are computationally indistinguishable
from independent uniform strings. A receiver with the key can recover
the message despite corruption. A \emph{zero-bit} PRC only needs to
detect an encoding. It should accept corrupted encodings while rarely
accepting any string fixed before key generation.

A central motivation for studying PRCs comes from
\emph{undetectable watermarking} for generative models. For example,
watermarked text should be computationally indistinguishable from ordinary
model output to anyone without the secret key. At the same time, the
key holder should be able to detect the watermark even after the text
has been edited. Since natural edits to text include inserting and
deleting words, this application calls for PRCs that are robust to
insertions and deletions.\looseness=-1

Edits can be highly correlated. A watermark that survives independent
random deletions may fail when a platform truncates text to a fixed length.
Following Huang et al.~\cite{HLMZ26}, we call an edit channel
\emph{oblivious} if it chooses its script independently of the codeword
and the key. We call a channel that may inspect a single codeword before
choosing its edits a \emph{one-observation channel}. This is the notion
called oblivious by Christ~\cite{Chr26} and Wang and Wang~\cite{Q4sep26}.

Christ and Gunn~\cite{CG24} used \emph{majority expansion} to transform
PRCs for substitutions into PRCs for random deletions. This approach
extends to more general stochastic edit channels~\cite{WY26}.

PRCs for adversarial edits are also known~\cite{CGGMW25}.
The transformations of Golowich and Moitra~\cite{GM24} and Huang
et al.~\cite{HLMZ26} require robustness to substitutions.
We therefore ask what can be achieved starting from random deletions alone.
\begin{quote}
\centering
\emph{Can we generically transform a binary PRC that tolerates independent
random deletions into one that tolerates oblivious or even one-observation edits?}
\end{quote}

\subsection{Main Results}
\label{sec:contributions}

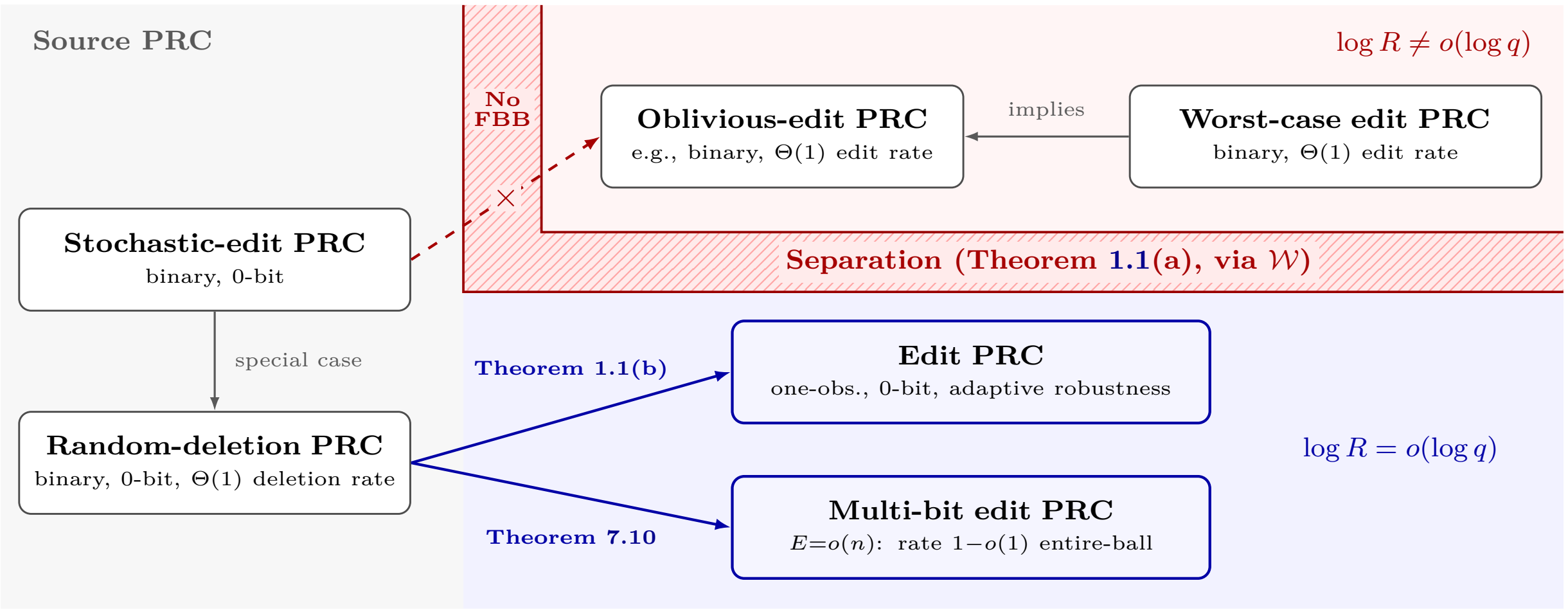
\begin{figure}[t]
\centering
\begin{tikzpicture}[
  x=1.34cm, y=1.23cm,
  box/.style={
    draw=black!70, rounded corners=3.5pt, fill=white,
    align=center, font=\scriptsize, inner sep=3.5pt,
    minimum height=1.05cm, line width=0.55pt
  },
  newbox/.style={
    box, draw=blue!65!black, fill=blue!4, line width=0.8pt
  },
  redarr/.style={
    -{Latex[length=1.6mm,width=1.2mm]}, thick, dashed, draw=red!65!black
  },
  bluearr/.style={
    -{Latex[length=1.6mm,width=1.2mm]}, thick, draw=blue!65!black
  },
  thinarr/.style={
    -{Latex[length=1.4mm,width=1.0mm]}, semithick, draw=black!65
  }
]
  \fill[black!3] (0.00, 0.00) rectangle (3.55, 5.05);
  \fill[red!4]   (4.15, 3.15) rectangle (12.0, 5.05);
  \fill[blue!5]  (3.55, 0.00) rectangle (12.0, 2.65);

  \fill[red!8]
    (3.55, 5.05) -- (4.15, 5.05) -- (4.15, 3.15) --
    (12.0, 3.15) -- (12.0, 2.65) -- (3.55, 2.65) -- cycle;
  \fill[pattern=north east lines, pattern color=red!35]
    (3.55, 5.05) -- (4.15, 5.05) -- (4.15, 3.15) --
    (12.0, 3.15) -- (12.0, 2.65) -- (3.55, 2.65) -- cycle;
  \draw[red!60!black, line width=0.7pt]
    (3.55, 5.05) -- (3.55, 2.65) -- (12.0, 2.65);
  \draw[red!60!black, line width=0.7pt]
    (4.15, 5.05) -- (4.15, 3.15) -- (12.0, 3.15);

  \node[font=\scriptsize\bfseries, text=black!65, anchor=north west]
    at (0.14, 4.95) {Source PRC};
  \node[font=\scriptsize\bfseries, text=red!65!black, anchor=north east]
    at (11.86, 4.95) {$\log R \neq o(\log q)$};
  \node[font=\scriptsize\bfseries, text=blue!65!black, align=center]
    at (10.75, 1.33) {$\log R = o(\log q)$};

  \node[box, text width=3.78cm] (ideal) at (1.64, 2.92)
    {\textbf{Stochastic-edit PRC}\\[-1pt]
     {\tiny binary, 0-bit}};
  \node[box, text width=3.78cm] (rand) at (1.64, 1.22)
    {\textbf{Random-deletion PRC}\\[-1pt]
     {\tiny binary, 0-bit, $\Theta(1)$ deletion rate}};

  \node[box, text width=3.48cm] (obliv) at (6.00, 3.95)
    {\textbf{Oblivious-edit PRC}\\[-1pt]
     {\tiny e.g., binary, $\Theta(1)$ edit rate}};
  \node[box, text width=3.99cm] (worst) at (10.25, 3.95)
    {\textbf{Worst-case edit PRC}\\[-1pt]
     {\tiny binary, $\Theta(1)$ edit rate}};

  \node[newbox, text width=4.67cm] (zero) at (7.45, 1.98)
    {\textbf{Edit PRC}\\[-1pt]
     {\tiny one-obs., 0-bit, adaptive robustness}};
  \node[newbox, text width=4.67cm] (multi) at (7.45, 0.68)
    {\textbf{Multi-bit edit PRC}\\[-1pt]
     {\tiny $E{=}o(n)$: rate $1{-}o(1)$ entire-ball}};

  \draw[redarr] (ideal.east) -- (obliv.west)
    node[pos=0.50, fill=red!8, inner sep=0.5pt, font=\small,
         text=red!65!black] {\textbf{$\times$}};
  \node[fill=red!8, inner sep=1pt, font=\tiny\bfseries,
        text=red!65!black, align=center]
    at (3.85, 4.18) {No\\[-1.5pt]FBB};
  \node[fill=red!8, inner sep=2pt, font=\scriptsize\bfseries,
        text=red!65!black]
    at (8.05, 2.90) {Separation (\cref{thm:edits}(a), via $\mathcal{W}$)};

  \draw[thinarr] (ideal.south) --
    node[right=2pt, font=\tiny, text=black!65] {special case}
    (rand.north);
  \draw[thinarr] (worst.west) --
    node[above=1pt, font=\tiny, text=black!65] {implies}
    (obliv.east);

  \draw[bluearr] (rand.east) -- (zero.west)
    node[pos=0.50, above=7pt, font=\tiny\bfseries,
         text=blue!65!black] {\cref{thm:edits}(b)};
  \draw[bluearr] (rand.east) -- (multi.west)
    node[pos=0.50, below=6pt, font=\tiny\bfseries,
         text=blue!65!black] {\cref{thm:payload}};
\end{tikzpicture}
\caption{Overview of our black-box constructions and separation.
  Solid blue arrows denote our fully black-box constructions,
  and the dashed red arrow denotes our separation.}
\label{fig:edit-landscape}
\end{figure}

For each target alphabet size, we characterize the achievable edit
budgets for secret-key zero-bit PRCs in the classical fully black-box
model. Both channel classes have the same threshold.
\Cref{fig:edit-landscape,tab:landscape} summarize our results.

The source is any binary secret-key zero-bit PRC that tolerates
independent deletions with a fixed probability $p\in(0,1)$.
The target is a secret-key zero-bit PRC of block length $n$ over
an alphabet of size $q$.

With at most $n-k$ deletions and $i$ insertions, at least $k$ original
symbols survive and the output length ranges from $k$ to $n+i$.
We write $R=(n+i)/k$ for the \emph{length ratio} of these budgets.
Together they allow $R-1$ edits per guaranteed surviving symbol. The parameters
$q,k,i$ are polynomial-time computable from $n$, with
$2\le q\le\poly(n)$, $1\le k\le n$, and $0\le i\le\poly(n)$.

Under \emph{explicit-tape access}, the construction and its security
reduction may choose the random coins for each direct call to the
source PRC. We use this access to derive a pseudorandom function (PRF)
from the source PRC.

\Needspace{15\baselineskip}
\begin{theorem}[Exact threshold for zero-bit PRCs]
\label{thm:edits}
Fix a probability \(p\in(0,1)\). A fully black-box transformation from the source PRC robust against
independent deletions with probability \(p\) to a target PRC
robust against every oblivious channel within these budgets exists
if and only if
\begin{equation}
  \label{eq:alphabet-cond}
  \log R=o(\log q).
\end{equation}
The same characterization holds for one-observation channels.
\begin{enumerate}[label=(\alph*),leftmargin=1.8em]
  \item \textbf{Necessity.} If~\eqref{eq:alphabet-cond} fails, there is
  an oblivious channel within these budgets such that
  no fully black-box transformation yields a zero-bit PRC robust
  against that channel.
  \item \textbf{Sufficiency.} If~\eqref{eq:alphabet-cond} holds, a single
  uniform fully black-box construction yields a PRC robust against
  every one-observation channel within these budgets, including
  computationally unbounded channels. The PRC also achieves
  fixed-string soundness, ordinary pseudorandomness, and computational adaptive multi-encoding
  robustness without additional cryptographic assumptions.
\end{enumerate}
\end{theorem}

\emph{Fixed-string soundness} means that any word fixed before key
generation is accepted with at most negligible probability.
Both computational guarantees allow an efficient adversary to request
polynomially many encodings adaptively under one key, without decoding
access. For \emph{ordinary pseudorandomness}, its advantage in distinguishing
the replies from independent uniform words must be negligible.
For \emph{adaptive multi-encoding robustness}, the probability that it
makes the decoder reject an admissible corruption of any reply must
be negligible.

\begin{table}[!t]
\setlength{\belowcaptionskip}{3pt}
\caption{Constructions of edit-resilient PRCs introduced in our work.}
\label{tab:landscape}
\fontsize{8}{9}\selectfont
\noindent
For budgets of $n-k$ deletions and $i$ insertions, the length ratio
is $R=(n+i)/k$. A total budget $E<n$ counts each insertion, deletion,
or substitution once. All PRCs use secret keys and an alphabet of size $2\le q\le\poly(n)$.
\par\addvspace{4pt}
\renewcommand{\arraystretch}{1.17}
\setlength{\tabcolsep}{3pt}
\setlength{\aboverulesep}{2pt}
\setlength{\belowrulesep}{2pt}
\begin{tabular*}{\linewidth}{@{\extracolsep{\fill}}lllll@{}}
\toprule
\textbf{PRC type} & \textbf{Parameters} & \textbf{Suff./Nec.}
  & \textbf{Robustness \& rate} & \textbf{Reference}\\
\midrule
\multirow{3}{*}{\textbf{Zero-bit}}
  & $\log R=o(\log q)$ & Exact
  & One-observation robustness & \Cref{thm:edits}\\
  & $\log\frac{n}{n-E}=o(\log q)$ & Exact
  & One-observation robustness & \Cref{rem:total-edit-threshold}\\
  & $E=o(n)$ & Sufficient
  & Entire-ball robustness & \Cref{rem:dense-total-budget}\\
\midrule
\multirow{4}{*}[-1.5pt]{\textbf{Multi-bit}}
  & \multirow{2}{*}{$E=o(n)$} & \multirow{2}{*}{Sufficient}
  & Entire-ball robustness & \multirow{2}{*}{\Cref{thm:payload}(a)}\\
  & & & Rate $1-o(1)$ & \\
\addlinespace[3pt]
  & \multirow{2}{*}{$\log R=o(\log q)$} & \multirow{2}{*}{Sufficient}
  & One-observation robustness & \multirow{2}{*}{\Cref{thm:payload}(b)}\\
  & & & $n^{1-o(1)}$ bits & \\
\bottomrule
\end{tabular*}
\par\addvspace{2pt}
\raggedright
\end{table}

\paragraph{From length ratio $R$ to total edit budget $E$.}
A total budget $E<n$ counts insertions, deletions, and substitutions
at unit cost. For both oblivious and one-observation channels, the
necessary and sufficient condition in \cref{thm:edits} can be
equivalently expressed as
\[
  \log\frac{n}{n-E}=o(\log q).
\]
For bounded alphabets ($q=O(1)$), the left-hand side must tend to zero,
which is equivalent to $E=o(n)$. For a fixed edit fraction
$\alpha\in(0,1)$, the budget $E=\lfloor\alpha n\rfloor$ makes the
left-hand side tend to the positive constant $\log(1/(1-\alpha))$.
This constant is $o(\log q)$ exactly when $q\to\infty$.
Thus even arbitrarily slow growth of $q$ suffices for one-observation
detection at any fixed edit fraction below one.

Moreover, for every prescribed $E=o(n)$, our construction achieves
the stronger guarantee of \emph{entire-ball detection} over every
allowed alphabet (\cref{rem:dense-total-budget}). With
overwhelming probability over key generation and encoding, the
deterministic decoder accepts \emph{every} word within $E$ edits of
the transmitted codeword.

\paragraph{Strength and scope of the lower bound.}
The separation holds even for stronger sources. A single fixed oracle
world provides ideal zero-bit PRCs for any fixed substitution
rate below $1/2$. They achieve deterministic entire-ball detection and
remain secure even with decoding queries. The same world provides one
zero-bit PRC that tolerates every fixed memoryless stochastic edit
channel in our model. We adapt the multi-bit PRC constructions of
Wang and Wang~\cite{Q4sep26} to this oracle world and show that our
separation also holds for the resulting sources.

Like Garg, Gunn, and Wang~\cite{GGW25}, we establish our lower bound
via an oracle separation. In our fully black-box model
(\Cref{def:transformation}), the target adversary may perform unbounded
local computation but may exchange at most $\poly(n)$ bits in
total with the reduction on any execution path. Whether the same lower
bound holds for reductions required to handle only standard-model PPT
adversaries remains open.

\Needspace{9\baselineskip}
\paragraph{Message recovery.}
A watermark can also carry a message. We give two secret-key
constructions over every allowed alphabet.
\begin{itemize}[leftmargin=1.4em]
  \item \textbf{Sublinear total edit budgets.}
  For every polynomial-time computable $E=o(n)$, we achieve rate
  $1-o(1)$ with deterministic entire-ball unique recovery. For each
  fixed message, with overwhelming probability over key generation and
  encoding, the decoder recovers that message from every word within
  $E$ edits of the transmitted codeword.
  \item \textbf{General deletion and insertion budgets.}
  For all $k,i$ satisfying~\eqref{eq:alphabet-cond}, we achieve statistical
  one-observation recovery of $n^{1-o(1)}$ message bits.
\end{itemize}
Both constructions use only a PRF, which we derive from the source PRC
in a fully black-box manner. One-way functions alone also suffice.

\subsection{Related Work}
\label{sec:related}

\paragraph{PRCs for stochastic edit channels.}
Majority expansion tolerates independent deletions followed by independent
bit flips at fixed rates below one and $1/2$, respectively~\cite{CG24}.
Wang and Yasunaga~\cite{WY26} add memoryless insertions of uniform bits.
Their binary PRC has vanishing rate since each bit occupies a growing
block. Using this code only for a short control string gives high-rate
public-key PRCs over sufficiently large constant alphabets.

\paragraph{PRCs from one-way functions.}
Ghentiyala and Guruswami~\cite[Thm.~20]{GG25} construct secret-key PRCs
from one-way functions for independent bit flips at any rate $o(1)$.
Under the same assumption, Christ~\cite[Thm.~7]{Chr26} constructs a
binary zero-bit PRC that tolerates $E=o(n/\log n)$ worst-case edits.
The decoder scans for an intact PRF input-output pair. Our dense
decoder can also recover a lightly edited pair, extending detection
to every prescribed $E=o(n)$. Independent pads give statistical
fixed-string soundness even when the source lacks pseudorandomness.

\paragraph{From substitutions to edits.}
Golowich and Moitra~\cite[Thm.~4.1]{GM24} transform binary PRCs tolerating a
substitution rate sufficiently close to $1/2$ into PRCs tolerating a
constant fraction of adversarial edits. Their indexing construction
requires an alphabet at least linear in the block length. We start from
a binary secret-key zero-bit PRC for independent deletions. For any
fixed edit fraction in $(0,1)$, one-observation detection is possible
even if $q$ grows arbitrarily slowly, e.g., $q=\lceil\log n\rceil$.

Huang et al.~\cite[Thm.~3.1]{HLMZ26} transform binary zero-bit PRCs tolerating
a substitution rate above $1/4$ into PRCs tolerating
$O(n^{1-\varepsilon})$ oblivious edits for any fixed
$\varepsilon\in(0,1)$. They count a substitution as two edits,
which affects only the constant in this bound. Their public-key PRCs
achieve rates arbitrarily
close to $1/2$ over the binary alphabet and to $1$ over sufficiently
large constant alphabets. Our secret-key construction
achieves rate $1-o(1)$ with deterministic entire-ball unique recovery
for every prescribed edit budget $E=o(n)$, even in the binary case.

\paragraph{Black-box separations.}
Previous work studied the black-box construction of binary PRCs that
tolerate a constant rate of independent bit flips. Such constructions
have been ruled out for several classes of oracles, including crypto
oracles~\cite{GGW25}, local oracles~\cite{DMR25}, and quantum random
oracles~\cite{DMR26}. D\"ottling et al.~\cite{DKRR26} ruled out
black-box robust combiners for secret-key PRCs.
Wang and Wang~\cite{Q4sep26} showed that even ideal secret-key
PRCs~\cite{AACDG25} do not imply key agreement through fully black-box
reductions.

We study transformations between PRCs with different robustness
guarantees. Building on the oracle framework of Wang and Wang, we show
that when~\eqref{eq:alphabet-cond} fails, no fully black-box transformation
can turn even ideal PRCs for substitutions into PRCs robust against
oblivious edits.

\paragraph{Organization.}
\Cref{sec:tech-overview,sec:model,sec:framework} present the technical
overview, preliminaries, and black-box framework.
\Cref{sec:criterion,sec:edits,sec:positive} prove \cref{thm:edits}.
\Cref{app:zerobit} constructs the source PRCs for the separation.
\Cref{app:prf-from-prc} derives the PRF, and \cref{app:payload-all}
proves the message recovery results.

%% file: sections/02_overview.tex
\section{Technical Overview}
\label{sec:tech-overview}

Our characterization in \cref{thm:edits} has two complementary parts. When
condition~\eqref{eq:alphabet-cond} fails, we rule out fully black-box
transformations using a suitable oblivious edit channel.
When it holds, we give a fully black-box construction robust even
against one-observation channels.

\Crefrange{sec:overview-separation}{sec:overview-channel} explain the
separation. \Cref{sec:overview-construction} gives the matching
construction of zero-bit PRCs. \Cref{sec:overview-recovery}
explains both message recovery results in \cref{thm:payload},
including rate $1-o(1)$ for sublinear edit budgets.

\subsection{Overview of the Black-Box Separation}
\label{sec:overview-separation}

Suppose condition~\eqref{eq:alphabet-cond} fails. To prove
\cref{thm:edits}(a), it suffices to exhibit a \emph{single oracle
world} $\mathcal W$ with two properties.
\begin{enumerate}[label=(\roman*),leftmargin=2.4em,topsep=6pt,itemsep=4pt]
  \item \textbf{Source.} There exists a secure binary zero-bit PRC tolerating independent random deletions.
  \item \textbf{Target.} For some polynomial-time oblivious channel within budget,
  no zero-bit PRC achieves robustness, fixed-string soundness, and
  ordinary pseudorandomness simultaneously.
\end{enumerate}

\emph{Why does one oracle world suffice?} A fully black-box transformation
must work for \emph{every} admissible implementation of the prescribed source interface,
including the PRC in~(i). The construction and the reduction access
this PRC only through its key generation, encoding, and decoding
algorithms. Distinguishers can also query the public oracles of
$\mathcal W$ directly.

\smallskip
Apply the \emph{construction} to the source in~(i). If the resulting
code is robust against the channel in~(ii) and satisfies fixed-string
soundness, a polynomial-size oracle circuit in $\mathcal W$ can
distinguish its encodings from uniform strings. The security reduction
would then yield a polynomial-size distinguisher against the source PRC
in the same oracle world, contradicting~(i).

\medskip
\noindent
To obtain both properties in the same world, we proceed in two steps.
\begin{description}[leftmargin=6.2em,labelwidth=5.7em,labelsep=.5em,
                   font=\normalfont,style=standard,topsep=5pt,itemsep=4pt]
  \item[\Cref{sec:overview-criterion}]
  We choose $\mathcal W$ to satisfy~(i). Our \emph{fixed-table criterion}
  (\cref{thm:criterion}) reduces~(ii) to two conditions on the channel
  alone, \emph{Addresses} and \emph{Contents}.
  \item[\Cref{sec:overview-channel}]
  We construct a multiscale oblivious channel that meets both conditions
  within the prescribed edit budgets whenever $\log R\ne o(\log q)$.
\end{description}

\subsection{A Fixed-Table Criterion for Approximate Search}
\label{sec:overview-criterion}

Following Wang and Wang~\cite{Q4sep26}, we begin by sampling a random
table $F$ of independent uniform bit strings. Each entry has an
\emph{address} and belongs to a \emph{group} of entries of the same
length. From $F$ we build the oracle world
$\mathcal W=(\Read,\Find,\QBF)$.
\begin{description}[leftmargin=4.5em,labelwidth=4em,labelsep=.5em,
                   font=\normalfont,style=standard,topsep=5pt,itemsep=3pt]
  \item[$\Read$] returns the value at a given address.
  \item[$\Find$] searches a given group for a value within a prescribed
  Hamming distance of a query string.
  \item[$\QBF$] allows polynomial-space computation without access to $F$.
\end{description}

For the source PRC, the secret key specifies a group and a mask.
The encoder chooses an entry from this group uniformly at random
and masks its value. The decoder removes the mask and uses $\Find$
to check for a nearby value in the same group. This gives a PRC for
substitutions, which majority expansion converts into a PRC for
independent random deletions.

Now consider a candidate target PRC whose encoder and decoder may
query all three oracles directly. Let $\Ch$ be a channel independent of $F$
that maps the uniform distribution $U$ on $\Sigma^n$ to the uniform
distribution $U'$ on $\Sigma^{n'}$. For a fresh encoding $X$ and a uniform word
$Z_0\sim U'$ independent of the key, consider the \emph{detection gap}
\[
  \gap_F(\Ch)=\Pr[\Dec(sk,\Ch(X))=1]-\Pr[\Dec(sk,Z_0)=1].
\]
Robustness and fixed-string soundness give $\gap_F(\Ch)=1-\negl(n)$.
The decoder knows the key, so this is consistent with pseudorandomness.
Our criterion shows when a distinguisher can do almost as well
\emph{without the key}.

\begin{informalcriterion}[Fixed-table criterion]
Suppose $\Ch$ satisfies Addresses and Contents on an infinite set of
lengths $\mathcal N$. For any polynomial bounds on encoder and decoder
size and any integer $a\ge 1$, there is a single polynomial-time
distinguisher using only samples and $\QBF$. It distinguishes
clean encodings under one key from independent uniform words with advantage at least
$\gap_F(\Ch)-n^{-a}$. For almost every fixed $F$, this holds for all
sufficiently large $n\in\mathcal N$, simultaneously for all oracle
circuits within the bounds and all key distributions.
\end{informalcriterion}

The two conditions correspond to the two ways of accessing the table.
Suppose the encoder reads an entry at address $A$ with value $Y$.
\emph{What can the decoder infer about $A$ or $Y$ from
$Z\leftarrow\Ch(X)$ alone?} For intuition, take $X$ uniform and
allow $A$ and $Y$ to be correlated with $X$.
\begin{itemize}[leftmargin=1.5em,topsep=5pt,itemsep=4pt]
  \item \textbf{Addresses.} A $\Read$ query needs the exact address.
  For every inverse polynomial $\xi$, the probability of guessing $A$
  from $Z$ must be at most $\xi$ if the estimator outputs each possible
  address sufficiently rarely on uniform input $Z_0$.
  \item \textbf{Contents.} A $\Find$ query can match the entry only if
  its query string is close to $Y$. For a sufficiently long uniform
  $Y$, the probability of estimating $Y$ from $Z$ within the allowed
  Hamming radius must be negligible.
\end{itemize}

One obstacle to applying \emph{Addresses} directly is that the decoder
may read certain addresses frequently even on uniform inputs.
For fixed keys, we record its queries and answers on independent
uniform inputs and disclose all short entries. With high probability,
this \emph{history} includes every frequently read address. A search
is unlikely to match an unseen value, so up to negligible error we
can sample values on their first $\Read$ and search only recorded entries.

\smallskip
Given this history, we compare two runs of the decoder on the same
$Z$ with the same coins. In the \emph{shared} run, the decoder uses
the encoder's fresh entries. In the \emph{split} run, it samples them
independently, so its queries depend only on $Z$ and independent
randomness. The runs agree until a $\Read$ names a fresh encoder
address or a $\Find$ query comes close to a fresh encoder value.

\smallskip
The simulated encoder's distribution $P$ given the history may be
far from uniform. We therefore retain only $\min\{P(x),U(x)\}$ at
each $x$, without renormalizing. No word now has more mass than under
$U$, and each fresh value was uniform before trimming. The two
conditions thus limit the probability of a discrepancy on the retained
mass. Since $\Ch(U)=U'$, the split run accepts at most as much mass
on this part as it does on $U'$. Up to an
arbitrarily small inverse-polynomial error, the expected gap given
the history is at most the discarded mass
\[
  \TV(P,U)=P(H_P)-U(H_P),\qquad H_P=\{x:P(x)>U(x)\}.
\]

\Needspace{5\baselineskip}
So far we have fixed the \emph{history} and averaged over the rest of
the table. Even if every circuit has a small gap on average, a
different circuit could succeed on each table.

To handle a \emph{fixed table} $F$, we repeat the experiment. Before each trial,
the history determines $H_P$. From the difference between the decoder's
answers on $\Ch(X)$ and $Z_0$ we subtract
\[
  \ind{X\in H_P}-U(H_P).
\]
Given the history alone, the expected correction cancels the discarded
mass up to simulation error. With $F$ also fixed, it measures the bias
of actual encodings on $H_P$.

Azuma's inequality and a union bound over circuit descriptions show
that, for almost every fixed $F$, a large gap forces a comparable bias
on some such set.

Finally, we can test for this bias \emph{without table access}.
Each $P$ has a polynomial-size sampler with the history built in.
Using $\QBF$, the distinguisher
checks whether the fraction of samples in $H_P$ significantly exceeds
$U(H_P)$ for any sampler within the size bound. A union bound rules
this out with overwhelming probability on uniform samples.

It remains to construct an oblivious edit channel that satisfies both
conditions within the prescribed budgets.

\subsection{A Multiscale Edit Channel}
\label{sec:overview-channel}

A natural first attempt is to delete each symbol independently at a
fixed rate. Consider two symbols $g$ positions apart. Conditional on
both surviving, their distance in the output has standard deviation
$O(\sqrt g)$. Their relative positions thus remain fairly predictable.
To prove \emph{Contents}, we want these distances to be spread out
simultaneously across disjoint gaps of many different lengths.

Even if the budget allows only insertions, we can run a suitable
deletion channel in reverse.
If~\eqref{eq:alphabet-cond} fails, then for some small rational $c>0$
and infinitely many $n$, the length ratio satisfies
\[
  R=\frac{n}{k}\left(1+\frac{i}{n}\right)\ge q^{2c}.
\]
At each such length, one of the two factors must be at least $q^c$.
\begin{itemize}[leftmargin=1.5em,topsep=5pt,itemsep=4pt]
  \item \textbf{Deletions.} If $n/k\ge q^c$, we keep
  $N'=\lceil n q^{-c}\rceil\ge k$ of the $N=n$ input symbols.
  \item \textbf{Insertions.} Otherwise $1+i/n\ge q^c$, so we increase
  the length from $N'=n$ to $N=\lfloor n q^c\rfloor\le n+i$.
\end{itemize}
At all other lengths the channel leaves the input unchanged.

Both cases use a random increasing map $\pi:[N']\to[N]$ independent
of the input. Deletions keep the symbols at $\pi(1),\ldots,\pi(N')$.
Insertions place the input symbols there and fill the remaining positions
with independent uniform symbols. For uniform input, the retained symbols
are uniform and independent of $\pi$ and the omitted symbols. Hence
insertion samples the reverse conditional distribution, and its operator
is the adjoint $\mathcal K^*$ of the deletion operator $\mathcal K$.

To sample $\pi$, we combine Gupta's deletion counter~\cite{Gup24}
with the multiscale patterns of Blocki et al.~\cite{BCGLZZ25}.
We choose a subset of $[N]$ uniformly among those of a prescribed
size and place one request at each selected position. Independently, at each scale $2^m\le N$, we place
\emph{bursts} of requests at positions spaced $2^m$ apart. Burst sizes are
independent and uniform over a range that grows with the scale.

We scan from left to right, adding requests to a counter initially
set to zero. If the counter is positive, we delete the current symbol
and decrement the counter. Otherwise we keep it. At least $N'$ symbols
survive by design. The first $N'$ surviving positions define $\pi$.

\smallskip
Now return to the two symbols $g$ positions apart. Suppose they
survive and appear $d$ positions apart in the output. The counter is
zero at both endpoints, so the gap must contain \emph{exactly $g-d$
requests}. At the largest scale $2^m\le g$, the gap contains a burst
location (\cref{fig:deletion-gap}). Given all other requests, at most
one burst size yields the required count. Disjoint gaps use independent
bursts, so these \emph{anti-concentration} bounds multiply.

The initial subset and the bursts play different roles in the analysis.
In an orthonormal product basis, the degree counts the nonconstant
factors. The deletion operator $\mathcal K$ preserves degree, and
for some $C_c$ depending only on $c$, each degree-$j$ block satisfies
\[
  \norm{\mathcal K_j}_{2\to 2}^2 \le q^{-cj/3}
  \qquad\text{and}\qquad
  \norm{\mathcal K_j}_{\HS}^2 \le \bigl(C_c q(1+\log N)^2\bigr)^j.
\]
The first bound comes from the initial subset. For $j$ specified
positions to survive, they must all avoid this subset, an event of
probability at most $q^{-cj/3}$. The second bound comes from the bursts,
which limit the sum of squared alignment probabilities. Both bounds
carry over to $\mathcal K^*$ and together yield the two conditions
of \cref{sec:overview-criterion}.
\begin{itemize}[leftmargin=1.5em,topsep=5pt,itemsep=4pt]
  \item \textbf{Addresses.} The operator norm bound implies
  hypercontractivity. Thus if each address is guessed with probability
  at most $\tau$ on uniform input, the probability of guessing $A$
  from $Z$ is at most $\tau^\eta$ for a constant $\eta>0$ depending
  only on $c$.
  \item \textbf{Contents.} A match requires agreement on a
  $1/2+\Omega(1/\log u)$ fraction of the $u$ hidden bits.
  Representing bits by signs, we bound a high moment of the correlation
  between $Y$ and its estimate. The operator norm controls the high
  degrees, while the Hilbert--Schmidt norm controls the low degrees.
  Together these estimates make the probability of a match negligible.
\end{itemize}
Finally, replacing the ideal channel by its polynomial-time
finite-tape implementation changes the detection gap by at most
$\negl(n)$. The fixed-table criterion thus rules out a target PRC
for this oblivious channel, proving \cref{thm:edits}(a).

\subsection{Zero-Bit Construction}
\label{sec:overview-construction}

We now show that $\log R=o(\log q)$ suffices to construct a zero-bit
PRC robust to one-observation edits (\cref{thm:edits}(b)). We use the
source PRC only to derive a PRF $F_K$. Following Christ~\cite[Thm.~7]{Chr26},
we divide the transmitted word into blocks, each carrying a short string
called a \emph{packet}. For detection, it suffices to find \emph{one
genuine packet}.

Each block $j$ has its own secret pad $v_j$, chosen independently
and uniformly at key generation and reused across encodings. For each
encoding, we draw a fresh uniform string $r_j$ of the same length
and form the packet
\[
  P_j(r_j)=r_j\Vert\bigl(F_K(r_j)+v_j\bigr),
\]
where addition is coordinatewise modulo $q$.

From the received word alone, the decoder builds a polynomial-size
list of candidate packets. Since edits can shift block boundaries,
it tries every block index $j$ for each candidate $r\Vert c$.
It accepts as soon as it finds a pair satisfying $c=F_K(r)+v_j$.

For a word fixed before key generation, the list is independent of
the key. Given $F_K$, each candidate passes the check at index $j$
for exactly one value of $v_j$. With sufficiently long pads, a union
bound over all candidates and indices gives \emph{fixed-string
soundness}. Since the fresh inputs $r_j$ rarely repeat,
\emph{pseudorandomness} across many encodings follows from PRF security.

\Needspace{6\baselineskip}
\smallskip
To ensure that the list contains a genuine packet, we use one of two constructions.
\begin{itemize}[leftmargin=1.5em,topsep=5pt,itemsep=5pt,parsep=3pt]
  \item \textbf{Dense construction.} Each packet fills its block.
  With $P$ blocks and a budget of $E$ edits, some packet incurs at
  most $t=\lfloor E/P\rfloor$ edits. For each short substring of the
  received word, the decoder lists all packets within edit distance
  $t$ of that substring. For $E=o(n)$, we can choose the packet length
  so that this search takes polynomial time. The list contains a
  genuine packet for every word in the edit ball, giving
  \emph{entire-ball robustness}.

  \item \textbf{Sparse construction.} If the channel can delete a
  constant fraction of every packet, guessing the missing symbols
  becomes too expensive. We therefore hide each packet at uniformly
  random positions in a longer block, independently across blocks.
  In a single encoding, the packets and the symbols filling the
  remaining positions are independent and uniform. Thus a
  one-observation channel learns nothing about the packet positions.

  To find an intact packet of length $s$, the decoder slides a
  window along the received word and lists all length-$s$ subsequences
  of each window. Deletions can destroy a packet, and insertions can
  spread its symbols farther apart. Still, the edit budgets leave
  many blocks with enough surviving symbols in a single window.

  Even after the channel chooses its edits, the hidden positions
  remain independent across blocks. Each such block therefore gives
  an independent chance of finding an intact packet. With
  overwhelming probability, at least one appears on the list.
\end{itemize}

\paragraph{Why the alphabet matters.}
Each packet carries $s\log q$ bits,
while the search considers at most $(4R)^{O(s)}$ candidates per
window. We choose $s$ so that
\[
  \underbrace{s\log q=\omega(\log n)}_{\text{soundness}}
  \qquad\text{and}\qquad
  \underbrace{s\log(4R)=O(\log n)}_{\text{polynomial-time search}}.
\]
When $q\to\infty$, we can meet both requirements because
$\log R=o(\log q)$. For bounded alphabets, the same condition forces
a sublinear edit budget, so the dense construction suffices.

\subsection{High-Rate Message Recovery}
\label{sec:overview-recovery}

We now extend our dense construction to recover messages at rate
$1-o(1)$ under $E=o(n)$ edits, even over the binary alphabet. For
zero-bit detection, one genuine packet suffices. When packets carry a
message, a missing packet may erase part of the message, and a false
match may introduce an error.

\paragraph{Reed--Solomon shares.}
To address both difficulties, we use a Reed--Solomon code. For
simplicity, suppose the message gives the coefficients of a polynomial
$f$ of degree less than $K_0$ over a finite field. We evaluate $f$ at
$P$ distinct points $\alpha_1,\ldots,\alpha_P$. Packet $j$ carries the
value $f(\alpha_j)$, which we call a \emph{share}.

The $P-K_0$ extra evaluations protect against missing and incorrect
shares. By the Reed--Solomon decoding guarantee~\cite{GRS26}, each
missing share costs one extra evaluation and each incorrect share costs
two. To achieve rate $1-o(1)$, we need $K_0/P$ close to one, so we
must recover almost all shares with very few errors.

High rate also requires each share to occupy almost all of its packet.
The encoder masks the share using a PRF and authenticates it at its
claimed index. We set the lengths of the fresh random string and the
authentication string so that together they occupy only a vanishing
fraction of the packet.

\paragraph{Finding enough shares.}
To recover almost all shares, we increase the search radius of the
dense decoder in \cref{sec:overview-construction} to $t_0$. We choose
$t_0$ so that all but a vanishing fraction of packets suffer at most
$t_0$ edits. The decoder finds each such packet when it examines the
corresponding substring.

The decoder tests each candidate at every index. For each successful
check, it records the share, the index, and the interval it examined.
To respect the order of the original packets, we look for a sequence
of passing candidates with strictly increasing indices and disjoint
intervals in left-to-right order. We call such a sequence a
\emph{chain}.

The packets with at most $t_0$ edits give a chain of genuine candidates
covering almost all indices. The decoder selects a longest chain,
which covers at least as many indices. Distinct indices give distinct
evaluation points. It remains to bound the number of incorrect shares.

\paragraph{One list for the entire edit ball.}
Note that fixed-string soundness concerns a word fixed before key
generation. Here the candidates depend on the transmitted word, so
we need a separate argument.

For each fixed message, the same key and encoding must work for every
admissible received word. There may be too many candidate lists to
analyze separately, so our proof uses a single list determined by the
transmitted word alone. The decoder never needs to construct it.

If the channel makes at most $t_0$ edits to a substring and the decoder
tries up to $t_0$ more, every candidate found there lies within $2t_0$
edits of the original substring. Our list includes every packet within
this distance of any substring of the transmitted word, paired with
every possible index.

With our choice of packet length, even this larger list has polynomial
size. We authenticate shares using pairwise independent hashing. Secret
pads hide the hash keys even given the transmitted word. With
overwhelming probability, every passing candidate on this list is
genuine at its claimed index.

\paragraph{Why disjointness matters.}
An incorrect share must therefore come from an interval that suffered
more than $t_0$ edits. A single edit could affect many overlapping
intervals. In a chain, it counts at most once.

Counting edits across the transmitted packets bounds the number of
missing shares. Counting them across the selected intervals bounds the
number of incorrect shares. Reed--Solomon decoding thus recovers the
message deterministically throughout the edit ball.

\paragraph{General deletion and insertion budgets.}
Our goal for the full range of budgets satisfying~\eqref{eq:alphabet-cond}
is one-observation recovery. For each fixed channel, it suffices to
analyze the candidates from a single received word.

We adapt the sparse construction by hiding one share in each block.
Detection requires just one intact packet. For recovery, we choose the
message length so that, with overwhelming probability, enough shares
survive at distinct indices for interpolation. Together, the two
constructions give statistical one-observation recovery of $n^{1-o(1)}$
message bits.

%% file: sections/03_preliminaries.tex
\section{Preliminaries}
\label{sec:model}

\subsection{Notation and Edit Channels}
\label{sec:edit-channels}

\paragraph{Notation.}
All logarithms are to base two unless otherwise specified.
For a positive integer $q$, write $[q]=\{1,\ldots,q\}$.
We use the alphabet $\Sigma=[q]$ and identify it with $\{0,1\}$ when $q=2$.
For $x,y\in\Sigma^*$, we write $|x|$ for the length of $x$ and $x\Vert y$ for their concatenation.
We write $\U_m$ for the uniform distribution on $\{0,1\}^m$, or on $\Sigma^m$ when the alphabet is clear.
A function $\mu\colon\N\to[0,1]$ is \emph{negligible} if, for every constant $c>0$, we have $\mu(n)<n^{-c}$ for all sufficiently large $n$.
We write $\negl(n)$ for an unspecified negligible function.

\paragraph{Edit operations and distances.}
An \emph{edit script} specifies a sequence of single-symbol insertions, deletions, and substitutions, including their positions and any inserted or replacement symbols.
Each operation costs one unit.
The \emph{edit distance} $d_{\mathrm{edit}}(x,y)$, also called the Levenshtein distance, is the minimum cost of a script transforming $x$ into $y$.
For strings of equal length, the \emph{Hamming distance} $\dH(x,y)$ counts the coordinates on which they differ.

\paragraph{Edit budgets.}
Fix a transmitted word $x\in\Sigma^n$.
We assume $2\le q\le\poly(n)$ and take $q$ and all edit budgets to be polynomial-time computable functions of $n$.

\emph{Separate deletion and insertion budgets.}
For integers $1\le k\le n$ and $0\le i\le\poly(n)$, let $\mathcal B_{k,i}(x)$ be the set of strings obtainable from $x$ by at most $n-k$ deletions and at most $i$ insertions.
Thus $k$ is the minimum number of surviving symbols and $i$ is the insertion budget.
The shortest and longest words in $\mathcal B_{k,i}(x)$ have lengths
$k$ and $n+i$, respectively, giving the \emph{length ratio} $R=(n+i)/k$.
Writing $\mathrm{LCS}(x,y)$ for the length of a longest common subsequence of $x$ and $y$, we have
\[
  y\in\mathcal B_{k,i}(x)
  \quad\Longleftrightarrow\quad
  \mathrm{LCS}(x,y)\ge\max\{k,|y|-i\}.
\]

\emph{Total edit budget.}
For an integer $E\ge 0$, the \emph{edit ball} of radius $E$ around $x$ is
\[
  B_E(x)=\{y\in\Sigma^*:d_{\mathrm{edit}}(x,y)\le E\}.
\]
This budget allows any combination of insertions, deletions, and substitutions.
Since one deletion followed by one insertion can simulate a substitution, for $E<n$ we have
\[
  \mathcal B_{n-E,0}(x)\subseteq B_E(x)\subseteq\mathcal B_{n-E,E}(x).
\]

\paragraph{Edit channels.}
An edit channel $\Ch$ maps a transmitted word $x\in\Sigma^n$ to a possibly random received word $y\in\Sigma^*$.
The receiver observes $y$ without the edit script.
We consider two classes of channels that respect the given budget on every execution.
Neither receives a key, even a public one. Any randomness used by the channel is independent of key generation and encoding.
\begin{itemize}[leftmargin=1.5em]
  \item An \emph{oblivious channel} fixes or samples its script independently of $x$.
  \item A \emph{one-observation channel} may choose its script as any randomized function of $x$ alone.
\end{itemize}
For example, deleting the first bit and appending a zero is oblivious.
Appending the value of the deleted bit requires observing the input.

\paragraph{Random deletion channels.}
Over any alphabet $\Sigma$, the random deletion channel with deletion probability $p\in(0,1)$ deletes each input symbol independently with probability $p$ and preserves the order of the surviving symbols.
The number of deletions thus has distribution $\mathrm{Bin}(n,p)$.

\subsection{Pseudorandom Codes}
\label{sec:prc-defs}

\paragraph{Syntax and rate.}
Let $\lambda$ be the security parameter, $n=n(\lambda)$ the block length, and $\mathcal M=\{0,1\}^{\ell_{\mathrm{msg}}}$ the message space, with $\ell_{\mathrm{msg}}>0$.
A secret-key code consists of three stateless PPT algorithms.
\begin{itemize}[leftmargin=1.5em]
  \item $\Gen(1^\lambda)$ generates a secret key $sk$.
  \item $\Enc(sk,m)$ encodes a message $m\in\mathcal M$ as a word $X\in\Sigma^n$.
  \item $\Dec(sk,y)$ takes $y\in\Sigma^*$ and returns $m'\in\mathcal M$ or rejects ($\perp$).
\end{itemize}
The public input $1^\lambda$ to $\Enc$ and $\Dec$ is implicit.
The key is reusable and each encoding uses fresh independent coins.
The rate is $\ell_{\mathrm{msg}}/(n\log q)$.

\Needspace{4\baselineskip}
\begin{definition}[Secret-key PRC]
\label{def:sk-prc}
A secret-key code is a \emph{pseudorandom code} for a channel family $\Gamma=(\Gamma_n)$ if it satisfies the \emph{statistical guarantees} in (i) and (ii) with a common negligible bound $\varepsilon$, and the \emph{computational guarantee} in (iii).
\begin{enumerate}[label=(\roman*),leftmargin=1.9em]
  \item \textbf{Robustness.} For every $m\in\mathcal M$ and $\Ch\in\Gamma_n$,
  \[
    \Pr_{\Gen,\Enc,\Ch,\Dec}\!\left[\Dec(sk,\Ch(X))\ne m\right]\le\varepsilon(\lambda).
  \]
  \item \textbf{Fixed-string soundness.} For every $y\in\Sigma^*$ fixed before key generation,
  \[
    \Pr_{\Gen,\Dec}\!\left[\Dec(sk,y)\ne\perp\right]\le\varepsilon(\lambda).
  \]
  \item \textbf{Ordinary pseudorandomness.} For every polynomial-size oracle distinguisher $\mathcal D$,
  \[
    \left|\Pr_{\Gen,\Enc,\mathcal D}\!\left[\mathcal D^{\Enc(sk,\cdot)}(1^\lambda)=1\right]
    -\Pr_{\mathcal U,\mathcal D}\!\left[\mathcal D^{\mathcal U}(1^\lambda)=1\right]\right|\le\negl(\lambda).
  \]
  The real oracle answers adaptive encoding queries under one key.
  The oracle $\mathcal U$ returns a fresh independent uniform word in $\Sigma^n$ on every query, including repeated queries.
\end{enumerate}
\end{definition}

Robustness against the identity channel is \emph{clean correctness}.
The terms \emph{oblivious robustness} and \emph{one-observation robustness} refer to the corresponding channel classes in \cref{sec:edit-channels}.

\paragraph{Variants.}
The task in (i) is \emph{unique recovery} for $\ell_{\mathrm{msg}}>0$ and \emph{detection} for a \emph{zero-bit PRC} ($\ell_{\mathrm{msg}}=0$).
In the zero-bit case, each encoding query returns a fresh $\Enc(sk)$ and $\Dec$ outputs $1$ (accept) or $0$ (reject).
The failure events in (i) and (ii) are then $\Dec(sk,\Ch(X))=0$ and $\Dec(sk,y)=1$, respectively.

\Needspace{4\baselineskip}
\begin{definition}[Additional robustness guarantees]
\label{def:additional-robustness}
Let $\mathcal B(x)$ denote the set of admissible corruptions of $x$, such as $\mathcal B_{k,i}(x)$ or $B_E(x)$.
Here (i) is statistical and (ii) is computational.
\begin{enumerate}[label=(\roman*),leftmargin=1.9em]
  \item \textbf{Entire-ball robustness.}
  A PRC with deterministic decoding satisfies entire-ball robustness if there exists a negligible function $\varepsilon_{\mathrm{ball}}$ such that for every $m\in\mathcal M$,
  \[
    \Pr_{\Gen,\Enc}\!\left[\forall y\in\mathcal B(X),\ \Dec(sk,y)=m\right]\ge 1-\varepsilon_{\mathrm{ball}}(\lambda).
  \]
  For a zero-bit PRC, the event is that $\Dec(sk,y)=1$ for every $y\in\mathcal B(X)$.

  \item \textbf{Adaptive multi-encoding robustness.}
  A secret-key zero-bit PRC satisfies adaptive multi-encoding robustness if, for every efficient adversary $\mathcal A$,
  \[
    \Pr_{\Gen,\Enc,\mathcal A,\Dec}\!\left[Y\in\bigcup_{t=1}^{T}\mathcal B(X_t)\ \land\ \Dec(sk,Y)=0\right]\le\negl(\lambda),
  \]
  where $\mathcal A$ adaptively requests polynomially many encodings $X_1,\ldots,X_T$ under a single key, makes no decoding queries, and outputs $Y$.
\end{enumerate}
\end{definition}

\Needspace{4\baselineskip}
\begin{remark}[Relations among robustness notions]
\label{rem:robustness-relations}
For the same edit budget, entire-ball robustness implies one-observation robustness, which in turn implies oblivious robustness.
For secret-key zero-bit PRCs, entire-ball robustness also implies adaptive multi-encoding robustness by a union bound over the encoding queries.

One-observation robustness allows computationally unbounded channels observing a single codeword, whereas adaptive multi-encoding robustness allows efficient adversaries observing polynomially many codewords under the same key.
\end{remark}

%% file: sections/04_framework.tex
\section{The Black-Box Framework}
\label{sec:framework}

We study fully black-box transformations between PRCs with different robustness guarantees.
We first define such transformations and then give a criterion for ruling them out via oracle separations.

\subsection{Fully Black-Box Transformations}
\label{sec:bb-defs}

\paragraph{Source and target codes.}
A source interface $\mathcal I$ specifies the syntax of $\Gen$, $\Enc$, and $\Dec$, including admissible parameters, input and output lengths, and randomness conventions.\footnote{The interface specifies padding conventions, unambiguous length encodings, and polynomial bounds on key, tape, and call lengths. Malformed calls return $\perp$.}

An \emph{implementation} of $\mathcal I$ is an oracle $F=(\Gen_F,\Enc_F,\Dec_F)$ whose outputs are uniquely determined by the inputs and random tapes.
We measure the running time of black-box constructions and reductions relative to $F$, without requiring $F$ itself to be efficiently computable.

Let $\mathcal F_{\mathcal I}$ consist of the implementations of $\mathcal I$ that satisfy the source's statistical guarantees.
Let $\mathcal G$ consist of the implementations that satisfy the target's syntax, lengths, and statistical guarantees.

\paragraph{Oracle access.}
We distinguish direct calls to $F$ from queries to the source challenger.
For direct calls, we consider two interfaces.
\begin{itemize}[leftmargin=1.5em]
  \item \emph{Explicit-tape interface.} The caller may specify both the inputs and the random tape of each call.
  \item \emph{Fresh-coin interface.} The caller specifies the inputs. The interface samples a fresh, independent random tape for each call and keeps it private.
\end{itemize}
Unless otherwise specified, we adopt the explicit-tape interface.

Under either interface, the source challenger generates keys honestly, keeps the secret key private, and draws its own fresh coins as prescribed by the security experiment.

\paragraph{Interaction and running time.}
All algorithms are classical. The construction $\mathcal C^F$ and
target adversary $\mathcal A^F$ have oracle access to $F$.
At source parameter $u$, the reduction $\mathcal R^{F,\mathcal A^F}$
may query $F$ and run independent copies of $\mathcal A^F$ with fresh
coins at target block length and security parameter $n\le\poly(u)$.
It sees only the messages exchanged with each copy.

On every path each copy communicates at most $\poly(n)$ bits in both
directions combined, including message delimiters and the final output.
The bound may depend on $\mathcal A$ and is unknown to $\mathcal R$.
The reduction runs in time polynomial in $u$ and the longest such
interaction (zero if none). This counts all communication and excludes
each copy's unrestricted local work and internal calls to $F$.

We follow~\cite[Def.~3]{RTV04} and~\cite[Defs.~2.1 and~3.1]{BBF13}.
We use the interface and parameter-dependent running time
of~\cite[Def.~3.2]{Q4sep26}, restricting access to the adversary to
independent copies.

\Needspace{4\baselineskip}
\begin{definition}[Fully black-box transformation]
\label{def:transformation}
For every admissible source interface $\mathcal I$, there exist a uniform polynomial-time construction $\mathcal C$ and a fixed finite list of uniform reductions $\mathcal R_1,\ldots,\mathcal R_t$ obeying the above conventions such that, for every $F\in\mathcal F_{\mathcal I}$,
\begin{enumerate}[label=(\roman*),leftmargin=1.9em]
  \item \textbf{Syntax, lengths, and statistical guarantees.} $\mathcal C^F\in\mathcal G$.
  \item \textbf{Computational guarantees.} For every target adversary $\mathcal A^F$ as above,
  \[
    \Break_{\mathrm{tar}}(\mathcal C^F,\mathcal A^F)
    \quad\Longrightarrow\quad
    \bigvee_{j=1}^{t}\Break_{\mathrm{src}}\bigl(F,\mathcal R_j^{F,\mathcal A^F}\bigr).
  \]
\end{enumerate}
Here $\Break$ denotes non-negligible distinguishing advantage or
non-negligible probability of the failure event in
\cref{def:additional-robustness}(ii). Clause~(ii) uses the experiments
of \cref{def:sk-prc,def:additional-robustness} with the communication
bound above in place of the efficiency restriction on the target
adversary. The same construction and list of reductions must work
for each claimed computational guarantee.
\end{definition}

\begin{remark}[Role of source pseudorandomness]
\label{rem:source-pseudorandomness}
\Cref{def:transformation}(i) applies to every $F\in\mathcal F_{\mathcal I}$, even if $F$ fails to achieve pseudorandomness.
Restricting clause (i) to implementations satisfying \cref{def:sk-prc}(iii) would weaken \cref{def:transformation}.
\end{remark}

\Needspace{4\baselineskip}
\begin{remark}[Scope of the model]
\label{rem:uniform-adv}
All our constructions use a single reduction ($t=1$), whereas our lower bounds hold for any fixed finite number of reductions.

These bounds apply even if the reductions need only handle uniform target adversaries that make no calls to $F$ and use no table advice.
Such adversaries may still perform unrestricted local computation.
We leave open whether the same lower bounds hold for reductions required to handle only standard-model PPT adversaries.
\end{remark}

\subsection{Oracle Separations}
\label{sec:oracle-separations}

In the relativized experiments of \cref{def:sk-prc}(iii) and \cref{app:ideal-sub}, the source implementation $F$ and the distinguisher may use the public gates of an oracle world $\mathcal W$.
Unless stated otherwise, distinguishers are polynomial-size $\mathcal W$-circuits.
The construction $\mathcal C$ and the reductions $\mathcal R_j$ have only the oracle access specified in \cref{def:transformation}, with no independent access to the gates of $\mathcal W$.

The oracle worlds used below are defined by fixed tables.
In \cref{rem:uniform-adv}, \emph{table~advice} refers to nonuniform information about these tables supplied to the target adversary, such as a list of selected entries for each input length.

A single oracle world satisfying the following conditions suffices to rule out a fully black-box transformation (\cref{lem:transfer}).

\Needspace{6\baselineskip}
\begin{definition}[Single-world oracle separation]
\label{def:oracle-sep}
For one source interface $\mathcal I$, fix an oracle world $\mathcal W$ and an implementation $F\in\mathcal F_{\mathcal I}$ that is efficient relative to $\mathcal W$ and secure against all polynomial-size $\mathcal W$-circuits.
For every uniform construction $\mathcal C$ with $\mathcal C^F\in\mathcal G$, there is a target adversary $\mathcal A^F$ that breaks $\mathcal C^F$ and whose external behavior can be implemented exactly by polynomial-size $\mathcal W$-circuits.
\end{definition}

\begin{lemma}[Transfer]
\label{lem:transfer}
A single-world oracle separation (\cref{def:oracle-sep}) precludes a fully black-box transformation (\cref{def:transformation}).
\end{lemma}

\begin{proof}
Apply \cref{def:transformation} to $F$ and $\mathcal A^F$, and substitute the polynomial-size $\mathcal{W}$-circuit implementations of $F$ and of each fresh copy of $\mathcal A^F$ into the successful reduction $\mathcal R_j$. All target lengths and calls are $\poly(u)$, yielding a polynomial-size $\mathcal{W}$-circuit contradicting source security. \qed
\end{proof}

\subsection{Finite Random Tapes, Resizing, and Notation Summary}
\label{sec:tape-resize}

For uniform sampling from $[m]$, allow $n$ rejection trials of $\lceil\log m\rceil$ fair bits (then a legal default), losing at most $2^{-n}$ in total variation per draw. At finitely many small exceptional lengths, decoding rejects and encoding outputs a fixed valid word. When a construction invokes a source level $u = \lfloor n^\eta \rfloor$ ($0 < \eta \le 1$ rational), a uniform reduction at level $u$ picks a uniform preimage $n$ among the $\Theta(u^{1/\eta - 1})$ valid preimages and uses sign-squaring with an independent local copy at fixed $n$ (as in \cref{app:prf-reduction}) to prevent cancellation across preimages. \Cref{tab:notation} summarizes our notation.

\begin{table}[htbp]
\centering
\caption{Core notation used throughout the paper.}
\label{tab:notation}
\renewcommand{\arraystretch}{1.04}
\footnotesize
\begin{tabular}{@{}
  >{\raggedright\arraybackslash}p{.235\linewidth}@{\hspace{.02\linewidth}}
  >{\raggedright\arraybackslash}p{.745\linewidth}@{}}
\toprule
\textbf{Symbol} & \textbf{Meaning (and primary section)} \\
\midrule
$n,\, q,\, k,\, i,\, R,\, E,\, e$ & Block length, alphabet size, minimum number of survivors, insertion budget, length~ratio $R=(n+i)/k$, total edit budgets $E$ (\cref{sec:contributions}) and $e$ (\cref{sec:edits}) \\
$\mathcal I,\,F,\,\mathcal C^F$ & Source interface, source implementation, target implementation (\cref{sec:bb-defs}) \\
$\mathcal A^F,\,\mathcal R^{F,\mathcal A^F}$ & Target adversary, reduction (\cref{sec:bb-defs}) \\
$u,\, h_u,\, r_u,\, \delta_u$ & Unary level, $\lceil\log(2u)\rceil^2$, maximum search radius, sparsity~\eqref{eq:sparsity} (\cref{sec:oracle-def}) \\
$\ell,\,\delta$ & $\lceil\log n\rceil$, maximum sparsity over long levels (\cref{sec:channel-conds}) \\
$F=(F_u)_{u\ge 1}$ & Random table defining the approximate-search oracle world (\cref{sec:oracle-def}) \\
$\Read,\, \Find,\, \QBF$ & Exact lookup, approximate search with exclusions $\Lambda$, table-free $\QBF$ (\cref{sec:oracle-def}) \\
$\Ch,\, \gap_F(\Ch),\, \hist,\, P_{\hist}$ & Edit channel, detection gap, history, dictionary codeword law (\cref{sec:criterion}) \\
$\mathcal{K},\, \mathcal{K}^*,\, \beta_{\HS},\, p_0$ & Multiscale deletion/insertion operators, HS base, hypercontractive exponent (\cref{sec:edits}) \\
$L_0,\, h,\, P_j(r),\, v_j$ & $\lceil\log(2n)\rceil$, $\lceil\log q\rceil$, zero-bit packets, pads for $F_K(r)$ (\cref{sec:positive}) \\
$\rho_j,\, H_j$ & Packet pads and affine hashes (\cref{sec:high-rate}) \\
\bottomrule
\end{tabular}
\end{table}

%% file: sections/05_criterion.tex
\section{A Fixed-Table Criterion for Approximate-Search Oracles}
\label{sec:criterion}

We define the approximate-search world $\mathcal{W} = (\Read, \Find, \QBF)$ (with a self-contained zero-bit proof in \cref{app:zerobit}), formulate our channel-only \emph{Addresses} and \emph{Contents} bounds, and prove the fixed-table criterion (\cref{thm:criterion}).

\subsection{The Approximate-Search Oracle World \texorpdfstring{$\mathcal{W}$}{W}}
\label{sec:oracle-def}

Following~\cite{Q4sep26}, at each positive level $u \ge 1$ set $h_u = \lceil \log(2u) \rceil^2$ and
\[
  r_u \;=\; \max\Bigl\{0,\; \Bigl\lfloor u\Bigl(\frac{1}{2} - \frac{1}{\lceil\log(2u)\rceil}\Bigr)\Bigr\rfloor\Bigr\}.
\]
In \cref{sec:criterion,app:zerobit}, $F=(F_u)_{u\ge 1}$ denotes the random table used by the source implementations in \cref{lem:source}.
Sample the rows $F_u(v,\iota)\in\{0,1\}^u$ independently and uniformly for all $u\ge 1$ and $v,\iota\in\{0,1\}^{h_u}$, then fix the table.
An \emph{address} is a triple $(u,v,\iota)$ and a \emph{group} fixes $(u,v)$.

The world $\mathcal W$ provides three public gates. Queries to $\Read$ and $\Find$ specify $u$ in unary, so size-$S$ circuits reach only levels $u\le S$. Invalid calls, including those with $j>r_u$, return $\perp$.
\begin{itemize}[leftmargin=1.4em]
  \item $\Read(1^u, v, \iota)$ returns $F_u(v, \iota) \in \{0,1\}^u$.
  \item $\Find(1^u, v, y, j, \Lambda)$ returns the lexicographically first pair $(\iota, F_u(v, \iota))$ with $\iota \notin \Lambda$ (for an explicit exclusion list $\Lambda \subseteq \{0,1\}^{h_u}$) and $\dH(F_u(v, \iota), y) \le j \le r_u$, or $\perp$.
  \item $\QBF$ decides ordinary quantified Boolean formulas without table gates, enabling polynomial-space computation on explicit data.
\end{itemize}
By Hoeffding's inequality on $\mathrm{Bin}(u, 1/2)$, the expected number of matches to any fixed search in a fresh group is at most the \emph{search sparsity}
\begin{equation}
  \label{eq:sparsity}
  \delta_u \;=\; 2^{h_u - u}\sum_{k=0}^{r_u} \binom{u}{k} \;\le\; \exp\bigl(-\Omega(u/\log^2 u)\bigr).
\end{equation}

\begin{lemma}[Sources in $\mathcal{W}$~\cite{Q4sep26}, self-contained proof in \cref{app:zerobit}]
\label{lem:source}
At level $u$, let the secret key be independent uniform $v \in \{0,1\}^{h_u}$ and mask $\mu \in \{0,1\}^u$; encode by $F_u(v, \iota) \oplus \mu$ for fresh uniform $\iota \in \{0,1\}^{h_u}$, and decode at radius $j \le r_u$ by calling $\Find(1^u, v, y \oplus \mu, j, \emptyset)$.
\begin{enumerate}[label=(\alph*), leftmargin=1.8em]
  \item For every fixed table $F$, the deterministic decoder accepts every word in the Hamming ball of radius $j$ around each honest codeword, and the fixed-string soundness error is at most $\delta_u$.
  \item For almost every fixed $F$, this is an ideal secret-key zero-bit PRC (\cref{app:ideal-sub}) against polynomial-size (and even $2^{\Omega(\log^2 u)}$-size) $\mathcal{W}$-circuits simultaneously for all public integer radii $0\le j\le r_u$.
  \item On the same probability-one set of tables $F$, majority expansion yields a single $\QBF$-free universal ordinary binary secret-key zero-bit PRC robust to every fixed memoryless stochastic edit channel of \cref{app:stochastic-proof} and to independent deletions at any fixed real rate $p\in(0,1)$.
\end{enumerate}
\end{lemma}

\begin{remark}[Multi-bit corollary in $\mathcal{W}$]
\label{rem:multibit}
\Cref{thm:edits}(a) needs only the zero-bit sources of \cref{lem:source}.
For fixed rational $p$, Wang and Wang~\cite[Thms.~6.1 and~6.3]{Q4sep26}
also give positive-rate ideal substitution PRCs in $\mathcal W$
(one-observation for $0\le p<1/2$, deterministic entire-ball for $0\le p<1/4$).
We use their rule of sampling uniformly from distinct matching
messages~\cite[Rem.~6.2(i)]{Q4sep26}.
Their construction~\cite[Thm.~6.5]{Q4sep26} gives $\QBF$-free universal
stochastic-edit PRCs for every polynomial-time computable message length
$\ell_{\mathrm{msg}}(n)=o(n)$.

With $h_u=\lceil\log(2u)\rceil^2$ in place of $\lceil\sqrt u\rceil$,
$S=\lfloor 2^{h_u/16}\rfloor$ still dominates every polynomial.
The isolation and search errors satisfy
$O(S^7 2^{-h_u}+S\delta_u)=o(1/S)$, the list cap contributes at most
$2^{h_u+u}\delta_u^u=\exp(-\Omega(u^2/\log^2 u))$, and the Azuma
exponent $S^4$ dominates $S^2\log S$. For the stochastic-edit
construction~\cite[App.~C.2]{Q4sep26}, the smallest inner header level
is $\Theta(n^{1/8})$ and the payload level $N$ is $\Omega(n^{7/10})$.
Both have label length $\Theta(\log^2 n)$, so the $2h_N+1$ hybrid
steps and polynomial simulation overhead preserve security against
polynomial-size circuits. Thus \cref{thm:criterion,lem:transfer} also
give the separation for these sources.
\end{remark}

\subsection{The Channel Criterion}
\label{sec:channel-conds}

Consider an ideal channel $\Ch$ independent of $F$ with fixed input and output lengths $n, n'$ over alphabet $\Sigma$ that maps $U = \U_n$ \emph{exactly} to $U' = \U_{n'}$ (\cref{sec:edits} transfers this to a finite-tape sampler). Malformed encoder outputs on hypothetical reply paths are mapped to a fixed valid word in $\Sigma^n$.

\paragraph{Detection gap.}
Fix an oracle table $F$, a zero-bit encoder and detector, and a joint distribution on the encoding and decoding keys $(ek,sk)$.
Let $X\leftarrow\Enc(ek)$ and draw $Z_0\sim U'$ independently of the keys. Define
\[
  \gap_F(\Ch)=\Pr[\Dec(sk,\Ch(X))=1]-\Pr[\Dec(sk,Z_0)=1].
\]
With honestly generated keys, robustness against $\Ch$ and fixed-string soundness give $\gap_F(\Ch)=1-\negl(n)$.

Disclose all rows at \emph{short levels} $u \le 2^{\lceil\sqrt{\ell}\rceil}$ ($\ell = \lceil\log n\rceil$); since $\max_{u \le 2^{\lceil\sqrt{\ell}\rceil}} h_u = \ell + O(\sqrt{\ell})$, these tables have total size $O(n^{2+o(1)}) = \poly(n)$, while on all remaining \emph{long levels} $u > 2^{\lceil\sqrt{\ell}\rceil}$ the maximum sparsity $\delta = \max \delta_u \le \exp(-\Omega(2^{\sqrt{\ell}}/\ell))$ is negligible in $n$. (Any polynomial-size disclosure of whole levels leaving negligible sparsity works identically.)

\begin{definition}[Addresses and Contents bounds]
\label{def:addr-cont}
Let $\nu$ be a subprobability on $(X, Y)$ with $\nu_X \le U$ pointwise, and generate $Z \leftarrow \Ch(X)$ conditionally independently of $Y$ given $X$ ($Y - X - Z$). Estimators use independent coins, all bounds are uniform over $\nu$ and estimators, and restrictions drop mass without renormalizing. We say $\Ch$ satisfies:
\begin{description}[leftmargin=1.2em]
  \item[Addresses.] For every inverse polynomial $\xi$, there is an inverse polynomial $\tau_0$ such that $\nu[J(Z) = Y] \le \xi$ whenever $Y$ takes values only in long addresses and $J$ (which may abort) satisfies $\Pr[J(U') = a] \le \tau_0$ for all $a \in \supp(Y)$.
  \item[Contents.] Whenever $Y \in \{0,1\}^u$ is a long level-$u$ row value with $\nu_Y \le \U_u$ pointwise, for every estimator $W$, $\nu[\dH(Y, W(Z)) \le r_u] \le \negl(n)$ uniformly over all accessible long levels $2^{\lceil\sqrt{\ell}\rceil} < u \le \poly(n)$.
\end{description}
\end{definition}

\paragraph{What \cref{thm:criterion} provides.}
Separating the oracle/cryptographic layer from the coding/analytic layer, \cref{thm:criterion} converts the two pure channel-only bounds of \cref{def:addr-cont} into a polynomial-time \emph{table-free} $\QBF$ distinguisher breaking every polynomial-size candidate target simultaneously on almost every fixed table $F$ (covering nonuniform advice about $F$, unlike an average-table random-oracle bound).

\begin{theorem}[Fixed-table criterion]
\label{thm:criterion}
Suppose $\Ch$ satisfies the Addresses and Contents bounds (\cref{def:addr-cont}) along an infinite set $\mathcal{N}$. Fix polynomial circuit bounds for an encoder and detector and an integer $a \ge 1$. There is a polynomial-time test using $\QBF$ and samples (and \emph{no} table calls) such that for almost every fixed table $F$, eventually along $\mathcal{N}$, simultaneously for all such circuits and all key distributions, the test has signed distinguishing advantage at least $\gap_F(\Ch) - n^{-a}$ (and, bumping the detector bound by $1$, at least $|\gap_F(\Ch)| - n^{-a}$). Its polynomial bounds depend only on the circuit bounds, $a$, and $\tau_0(\cdot)$; at runtime it neither queries $\Ch$ nor tests membership in $\mathcal{N}$.
\end{theorem}

\subsection{Proof of \cref{thm:criterion}}
\label{sec:criterion-proof}

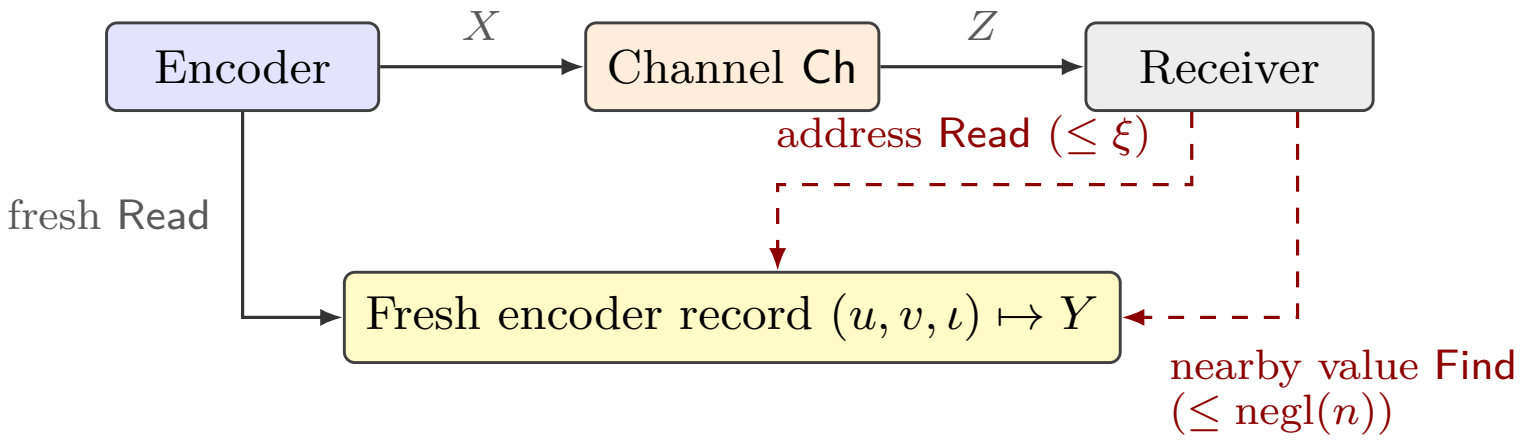
\begin{figure}[t]
\centering
\begin{tikzpicture}[scale=1.0]
  \node[data, minimum width=1.8cm] (enc) {Encoder};
  \node[chan, right=1.35cm of enc, minimum width=1.9cm] (ch) {Channel $\Ch$};
  \node[proc, right=1.35cm of ch, minimum width=1.9cm] (rec) {Receiver};

  \node[focal, below=1.05cm of ch, minimum width=4.8cm] (recbox)
    {Fresh encoder record $(u, v, \iota) \mapsto Y$};

  \draw[arr] (enc.east) -- node[above=1pt, lbl] {$X$} (ch.west);
  \draw[arr] (ch.east) -- node[above=1pt, lbl] {$Z$} (rec.west);

  \draw[arr] (enc.south) |- node[pos=0.25, left=2pt, lbl] {fresh $\Read$} (recbox.west);

  \coordinate (rdrop) at ([xshift=-0.25cm, yshift=-0.48cm]rec.south);
  \coordinate (rtop)  at ([xshift=0.30cm]recbox.north);
  \draw[darr] ([xshift=-0.25cm]rec.south) -- (rdrop) -- (rdrop -| rtop) -- (rtop);
  \node[lbl, text=red!55!black, anchor=south]
    at ($(rdrop)!0.55!(rdrop -| rtop) + (0, 0.04cm)$) {address $\Read$ ($\le \xi$)};

  \draw[darr] ([xshift=0.45cm]rec.south) |- (recbox.east);
  \node[lbl, text=red!55!black, anchor=north west]
    at ([xshift=0.18cm, yshift=-0.08cm]recbox.east) {nearby value $\Find$};
  \node[lbl, text=red!55!black, anchor=north west]
    at ([xshift=0.18cm, yshift=-0.36cm]recbox.east) {($\le \negl(n)$)};
\end{tikzpicture}
\caption{Split vs.\ shared coupling in \cref{clm:excess}. Both parties share the dictionary exposed in $\hist$ and sample fresh records independently in the split run. A first discrepancy requires the split receiver either to $\Read$ a fresh encoder address or to issue a $\Find$ center close to a fresh encoder row value.}
\label{fig:split-shared}
\end{figure}

\paragraph{Two-phase proof roadmap.}
We prove \cref{thm:criterion} in two phases: \emph{Phase~1} (\crefrange{clm:dict}{clm:excess}) replaces the conditional table with a lazy dictionary, trains away heavy addresses, and decouples fresh encoder reads (\cref{fig:split-shared}) to prove $\E[A - A' \mid \hist] \le V_{\hist} + \varepsilon/2$; \emph{Phase~2} (\cref{clm:score,clm:test}) analyzes one martingale score $\overline{\Psi}$ under growing history vs.\ fixed $F$ to certify a table-free $\QBF$-testable witness even against nonuniform circuits.

Fix the circuit bounds and hardwire one pair of keys; let $s_{\mathrm{desc}} = \poly(n)$ bound the combined description bit-length and $Q = \poly(n)$ bound each party's oracle calls on any reply path. Our parameters follow the non-circular chain (with $T, B, L_{\mathrm{smp}}$ all polynomial in $n$):
\begin{center}
\fbox{\parbox{0.94\linewidth}{\footnotesize
$(s_{\mathrm{desc}}, Q, a) \;\to\; \varepsilon = \frac{n^{-a}}{16},\; \xi = \frac{\varepsilon}{4Q^2},\; \tau \le \frac{\tau_0(\xi)}{4} \;\to\; T:\; T\tau, T\varepsilon^2 > (s_{\mathrm{desc}} + n)^2 \;\to\; B = \poly(s_{\mathrm{desc}}, Q, T, n) \;\to\; L_{\mathrm{smp}} = \lceil 4(B+n+1)/\varepsilon^2 \rceil$.
}}
\end{center}
Using the static table $F$ and independent coins/channel randomness across runs, first run the detector $T$ times on fresh uniform inputs from $U'$ (training), then run $T$ scored trials, each generating an encoding $X$, detection $A$ on $Z \leftarrow \Ch(X)$, and separate detection $A'$ on an independent uniform input from $U'$. Expose all short tables and, after each run/trial, all inputs, tapes, calls, answers, and outputs; write $\hist$ for the history immediately before a scored trial.

\paragraph{Phase~1: One-trial decoupling.}
We replace the conditional static table with a lazy dictionary (\cref{clm:dict}), train away heavy detector addresses (\cref{clm:light}), and couple shared vs.\ split runs (\cref{clm:excess}).

\begin{stepclaim}[Conditional dictionary simulation]
\label{clm:dict}
Initialize a dictionary with the disclosed short tables and all rows returned in $\hist$. Define the \emph{dictionary experiment} for the next trial by sampling a fresh uniform row upon each first $\Read$ (saving it) and answering $\Find$ by searching only saved rows. This differs from the conditional static trial given $\hist$ in total variation by at most $\Delta = (4T + 3)Q\delta$.
\end{stepclaim}

\begin{proof}
\emph{Step 1 (Conditional law of unknown rows):} Fix any realizable history $\hist$. Every row returned by a $\Read$ or successful $\Find$ in $\hist$ is fixed to its recorded value, while $\Ch$ contributes a likelihood depending only on recorded words and coins. Conditional on $\hist$, the remaining unknown rows therefore follow their independent uniform product prior $\mu_{\mathrm{unk}}$, conditioned on the event $\mathcal{E}_{\mathrm{past}}$ that no unknown row alters any of the at most $TQ$ training searches or $3TQ$ prior scored-trial searches (either by matching a search that returned $\perp$, or by matching lexicographically earlier than a recorded match).

\emph{Step 2 (Removing past search constraints):} Because all rows recorded in $\hist$ are already fixed to values consistent with $\hist$, under $\mu_{\mathrm{unk}}$ each long-level search in $\hist$ is altered by at least one unknown row with probability at most $\delta$ (by a union bound over unrecorded indices in its group; short-level and malformed searches cost $0$). By a union bound over at most $4TQ$ past searches, $\mu_{\mathrm{unk}}(\mathcal{E}_{\mathrm{past}}^c) \le 4TQ\delta$. For any distribution $\mu$ and event $E$ with $\mu(E) > 0$, $\TV(\mu, \mu(\cdot \mid E)) = \sum_{x \in E}(\mu(x)/\mu(E) - \mu(x)) = 1 - \mu(E) = \mu(E^c)$. Dropping $\mathcal{E}_{\mathrm{past}}$ therefore shifts the conditional law of unknown rows by at most $4TQ\delta$ in total variation.

\emph{Step 3 (Lazy coupling):} Starting from $\mu_{\mathrm{unk}}$ on unknown rows, couple the static and dictionary trials by lazily sampling each unknown row upon its first $\Read$. Along the dictionary path, all unsaved rows remain independent and uniform, so each of the at most $3Q$ new searches hits an unsaved row with probability at most $\delta$ (total $\le 3Q\delta$). Summing gives $\Delta = (4T + 3)Q\delta = \negl(n)$. \qed
\end{proof}

\Needspace{4\baselineskip}
\begin{stepclaim}[Training makes unknown addresses light]
\label{clm:light}
For fixed $F$, call an address $a$ \emph{heavy} if its static detector read probability $r_a(F)$ on $U'$ exceeds $\tau$; call a pre-trial history $\hist_t$ \emph{bad} if $\Pr_{F \mid \hist_t}[\text{some heavy address for } F \text{ remains unknown in } \hist_t] > \tau$. Under the joint law of $F$ and the training/trial transcripts, the probability of ever seeing a bad history before the $T$ scored trials is at most
\begin{equation}
  \label{eq:bad-hist}
  T Q \tau^{-2} \exp(-T\tau).
\end{equation}
At every good history $\hist$, the dictionary detector on $U'$ reads every unknown address with probability at most $2\tau + \Delta \le 3\tau < \tau_0$ for large $n$.
\end{stepclaim}

\begin{proof}
For every fixed $F$, at most $Q/\tau$ addresses are heavy; training misses any fixed heavy address with probability at most $(1-\tau)^T \le \exp(-T\tau)$, so $\Pr_{\text{train}}[\text{some heavy address missed} \mid F] \le (Q/\tau)\exp(-T\tau)$, and averaging over $F$ gives $\Pr_{F, \text{train}}[\text{some heavy address missed}] \le (Q/\tau)\exp(-T\tau)$. Since known addresses only grow, the same joint bound holds for the event $M_t$ that some heavy address for $F$ remains unknown in $\hist_t$. By Markov's inequality over $\hist_t$, $\Pr_{\hist_t}[\Pr_{F \mid \hist_t}[M_t \mid \hist_t] > \tau] \le \tau^{-1}\Pr_{F,\hist_t}[M_t] \le Q\tau^{-2}\exp(-T\tau)$, and a union bound over $t \in [T]$ yields~\eqref{eq:bad-hist}. At a good history $\hist_t$, every unknown address $a$ satisfies $r_a(F) \le \tau$ on $\neg M_t$, so $\E_{F \mid \hist_t}[r_a(F) \mid \hist_t] \le \tau\,\Pr_{F \mid \hist_t}[\neg M_t \mid \hist_t] + \Pr_{F \mid \hist_t}[M_t \mid \hist_t] \le 2\tau$, and \cref{clm:dict} adds at most $\Delta$. \qed
\end{proof}

\begin{stepclaim}[Excess-mass bound for one trial]
\label{clm:excess}
Let $P_{\hist}$ be the dictionary encoder's codeword law from $\hist$, $H_{\hist} = \{x : P_{\hist}(x) > U(x)\}$, and $V_{\hist} = P_{\hist}(H_{\hist}) - U(H_{\hist}) = \TV(P_{\hist}, U)$. At any good history $\hist$, for large $n$,
\begin{equation}
  \label{eq:excess}
  \E[A - A' \mid \hist] \;\le\; V_{\hist} + \frac{\varepsilon}{2}.
\end{equation}
\end{stepclaim}

\begin{proof}
Work conditionally on $\hist$ in the dictionary experiment, retaining each encoding $x \in \supp(P_{\hist})$ with probability $\min(1, U(x)/P_{\hist}(x))$. Exactly $V_{\hist}$ mass is removed, and the retained word and channel-output marginals satisfy $\nu_X \le U$ and $\nu_Z \le U'$. Couple two detector runs using the same encoder, retention coin, $Z$, and detector coins (\cref{fig:split-shared}): in the \emph{split run}, the detector starts from $\hist$ and draws fresh rows independently (so its acceptance on retained mass is at most its uniform acceptance $p_0$); in the \emph{shared run} (acceptance $p_s$ before retention), we add the encoder's fresh long records to the detector's initial dictionary and use the split run's rows elsewhere.

Because in the dictionary experiment the encoder's $\Find$ queries search only already-saved rows, every fresh long record created by the encoder comes exclusively from a fresh $\Read$. Comparing the shared and split detectors step by step, their execution remains identical until a first oracle call receives a different answer. Since the two dictionaries differ \emph{only} by the encoder's fresh long $\Read$ records, a first difference must be either: (i)~a split $\Read$ querying the exact address of a fresh long encoder $\Read$, or (ii)~a split $\Find(1^u, v, y, j, \Lambda)$ at some accessible long level $u$ whose answer changes when the encoder's fresh records are added---whether turning $\perp$ into a match or shifting the lexicographically first match to an earlier fresh encoder record---which in either case requires some fresh level-$u$ encoder $\Read$ value $Y$ to satisfy $\dH(Y, y) \le j \le r_u$ (regardless of $v$ or $\Lambda$).

Crucially, in the split run, all detector coins and detector-side fresh dictionary rows are sampled independently of the encoder's fresh records; given $\hist$, the split detector's $k$-th call therefore defines a valid channel-only estimator depending only on $Z$ and independent coins. Fix any call pair $(i, k) \in [Q]^2$:
\begin{itemize}[leftmargin=1.4em]
  \item For~(i), restrict to a fresh long $i$-th encoder read (address $Y$); the $k$-th split read defines an estimator $J(Z)$ whose lightness on unknown addresses $\supp(Y)$ holds by \cref{clm:light}, costing at most $\xi$ (total $Q^2\xi$).
  \item For~(ii), fix an accessible long level $u$ and restrict to a fresh level-$u$ $i$-th encoder read (value $Y$). Before sampling $Y$, the read decision is fixed and $Y \sim \U_u$; subsequent restrictions only lower mass, so $\nu_Y \le \U_u$. Applying the Contents bound (\cref{def:addr-cont}) to the $k$-th split search center $W(Z)$ (ignoring labels and exclusions) and summing over $Q^2$ pairs and $\poly(n)$ levels costs $\negl(n)$.
\end{itemize}
Applying \cref{clm:dict} to the channel marginal $A$ and separately to the uniform marginal $A'$ (costing $(4T+1)Q\delta \le \Delta$) yields
\begin{align*}
  \E[A \mid \hist] \;\le\; p_s + \Delta
  &\;\le\; p_0 + V_{\hist} + Q^2\xi + \negl(n) + \Delta \\
  &\;\le\; \E[A' \mid \hist] + V_{\hist} + Q^2\xi + \negl(n) + 2\Delta.
\end{align*}
Since $Q^2\xi = \varepsilon/4$, this gives~\eqref{eq:excess} for large $n$. \qed
\end{proof}

\paragraph{Phase~2: Fixing one table and building the $\QBF$ test.}
\Cref{clm:score} analyzes one score $\Psi_t$ under growing history vs.\ fixed $F$ to certify a table-free predicate $P \in \mathcal{P}$, which \cref{clm:test} tests empirically with one $\QBF$ gate.

\begin{stepclaim}[One score certifies a fixed-table witness]
\label{clm:score}
Let $\mathcal{P}$ consist of all table-free sampler circuits (with ordinary $\QBF$ gates) of description length at most $B$, large enough to contain every $P_{\hist}$ above. Put $H_P = \{x : P(x) > U(x)\}$ and $W_F = \max_{P \in \mathcal{P}} (\Pr_F[X \in H_P] - U(H_P))$. For almost every fixed $F$, eventually along $\mathcal{N}$, every hardwired circuit pair within the size bounds satisfies $\gap_F(\Ch) \le W_F + 3\varepsilon$.
\end{stepclaim}

\begin{proof}
In each static trial $t \in [T]$, set $\Psi_t = A_t - A'_t - \ind{X_t \in H_{\hist_t}} + U(H_{\hist_t}) \in [-2, 2]$ and $\overline{\Psi} = \frac{1}{T}\sum_{t=1}^T \Psi_t$.

\emph{Conditional on $\hist_t$:} At a good history, \cref{clm:dict,clm:excess} give $\E[\Psi_t \mid \hist_t] \le V_{\hist_t} + \varepsilon/2 - V_{\hist_t} + \Delta \le \varepsilon$. Zeroing $\Psi_t$ on bad histories preserves the conditional upper bound $\varepsilon$ everywhere; Azuma's inequality plus~\eqref{eq:bad-hist} gives $\Pr[\overline{\Psi} > 2\varepsilon] \le \exp(-\Omega(T\varepsilon^2)) + TQ\tau^{-2}\exp(-T\tau)$.

\emph{Conditional on $F$:} Given $F$ and $\hist_t$, $H_{\hist_t}$ is fixed prior to trial $t$ while the stateless circuits draw fresh independent coins on $F$. Hence on \emph{every} history (good or bad), $\E[\Psi_t \mid F, \hist_t] = \gap_F(\Ch) - (\Pr_F[X \in H_{\hist_t}] - U(H_{\hist_t})) \ge \gap_F(\Ch) - W_F$, so $\E[\overline{\Psi} \mid F] \ge \gap_F(\Ch) - W_F$.

For any random variable $Z \le 2$ and $\varepsilon > 0$, splitting $\E[Z \mid F] \le 2\varepsilon + 2\Pr[Z > 2\varepsilon \mid F]$ gives $\Pr_F[\E[Z \mid F] > 3\varepsilon] \le (2/\varepsilon)\Pr[Z > 2\varepsilon]$. Applying this to $Z = \overline{\Psi}$ with the polynomial choice $T\tau, T\varepsilon^2 > (s_{\mathrm{desc}} + n)^2$ ensures that $2^{s_{\mathrm{desc}}} \cdot (2/\varepsilon)\bigl(\exp(-\Omega(T\varepsilon^2)) + TQ\tau^{-2}\exp(-T\tau)\bigr)$ is summable over $n \in \mathcal{N}$, covering all $2^{s_{\mathrm{desc}}}$ circuit-and-key descriptions simultaneously (including pairs chosen with nonuniform advice about $F$). \qed
\end{proof}

\Needspace{3\baselineskip}
\begin{stepclaim}[From witness to a table-free $\QBF$ test]
\label{clm:test}
On $L_{\mathrm{smp}} = \lceil 4(B + n + 1)/\varepsilon^2 \rceil$ samples $x_1, \dots, x_{L_{\mathrm{smp}}}$, accept iff some valid $P \in \mathcal{P}$ has $\frac{1}{L_{\mathrm{smp}}}\sum_{k=1}^{L_{\mathrm{smp}}} \ind{x_k \in H_P} > U(H_P) + \varepsilon$. This polynomial-time $\QBF$ test makes no table calls and achieves signed advantage at least $\gap_F(\Ch) - n^{-a}$ whenever \cref{clm:score} holds.
\end{stepclaim}

\begin{proof}
Evaluating a size-$B$ circuit $P$ that may itself contain ordinary $\QBF$ gates on a fixed tape takes $O(B)$ space (storing each gate's output bit and reusing an $O(B)$ work tape for each $\QBF$ gate, as $\mathsf{PSPACE}^{\mathsf{PSPACE}} = \mathsf{PSPACE}$); enumerating tapes, words, and descriptions runs in $\poly(B, n, L_{\mathrm{smp}})$ space, hence in polynomial time with a single $\QBF$ gate (whose size bound depends only on $(s_{\mathrm{desc}}, Q, a)$ and $\tau_0(\cdot)$, never on $F$). Under $U^{L_{\mathrm{smp}}}$, Hoeffding and a union bound over $|\mathcal{P}| \le 2^{B+1}$ bound acceptance by $\exp(-n)$. For fixed $F$ and keys, acceptance is at least $1 - \exp(-n)$ whenever $W_F > 2\varepsilon$, hence always at least $W_F - 2\varepsilon - \exp(-n)$. Subtracting $\exp(-n)$, applying \cref{clm:score} ($\varepsilon = n^{-a}/16$), and averaging over keys gives signed advantage $\ge \gap_F(\Ch) - n^{-a}$. Since the test depends only on the size bound (not on $\Dec$), increasing the detector bound by $1$ covers $\overline{\Dec} = 1 - \Dec$ simultaneously, yielding the absolute-gap bound. \qed
\end{proof}

%% file: sections/06_edits.tex
\section{Multiscale Deletions and Necessity in \cref{thm:edits}}
\label{sec:edits}

Assume that~\eqref{eq:alphabet-cond} fails. We construct a polynomial-time oblivious edit channel satisfying both Addresses and Contents (\cref{def:addr-cont}), completing \cref{thm:edits}(a) via \cref{thm:criterion}.

Recall that $2 \le q \le \poly(n)$ and that the length ratio is $R=(n+i)/k$.
Pick a rational $c > 0$ small enough that $q^c \le n^{1/4}$ eventually and $R \ge q^{2c}$ on an infinite set $\mathcal{N}$ (or on all sufficiently large $n$ when $\log R = \Omega(\log q)$ eventually). On each $n \in \mathcal{N}$, at least one of $n/k \ge q^c$ or $1 + i/n \ge q^c$ holds:
\begin{itemize}[leftmargin=1.4em]
  \item \emph{Deletion branch} (taken whenever $n/k \ge q^c$): delete from $N = n$ down to $N' = \lceil n q^{-c} \rceil \ge k$ (deterministically deleting $N - N' \le n - k$ symbols).
  \item \emph{Insertion branch} (taken otherwise when $1 + i/n \ge q^c$): insert uniform symbols from $N' = n$ up to $N = \lfloor n q^c \rfloor \le n + i$ (deterministically inserting $N - N' \le i$ symbols).
\end{itemize}
Outside this range (and at small exceptional lengths), use the identity. All comparisons use exact integer powers in polynomial time. In either branch, $N' \le N q^{-c} + 1$ and $N \le n^{5/4}$ eventually; we analyze $n \in \mathcal{N}$ below. (For a binary or bounded alphabet with total edit budget $e$ that is not $o(n)$, setting $i = 0$ and $k = n - \min(e, \lfloor n/2 \rfloor)$ forces $n/k \ge 1 + \Omega(1) \ge q^c$ along an infinite subsequence, so oblivious deletions alone suffice.)

\subsection{Spreading the Locations of Survivors}
\label{sec:multiscale}

Define a random increasing survivor map $\pi : [N'] \to [N]$ using $M_{\mathrm{surv}} = \lceil N q^{-c/2} \rceil$ and $L_{\mathrm{sc}} = 1 + \lfloor \log N \rfloor$. Since $N q^{-c/2} \ge n^{7/8} \to \infty$ and $q^{-c/2} \le 2^{-c/2} < 1$, for large $n \in \mathcal{N}$ we have
\begin{equation}
  \label{eq:surv-params}
  \frac{M_{\mathrm{surv}}}{N} \;\le\; q^{-c/3}
  \qquad\text{and}\qquad
  M_{\mathrm{surv}} - N' \;=\; \Omega_c(M_{\mathrm{surv}}).
\end{equation}

Following the deletion counter of~\cite[Def.~4.6]{Gup24} and the multiscale patterns of~\cite{BCGLZZ25}, place two independent request sets on $[N]$: (1)~put $1$ request at each position of a uniform subset of size $N - M_{\mathrm{surv}}$; and (2)~independently, for every scale $0 \le j < L_{\mathrm{sc}}$ and every start $1 + k 2^j \le N$ ($k \ge 0$), place an independent uniform integer number of requests from $\{0, \dots, M_j\}$ where $M_j = \lfloor (M_{\mathrm{surv}} - N')2^j / (4 N L_{\mathrm{sc}}) \rfloor$. Scan $1, \dots, N$ from left to right adding requests to a counter initialized at $0$: when positive, delete the symbol and decrement the counter; otherwise emit the symbol. Keep the first $N'$ emissions. Since at most $2N/2^j$ starts exist at scale $j$, multiscale requests total at most $(M_{\mathrm{surv}} - N')/2$, so at least $N'$ symbols are always emitted (deterministically, on every realization of the requests).

Let $\mathcal{K}$ send functions of the output to their conditional expectations given the input, with respect to uniform measures and a real orthonormal product basis on $\Sigma^N, \Sigma^{N'}$ built from single-symbol basis functions starting with $\phi_0 \equiv 1$. Degree counts nonconstant factors, and $\norm{\cdot}_{\HS}$ is the Hilbert--Schmidt norm.

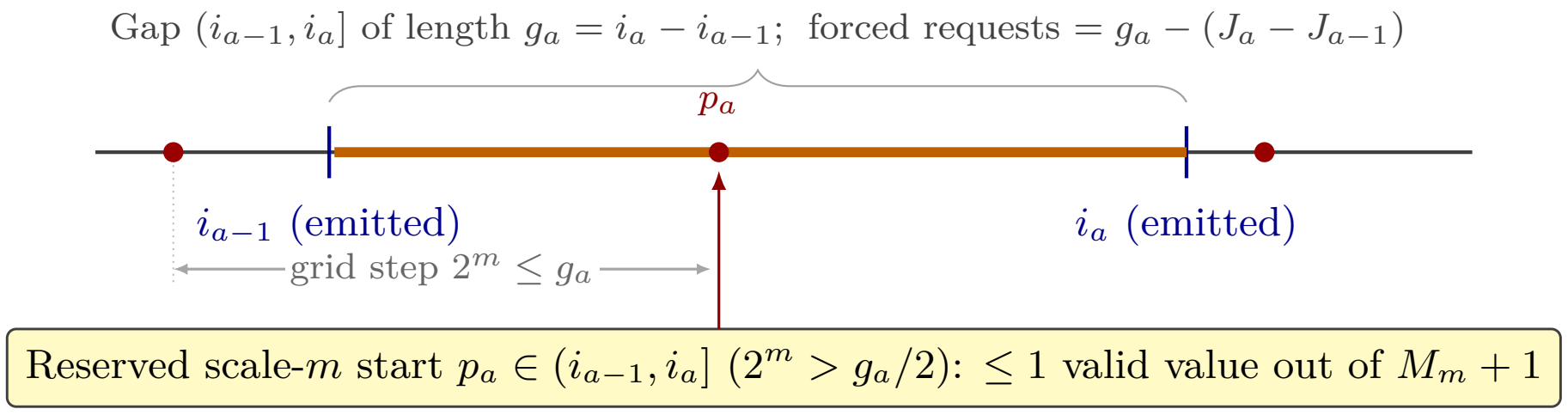
\begin{figure}[t]
\centering
\begin{tikzpicture}[scale=1.0]
  \draw[thick, black!75] (0,0) -- (10.6,0);

  \draw[thick, blue!55!black] (1.8, 0.20) -- (1.8, -0.20);
  \node[below=2pt, font=\footnotesize, text=blue!55!black] at (1.8, -0.20) {$i_{a-1}$ (emitted)};

  \draw[thick, blue!55!black] (8.4, 0.20) -- (8.4, -0.20);
  \node[below=2pt, font=\footnotesize, text=blue!55!black] at (8.4, -0.20) {$i_a$ (emitted)};

  \draw[line width=2.2pt, orange!75!black] (1.84, 0) -- (8.4, 0);

  \draw[decorate, decoration={brace, amplitude=7pt, raise=3pt}, gray!75]
    (1.8, 0.28) -- (8.4, 0.28);
  \node[above=11pt, font=\scriptsize, text=black!75] at (5.1, 0.28)
    {Gap $(i_{a-1}, i_a]$ of length $g_a = i_a - i_{a-1}$;\; forced requests $= g_a - (J_a - J_{a-1})$};

  \foreach \x in {0.6, 4.8, 9.0} {
    \fill[red!60!black] (\x, 0) circle (2.2pt);
  }
  \node[above=3pt, font=\scriptsize, text=red!55!black] at (4.8, 0.04) {$p_a$};

  \draw[gray!50, densely dotted] (0.6, -0.10) -- (0.6, -1.00);
  \draw[{Latex[length=1.1mm,width=0.9mm]}-{Latex[length=1.1mm,width=0.9mm]}, semithick, gray!70]
    (0.6, -0.90) -- (4.74, -0.90);
  \node[dimlbl] at (2.67, -0.90) {grid step $2^m \le g_a$};

  \node[focal, minimum height=0.50cm] (res) at (5.3, -1.66)
    {Reserved scale-$m$ start $p_a \in (i_{a-1}, i_a]$ ($2^m > g_a/2$): $\le 1$ valid value out of $M_m + 1$};
  \draw[arr, draw=red!55!black] (4.8, -1.36) -- (4.8, -0.14);
\end{tikzpicture}
\caption{Gap reservation in Step~2 of \cref{lem:two-norms}. On $\pi(J) = I$, the counter vanishes at each emitted position $i_a$, fixing the total requests in each disjoint gap $(i_{a-1}, i_a]$. Taking $m = \lfloor\log g_a\rfloor$ guarantees a scale-$m$ start $p_a \in (i_{a-1}, i_a]$ whose independent count has at most one valid value given all other requests.}
\label{fig:deletion-gap}
\end{figure}

\paragraph{Why we need \emph{two} simultaneous norms (\cref{lem:two-norms}) and relation to~\cite{Gup24,BCGLZZ25}.}
Prior insertion/deletion LDC lower bounds~\cite{BCGLZZ25,Gup24} introduced multiscale deletion patterns and the left-to-right deletion counter (\cite[Def.~4.6]{Gup24}) to spread small query tuples over a fixed alphabet. Here, proving Contents under approximate search $\Find$ over an arbitrary growing alphabet $[q]$ requires ruling out low-degree Fourier correlation with an unknown $u$-bit row $Y$---which an operator-norm bound alone cannot prevent. \Cref{lem:two-norms} contributes \emph{simultaneous} arbitrary-alphabet $q$ operator-norm ($\norm{\mathcal{K}_j}_{2\to 2}^2 \le q^{-cj/3}$) and Hilbert--Schmidt-norm ($\norm{\mathcal{K}_j}_{\HS}^2 \le (C_c q(1+\log N)^2)^j$) bounds on every degree-$j$ block via gap reservation (\cref{fig:deletion-gap}), together with the exact uniform-insertion adjoint $\mathcal{K}^*$ covering both branches at once.

\begin{lemma}[Two norms]
\label{lem:two-norms}
The operator $\mathcal{K}$ preserves degree. For a constant $C_c > 0$ depending only on $c$ and $\beta_{\HS} = C_c q (1 + \log N)^2 \ge 1$, each degree-$j$ block satisfies
\begin{equation}
  \label{eq:two-norms}
  \norm{\mathcal{K}_j}_{2 \to 2}^2 \;\le\; q^{-cj/3},
  \qquad
  \norm{\mathcal{K}_j}_{\HS}^2 \;\le\; \beta_{\HS}^j.
\end{equation}
The adjoint $\mathcal{K}^*$ is a pure uniform-symbol insertion channel with identical bounds, inserting deterministically $N - N'$ symbols on every realization.
\end{lemma}

\begin{proof}
For each ordered list of $j$ nonconstant factors, $\mathcal{K}_j$ has a block $P^{(j)}$ on increasing $j$-tuples with entries $p_{I,J} = \Pr[\pi(J) = I]$.

\emph{Step 1: Survival.} Column sums equal $1$. Any position in $I$ receiving a single request from set~(1) enters the scan with counter $\ge 1$ and is therefore deleted rather than emitted; hence $I \subseteq \mathrm{im}(\pi)$ requires the uniform subset of $N - M_{\mathrm{surv}}$ single requests to be disjoint from $I$, giving row sum $\Pr[I \subseteq \mathrm{im}(\pi)] \le \binom{M_{\mathrm{surv}}}{j}/\binom{N}{j} \le (M_{\mathrm{surv}}/N)^j$. Weighted Cauchy--Schwarz per row followed by summing columns gives $\norm{\mathcal{K}_j}_{2\to 2}^2 \le (M_{\mathrm{surv}}/N)^j \le q^{-cj/3}$ by~\eqref{eq:surv-params}.

\emph{Step 2: One forced count per gap.} Write $I = (i_1 < \dots < i_j)$, $i_0 = J_0 = 0$, and $g_a = i_a - i_{a-1}$. On $\pi(J) = I$, each $i_a$ is emitted at output rank $J_a \le N'$, so the counter is $0$ immediately after $i_a$ while $i_a - J_a$ deletions occurred in $[1, i_a]$; hence total requests in $[1, i_a]$ equal $i_a - J_a$, and total requests in each disjoint gap $(i_{a-1}, i_a]$ must equal $g_a - (J_a - J_{a-1})$ (unaffected by later requests or by truncating to the first $N'$ emissions, since we impose only necessary conditions for $p_{I,J}$). Set $m_a = \lfloor\log g_a\rfloor < L_{\mathrm{sc}}$ ($2^{m_a} \le g_a < 2^{m_a+1}$). The scale-$m_a$ grid $\{1 + k 2^{m_a}\}$ has step $2^{m_a} \le g_a$, so $(i_{a-1}, i_a]$ contains a start $p_a$ (\cref{fig:deletion-gap}; the boundary case $p_a = i_a$ still lies inside $(i_{a-1}, i_a]$). Because the gaps $(i_{a-1}, i_a]$ are pairwise disjoint, the $j$ reserved starts $p_1, \dots, p_j$ are distinct and their counts are mutually independent. Conditioning on all other counts and the uniform subset leaves at most one valid value in $\{0, \dots, M_{m_a}\}$ for each reserved count. Because
\[
  M_{m_a} + 1 \;=\; \left\lfloor \frac{(M_{\mathrm{surv}} - N')2^{m_a}}{4 N L_{\mathrm{sc}}} \right\rfloor + 1
  \;>\; \frac{(M_{\mathrm{surv}} - N') 2^{m_a}}{4 N L_{\mathrm{sc}}}
  \;>\; \frac{(M_{\mathrm{surv}} - N') g_a}{8 N L_{\mathrm{sc}}}
\]
even when $M_{m_a} = 0$, and no conditioning on survival occurred, we obtain $p_{I,J} \le \prod_{a=1}^j \frac{8 N L_{\mathrm{sc}}}{(M_{\mathrm{surv}} - N') g_a}$.

\emph{Step 3: Summing squares.} Multiplying by the row sum $(M_{\mathrm{surv}}/N)^j$ cancels $M_{\mathrm{surv}}/N$ against $N/(M_{\mathrm{surv}} - N')$ up to $O_c(1)$ by~\eqref{eq:surv-params}. Summing over positive gap tuples $(g_1, \dots, g_j) \in [N]^j$ via $\sum_{g=1}^N 1/g \le 1 + \ln N$ and over $(q-1)^j$ blocks proves the second bound in~\eqref{eq:two-norms}.

For uniform input $X \sim \U_N$, the output $Z$ is uniform on $\Sigma^{N'}$ for every fixed $\pi$, so $\pi$ is independent of $Z$. Since $\pi : [N'] \to [N]$ always emits at least $N'$ symbols, its image has exact size $N'$ on every realization; the reverse conditional law draws $\pi$, places the $N'$ input symbols at $\mathrm{im}(\pi)$, and fills the remaining $N - N'$ positions with independent uniform symbols (deterministically inserting $N - N'$ symbols), and its blocks are $\mathcal{K}_j^*$. \qed
\end{proof}

\subsection{Exact Addresses via Uniform Hypercontractivity}
\label{sec:addresses}

Put $\mathcal{S} = \mathcal{K}$ or $\mathcal{K}^*$. We prove that for some $1 < p_0 < 2$ depending \emph{only on $c$},
\begin{equation}
  \label{eq:hyper}
  \norm{\mathcal{S} f}_2 \;\le\; \norm{f}_{p_0}.
\end{equation}
For a single uniform symbol on $[q]$, we use the one-sided Ball--Carlen--Lieb-type inequality (proved directly below; cf.~\cite{BCL94})
\[
  \norm{f}_{p_0}^2 \;\ge\; (\E f)^2 + (p_0 - 1)\norm{f - \E f}_{p_0}^2 \;\ge\; (\E f)^2 + (p_0 - 1) q^{1 - 2/p_0}\Var(f).
\]
Indeed, setting $g = f - \E f$ and $h(t) = \norm{\E f + tg}_{p_0}^2$ (the cases $g \equiv 0$ or $\E f = 0$ are immediate), we have $h'(0) = 0$ and, away from the finitely many zero crossings of $u = \E f + tg$,
\begin{align*}
  h''(t)
  &\;=\; 2(2 - p_0)\norm{u}_{p_0}^{2 - 2p_0}\bigl(\E[|u|^{p_0 - 2} u g]\bigr)^2
    + 2(p_0 - 1)\norm{u}_{p_0}^{2 - p_0}\E\bigl[|u|^{p_0 - 2} g^2\bigr] \\
  &\;\ge\; 2(p_0 - 1)\norm{g}_{p_0}^2,
\end{align*}
dropping the nonnegative first term (as $p_0 < 2$) and applying H\"older to the second; integrating twice across zero crossings gives the first inequality, and finite norm comparison gives the second. Choose $p_0 \in (1, 2)$ close enough to $2$ that $2/p_0 - 1 < c/3$ and $p_0 - 1 \ge 2^{2/p_0 - 1 - c/3}$; monotonicity in $q \ge 2$ then yields $(p_0 - 1) q^{1 - 2/p_0} \ge q^{-c/3}$ uniformly for all $q \ge 2$. Thus retaining a symbol with probability $q^{-c/6}$ and resampling otherwise contracts $L^{p_0}$ to $L^2$. Tensorizing by Minkowski ($\norm{\norm{f}_{p_0, x}}_{2, y} \le \norm{\norm{f}_{2, y}}_{p_0, x}$) bounds $\sum_j q^{-cj/3}\norm{f_j}_2^2 \le \norm{f}_{p_0}^2$, dominating $\norm{\mathcal{S}f}_2^2$ by \cref{lem:two-norms} and proving~\eqref{eq:hyper}.

For the Addresses bound of \cref{def:addr-cont}, set $f_a(x) = \nu(x, a)/U(x)$ and $g_a(z) = \Pr[J(z) = a]$ over $a \in \supp(Y)$. Then $\sum_a \norm{f_a}_2^2 \le 1$ and $\sum_a \norm{g_a}_{p_0}^2 \le \sum_a (\E g_a)^{2/p_0} \le \tau_0^{2/p_0 - 1}$, so Cauchy--Schwarz and~\eqref{eq:hyper} give
\[
  \nu\bigl[J(Z) = Y\bigr] \;=\; \sum_a \ip{f_a}{\mathcal{S} g_a} \;\le\; \tau_0^{1/p_0 - 1/2},
\]
yielding the required inverse polynomial $\tau_0 = \xi^{1/(1/p_0 - 1/2)}$ for every $\xi$.

\subsection{Approximate Contents via High Moments}
\label{sec:contents}

\paragraph{Balancing high and low degrees for Contents (\cref{lem:contents}).}
Equipped with both norms from \cref{lem:two-norms}, we now bound the probability that any channel-only estimator $W(Z)$ lands within Hamming distance $r_u$ (i.e., inner product $\ge \varphi u$) of a fresh random row $Y \in \{-1, +1\}^u$. Expanding the $2m$-th moment in Walsh characters and splitting at a threshold degree $j$ creates an exact trade-off: degrees $> j$ decay exponentially via the operator norm $q^{-c(j+1)/6}$, while degrees $\le j$ are suppressed by $(2m/u)^{m/2}\sqrt{(j+1)\beta_{\HS}^j}$ via the Hilbert--Schmidt norm.

\begin{lemma}[Recovery of a random record]
\label{lem:contents}
In the Contents experiment of \cref{def:addr-cont}, identify bits with signs in $\{-1, +1\}^u$. For every integer $m \ge 1$, integer $j \ge 0$, and $0 < \varphi \le 1$,
\begin{equation}
  \label{eq:contents-moment}
  \nu\bigl[\ip{Y}{W(Z)} \ge \varphi u\bigr]
  \;\le\; \varphi^{-2m} \left[\left(\frac{2m}{u}\right)^{m/2}\sqrt{(j + 1)\beta_{\HS}^j} \;+\; q^{-c(j+1)/6}\right].
\end{equation}
\end{lemma}

\begin{proof}
\emph{Step 1: Character expansion.} Define $(Af)(x) = \sum_y \nu(x,y)f(y)/U(x)$; Cauchy--Schwarz and the two marginal bounds $\nu_X \le U, \nu_Y \le \U_u$ give $\norm{Af}_2^2 \le \sum_y \nu_Y(y)f(y)^2 \le \norm{f}_2^2$, so $A$ is a contraction. Letting $\chi_I(y) = \prod_{a \in I} y_a$ and $v_I(z) = \E[\chi_I(W(z))]$ (so $\norm{v_I}_2 \le 1$), expanding the $2m$-th moment yields
\[
  \int \left(\frac{\ip{Y}{W(Z)}}{u}\right)^{2m} d\nu \;=\; \E_I \ip{A\chi_I}{\mathcal{S} v_I},
\]
where $I \subseteq [u]$ is the set of indices with odd multiplicity among $2m$ independent uniform draws from $[u]$.

\emph{Step 2: Largest atom.} Averaging over uniform signs $y \in \{-1, 1\}^u$ gives
\[
  \Pr[I = J] \;=\; \E_y\Bigl[\chi_J(y)\Bigl(\frac{1}{u}\sum_{a=1}^u y_a\Bigr)^{2m}\Bigr] \;\le\; \Pr[I = \emptyset]
\]
by nonnegativity. Every all-even draw pairs into $m$ equal pairs, so a union bound over at most $(2m-1)!! \le (2m)^m$ pairings gives $\max_J \Pr[I = J] \le (2m/u)^m$.

\emph{Step 3: Splitting degrees.} Degrees above $j$ contribute at most $\norm{\mathcal{S}_{>j}}_{2\to 2} \le q^{-c(j+1)/6}$ by \cref{lem:two-norms}. For degrees at most $j$, Cauchy--Schwarz and $\norm{v_J}_2 \le 1$ give
\begin{align*}
  \sum_J \Pr[I = J]\,\bigl|\ip{\mathcal{S}_{\le j}^* A\chi_J}{v_J}\bigr|
  &\;\le\; \left(\max_J \Pr[I = J] \sum_J \norm{\mathcal{S}_{\le j}^* A\chi_J}_2^2\right)^{1/2} \\
  &\;\le\; \left(\frac{2m}{u}\right)^{m/2} \norm{\mathcal{S}_{\le j}}_{\HS},
\end{align*}
since $\{\chi_J\}$ is orthonormal and $A$ is a contraction. Because $\beta_{\HS} \ge 1$,~\eqref{eq:two-norms} gives $\norm{\mathcal{S}_{\le j}}_{\HS}^2 = \sum_{r=0}^j \norm{\mathcal{S}_r}_{\HS}^2 \le (j + 1)\beta_{\HS}^j$, and Markov's inequality yields~\eqref{eq:contents-moment}. \qed
\end{proof}

\paragraph{Completing necessity in \cref{thm:edits}(a).}
Take $m = \ell$ and $j = \lfloor 2\ell(\log\ell)^2 / \log q \rfloor$. Every accessible long level has $\log u \ge \sqrt{\ell}$ and $\varphi = 1 - 2r_u/u = \Omega(1/\ell)$, so $\log(\varphi^{-2\ell}) = O(\ell\log\ell)$. Since $\log \beta_{\HS} = O(\log q + \log\ell)$, the binary logarithms of the two terms on the right-hand side of~\eqref{eq:contents-moment} are at most
\[
  -\frac{\ell}{2}\sqrt{\ell} + O\bigl(\ell(\log\ell)^3\bigr)
  \qquad\text{and}\qquad
  -\Omega_c\bigl(\ell(\log\ell)^2\bigr),
\]
both negligible uniformly over accessible long levels. \Cref{thm:criterion} applies to the exact kernel $\Ch$. Its finite-tape implementation $\Chhat$ (\cref{sec:tape-resize}, with a legal fallback of the same output length $n'$) satisfies
\[
  \bigl|\gap_F(\Chhat) - \gap_F(\Ch)\bigr|
  \;\le\; 2\sup_x \TV\bigl(\Chhat(x),\, \Ch(x)\bigr) \;=\; \negl(n)
\]
(bounding both $\TV(\Chhat(X), \Ch(X))$ and $\TV(\Chhat(U), \Ch(U))$ separately, since $\Chhat(U)$ need not equal $\Ch(U) = U'$ exactly; e.g., a bounded fair-bit tape cannot map $\U_n$ to $\U_{n+1}$ exactly over a ternary alphabet since $3^{n+1} \nmid 3^n 2^k$). Intersecting probability-one events over the countably many efficient profiles, rational $c$, circuit bounds, and exponents $a$, together with \cref{lem:source,lem:transfer}, proves \cref{thm:edits}(a) self-containedly (with \cref{rem:multibit} recording the optional multi-bit corollary). \qed

%% file: sections/07_constructions.tex
\section{Secret-Key Edit-Resilient Constructions}
\label{sec:positive}

We first extract a pseudorandom function from the source PRC
(\cref{sec:prg-prf}) and construct a zero-bit detector using authenticated
packets (\cref{sec:dense-sparse}), completing the sufficiency direction of
\cref{thm:edits}(b). \Cref{sec:extensions} briefly summarizes our
constructions of multi-bit PRCs (\cref{thm:payload}), whose full proofs
appear in \cref{app:payload-all}.

\subsection{Cryptographic Ingredients}
\label{sec:prg-prf}

The only cryptographic primitive we need is a pseudorandom function (PRF).
Starting from one-way functions, we can obtain a pseudorandom
generator (PRG) by H{\aa}stad et al.~\cite{HILL99} and then a PRF
by Goldreich, Goldwasser, and Micali~\cite{GGM86}.
For the fully black-box transformations in \cref{thm:edits}(b) and
\cref{thm:payload}, we derive the PRF directly from the source code
using only its $\Gen$ and $\Enc$ oracles.

\begin{lemma}[PRFs from zero-bit PRCs]
\label{lem:prf}
Let $F$ implement a binary secret-key zero-bit interface and satisfy
fixed-string soundness and robustness against some key-independent
channel.
Explicit-tape access to $\Gen_F$ and $\Enc_F$ suffices to construct
a keyed function family of any polynomial input and output lengths
whose PRF security reduces to ordinary pseudorandomness of the source.
A single uniform reduction as in \cref{def:transformation} works
without knowing the adversary's query bound in advance.
\end{lemma}

\emph{Proof idea.}
By robustness and fixed-string soundness, a sufficiently long
sequence of encodings under one key is concentrated on a negligible
fraction of all strings of its length. Source pseudorandomness makes
this sequence computationally indistinguishable from uniform. A two-universal hash extracts enough
randomness from the tapes used to generate the sequence to yield a
PRG with one bit of stretch.
We then adapt the GGM construction to a reduction that need not know
the adversary's query bound in advance. See \cref{app:prf-from-prc}
for the proof.

Even the identity channel suffices in \cref{lem:prf}. Under the
fresh-coin interface, the constructions below work given an independent
PRF.

Throughout this section and \cref{app:payload-all}, let
$L_0=\lceil\log(2n)\rceil$ and $h=\lceil\log q\rceil$.
We analyze exact sampling of uniform symbols and positions.
The finite tapes of \cref{sec:tape-resize} add only negligible error
over polynomially many draws.

\Needspace{8\baselineskip}
\subsection{Authenticated Packets and the Zero-Bit Construction}
\label{sec:dense-sparse}

We prove \cref{thm:edits}(b) by constructing a zero-bit PRC from the PRF of \cref{lem:prf}.

\begin{editsrestated}[Sufficiency, restated]
Fix a probability $p\in(0,1)$. The source is a binary secret-key zero-bit
PRC tolerating independent deletions with probability $p$.
Let $q,k,i$ be polynomial-time computable functions of $n$ with
$2\le q\le\poly(n)$, $1\le k\le n$, and $0\le i\le\poly(n)$.
Suppose that the length ratio $R=(n+i)/k$ satisfies $\log R=o(\log q)$.
With explicit-tape access to the source code, a single uniform fully
black-box transformation yields a secret-key zero-bit PRC over $[q]$
of block length $n$ without additional cryptographic assumptions.

The target code tolerates up to $n-k$ deletions and $i$ insertions
under every one-observation channel. It achieves fixed-string soundness,
ordinary pseudorandomness, and computational adaptive multi-encoding
robustness.
\end{editsrestated}

\subsubsection{Authenticated packets and candidate lists.}
Divide the transmitted word into $P=\lfloor n/B\rfloor$ consecutive
\emph{blocks} of $B$ symbols and a tail of length $n-PB$. Each block
carries one \emph{packet} of $s=2b$ symbols. In the dense construction
$B=s$. In the sparse construction $B>s$.

Identify the alphabet with $\Z_q$ and let
$F_K\colon\Z_q^b\to\Z_q^b$ be a PRF. Addition is coordinatewise modulo $q$.
\begin{itemize}[leftmargin=1.5em]
  \item \textbf{Key generation.} Sample a PRF key $K$. Independently
  for each block $j\in[P]$, sample a uniform pad $v_j\in\Z_q^b$.
  Set $sk=(K,v_1,\ldots,v_P)$. Block $j$ uses the same pad $v_j$
  in every encoding under $sk$.
  \item \textbf{Encoding.} On each call, draw fresh random strings
  $r_1,\ldots,r_P$ independently and uniformly from $\Z_q^b$.
  For each block $j$, form
  \[
    P_j(r_j)=r_j\Vert\bigl(F_K(r_j)+v_j\bigr).
  \]
  Place the packet in order in its block. Fill all unused positions,
  including the tail, with independent uniform symbols.
  \item \textbf{Decoding.} Reject impossible received lengths. From $Y$
  alone, form a set $\mathcal S(Y)\subseteq\Z_q^s$ of candidate packets,
  which we specify below for each construction.

  Pair each candidate with every possible block index to form
  $\mathcal L(Y)=[P]\times\mathcal S(Y)$. Accept if some
  $(j,r\Vert c)\in\mathcal L(Y)$ satisfies $c=F_K(r)+v_j$.
  Otherwise reject.
\end{itemize}

\begin{remark}[Why add $v_j$?]
\label{rem:zero-bit-tag-pad}
\Cref{def:transformation}(i) requires fixed-string soundness even if the
source code fails to be pseudorandom. We cannot assume PRF security
here. For example, if $F_K$ were identically zero, the unpadded test
would always accept $0^{2b}$.
\end{remark}

\Needspace{6\baselineskip}
\begin{lemma}[Fixed-string soundness]
\label{lem:packet-soundness}
Suppose $|\mathcal S(Y)|\le n^d$ for some constant $d$ and every $Y$
of admissible length. If $b\log q=\omega(L_0)$, the decoder has
fixed-string soundness for any function family $F_K$.
\end{lemma}

\begin{proof}
Fix $Y$ of admissible length. The list $\mathcal L(Y)$ is
independent of the key. For each $(j,r\Vert c)$ on the list, fixing
$K$ leaves $v_j$ uniform. The decoder checks whether $v_j=c-F_K(r)$,
an event of probability $q^{-b}$ under exact sampling. Since $P\le n$,
a union bound gives
\[
  \Pr_{\Gen}[\Dec(sk,Y)=1]
  \le P|\mathcal S(Y)|\,q^{-b}
  \le n^{d+1}\,2^{-b\log q},
\]
which completes the proof. \qed
\end{proof}

\begin{lemma}[Ordinary pseudorandomness]
\label{lem:packet-pr}
If $b\log q=\omega(L_0)$, then ordinary
pseudorandomness of the code reduces to security of the PRF.
\end{lemma}

\begin{proof}
Fix any distinguisher $\mathcal D$ allowed by \cref{def:transformation}.
Its communication bound gives a polynomial bound $S$ on the number
of packets across all queries, used only in the analysis. In each game, sample
the pads $v_j$ once.
For block $j$ of query $t$, draw a fresh uniform $r_{t,j}\in\Z_q^b$.
Only the second half of the packet varies across games.
\[
\begin{array}{@{}l@{\quad}l@{\quad}l@{}}
  \textbf{Game 0} & r_{t,j}\Vert(F_K(r_{t,j})+v_j)
    & \text{one PRF key } K,\\[2pt]
  \textbf{Game 1} & r_{t,j}\Vert(H(r_{t,j})+v_j)
    & \text{one random function } H\colon\Z_q^b\to\Z_q^b,\\[2pt]
  \textbf{Game 2} & r_{t,j}\Vert(U_{t,j}+v_j)
    & \text{a fresh uniform } U_{t,j}\in\Z_q^b.
\end{array}
\]
Game 0 is the real experiment. Game 1 uses the same $H$ for all blocks
and queries. Game 2 draws $U_{t,j}$ independently for each packet,
even when $r_{t,j}$ repeats.

In Game 2, the replies are independent and uniform even given the
pads and packet positions. A PRF distinguisher simulates the encoder
using its function oracle, sampling the pads and positions itself,
and returns $\mathcal D$'s output bit. Thus $\mathcal D$'s advantage
is at most the PRF advantage plus
\[
  S2^{-n}+\binom{S}{2}q^{-b}=\negl(n).
\]
The first term accounts for the statistical error from reducing
$\lceil b\log q\rceil+n$ output bits modulo $q^b$, and the second
bounds the probability of a collision among the inputs $r_{t,j}$. \qed
\end{proof}

\subsubsection{Dense packet construction.}
We now specify the parameters of the dense construction and
describe how the decoder generates the candidate set $\mathcal S(Y)$.
Fix a polynomial-time computable total edit budget $E=o(n)$, including
unit-cost substitutions, and let $2\le q\le\poly(n)$.

\paragraph{Placement and candidate list.}
Each packet fills its block, so $B=s$ and $P=\lfloor n/s\rfloor$. Reject unless $n-E\le |Y|\le n+E$.
Set $t=\lfloor E/P\rfloor$. For each substring of $Y$ of
length between $\max\{0,s-t\}$ and $s+t$, add to $\mathcal S(Y)$ every length-$s$
word within edit distance $t$ of that substring.

\Needspace{7\baselineskip}
\begin{lemma}[Dense candidate lists]
\label{lem:dense-candidates}
For $E=o(n)$, there is an efficiently computable choice of $b$ with
$b\log q=\omega(L_0)$ for which $\mathcal S(Y)$ can be enumerated in
polynomial time. For every key and every encoding $X$, the set
$\mathcal S(Y)$ contains a genuine packet for every $Y\in B_E(X)$.
\end{lemma}

\begin{proof}
Fix any key and any encoding $X$. For any $Y\in B_E(X)$, cut an
alignment of cost at most $E$ at the original packet boundaries in $X$,
assigning each boundary insertion to just one piece. The costs of the
$P$ packet pieces sum to at most $E$, so some packet $P_j(r_j)$ incurs
at most $t$ edits. Its aligned substring of $Y$ has length in the
enumerated range, so $P_j(r_j)\in\mathcal S(Y)$. This holds for
every $Y$ in the ball for the same key and encoding.

\Needspace{5\baselineskip}
\paragraph{Choosing the packet length.}
We choose $b$ large enough for soundness and small enough for efficient
enumeration. Set
\[
  \delta=\frac{\max\{E,1\}}{n},\qquad
  b=\left\lceil\frac{L_0}{h\sqrt{\delta}}\right\rceil.
\]
Here $\delta$ is the edit rate $E/n$, with the convention $\delta=1/n$
when $E=0$. Then $b\log q=\omega(L_0)$ and $s=O(\sqrt n\log n)=o(n)$,
so $t=O(\delta s)=o(s)$.

For $t=0$, each substring gives at most one candidate. Otherwise,
enumerating the positions of $a_1$ deletions, $a_2$ insertions, and
$a_3$ substitutions, together with the inserted and substituted
symbols, gives at most
\[
  \sum_{\substack{a_1+a_2+a_3\le t\\a_1,a_2,a_3\ge0}}
  \binom{s+t}{a_1}\binom{s}{a_2}\binom{s}{a_3}q^{a_2+a_3}
  \;\le\; 2^{O(t\log(1+s/t)+t\log q)}
\]
candidates per substring by the standard binomial bound.
For $t>0$, the inequality $\log(1+x)=O(\sqrt{x})$ gives
\[
  \begin{aligned}
    t\log(1+s/t)+t\log q
    &=O(\sqrt{st}+th)\\
    &=O(sh\sqrt{\delta})\\
    &=O(L_0).
  \end{aligned}
\]
Thus, enumerating $\mathcal S(Y)$ over all $O(n^2)$ substrings
takes polynomial time. \qed
\end{proof}

The decoder tests each candidate at every block index, so a genuine
packet always passes at its own index. Thus the deterministic decoder
satisfies the entire-ball robustness guarantee of
\cref{def:additional-robustness}(i) with zero failure probability.

\subsubsection{Sparse packet construction.}
For large deletion budgets, recovering a damaged packet by enumerating
its missing symbols may take superpolynomial time. We therefore hide
each packet at random positions within a longer block so that, with
overwhelming probability, all symbols of at least one packet survive.

We consider up to $n-k$ deletions and $i$ insertions. Let $X$ be the
transmitted word and $Y$ the received word. Recall that $R=(n+i)/k$
and $h=\lceil\log q\rceil$. Let $a=\lceil\log(4R)\rceil$. We analyze
the sparse construction under the assumption $a=o(h)$.

\paragraph{Placement and candidate list.}
We choose the block length $B$ so that a block retaining a $1/(2R)$
fraction of its symbols has at least $4s$ survivors. Insertions may
cause the symbols of a surviving packet to span more than $B$ positions
in $Y$. We therefore use a sliding window of length
$\min\{W,|Y|\}$. Set
\[
  B=\lceil 8sR\rceil,\qquad W=\lceil 8BR\rceil,\qquad
  P=\lfloor n/B\rfloor.
\]

On each encoding, independently choose a uniformly random $s$-subset
of the positions in each block. Place the packet in the selected
positions in order.

Reject unless $k\le |Y|\le n+i$. Slide the window along $Y$ one position
at a time, adding all length-$s$ \emph{subsequences} of each window to
$\mathcal S(Y)$. Every substring of $Y$ of length at most $W$ is
contained in at least one such window.

\paragraph{Packet survival.}
As in the proof of \cref{lem:dense-candidates}, use a legal alignment
to partition $Y$ into consecutive substrings corresponding to the blocks
and tail of $X$. Note that our choice of $W$ ensures that the substrings in this
partition longer than $W$ contain at most $k/8$ surviving original
symbols in total.
We call a block \emph{good} if
\begin{itemize}[leftmargin=1.5em]
  \item at least $B/(2R)$ of its original symbols survive, and
  \item the corresponding substring of $Y$ has length at most $W$.
\end{itemize}
If all packet positions in a good block $j$ survive, then $P_j(r_j)$
is a subsequence of the corresponding substring of $Y$ and hence
belongs to $\mathcal S(Y)$.

\Needspace{7\baselineskip}
\begin{lemma}[Packet survival in good blocks]
\label{lem:good-blocks}
Suppose $B\le k/8$. Every legal alignment has at least $k/(4B)$
good blocks. If the embedding subsets remain independent and uniform
given the alignment, each good block retains all $s$ packet positions
with probability at least $(4R)^{-s}$, independently across good blocks.
\end{lemma}

\begin{proof}
At least $k$ original symbols survive. The tail contributes at most $B$
survivors, and blocks with fewer than $B/(2R)$ survivors contribute at
most $n/(2R)$ in total. Since $|Y|\le n+i$, at most $(n+i)/W$
substrings in the partition of $Y$ have length greater than $W$.
The corresponding blocks contribute at most $B(n+i)/W\le k/8$
survivors. Thus the good blocks contain at least
\[
  k-B-\frac{n}{2R}-\frac{B(n+i)}{W}\ge\frac{k}{4}
\]
survivors, and each contributes at most $B$.

Fix the alignment. In a good block with $g\ge B/(2R)\ge 4s$ survivors,
the probability that all packet positions survive is
\[
  \frac{\binom{g}{s}}{\binom{B}{s}}
  \ge \left(\frac{g-s+1}{B}\right)^s
  \ge (4R)^{-s}.
\] \qed
\end{proof}

\Needspace{7\baselineskip}
\begin{lemma}[Sparse candidate lists]
\label{lem:sparse-candidates}
If $a=o(h)$, there is an efficiently computable choice of $b$ with
$b\log q=\omega(L_0)$ for which $\mathcal S(Y)$ can be enumerated in
polynomial time. For every one-observation channel $\Ch$ within the
prescribed deletion and insertion budgets,
\[
  \Pr_{\Gen,\Enc,\Ch}\!\left[
    \exists j\in[P]\colon P_j(r_j)\in\mathcal S(\Ch(X))
  \right]\ge 1-\negl(n).
\]
\end{lemma}

\begin{proof}
\emph{Choosing the packet length.}
We choose $b$ large enough for soundness and small enough for efficient
enumeration and packet survival. Set
\[
  b=\left\lfloor\frac{L_0}{64a}\right\rfloor.
\]
Since $a=o(h)$ and $h=O(L_0)$, we have $b\log q=\omega(L_0)$ and
$as\le L_0/32$. Moreover, $R=n^{o(1)}$, $B=n^{o(1)}$, and
$k\ge n/R=n^{1-o(1)}$, so $B\le k/8$ for sufficiently large $n$.

\paragraph{Efficient enumeration.}
As $W\le 9BR\le 81sR^2$, each window gives at most
\[
  \binom{W}{s}\le\left(\frac{\mathrm{e}W}{s}\right)^s
  \le (4R)^{4s}\le 2^{4as}\le 2^{L_0/8}
\]
candidates. Since there are only $O(|Y|)$ sliding windows and
$|Y|\le n+i=\poly(n)$, enumerating $\mathcal S(Y)$ takes polynomial
time.

\paragraph{One-observation robustness.}
Consider a single transmission and fix the PRF key $K$. Since $r_j$
and $v_j$ are independent and uniform, the packet
\[
  P_j(r_j)=r_j\Vert\bigl(F_K(r_j)+v_j\bigr)
\]
is uniform for every function $F_K$. The packets are independent
across blocks. Together with the independent uniform filler, they
make $X$ uniform for every choice of the embedding subsets.

Since the channel observes only $X$, the embedding subsets remain
independent and uniform even conditioned on $X$, $Y=\Ch(X)$, and a
canonical legal alignment determined by $(X,Y)$. By
\cref{lem:good-blocks}, at least $k/(4B)$ good blocks independently
retain their packets with probability at least
\[
  (4R)^{-s}\ge 2^{-as}\ge 2^{-L_0/32}
\]
each. The probability that none does is at most
\[
   \left(1-2^{-L_0/32}\right)^{k/(4B)} \leq \exp\left(-\frac{k}{4B}\,2^{-L_0/32}\right)=\negl(n).
\]
Every surviving packet in a good block belongs to $\mathcal S(Y)$,
completing the proof. \qed
\end{proof}

\Needspace{8\baselineskip}
\subsubsection{Choosing the construction.}
Recall that $R=(n+i)/k$, $a=\lceil\log(4R)\rceil$,
and $h=\lceil\log q\rceil$. Let $E=n-k+i$. For bounded $q$,
\eqref{eq:alphabet-cond} gives $\log R=o(1)$, so $R=1+o(1)$.
The dense construction applies since $E=k(R-1)=o(n)$. If
$q\to\infty$, \eqref{eq:alphabet-cond} gives $a=o(h)$, so the
sparse construction applies.

For general $q(n)$, let $\delta_0=1-1/R=(n-k+i)/(n+i)$.
Since $E/(n+E)\le\delta_0\le E/n$, we have $\delta_0=o(1)$ if and
only if $E=o(n)$. We choose the construction at each block length $n$:
\begin{itemize}[leftmargin=1.5em]
  \item If $\delta_0\le a/h$, use the dense construction with total budget $E$.
  \item Otherwise, use the sparse construction for $n-k$ deletions and $i$ insertions.
\end{itemize}
To verify this rule, observe that $\delta_0\le\min\{1,\log R\}$ and
$a\le\log R+3$. By~\eqref{eq:alphabet-cond},
\[
  \min\left\{\delta_0,\frac{a}{h}\right\}
  \le \sqrt{\delta_0\frac{a}{h}}
  \le \sqrt{\frac{4\log R}{\log q}}
  =o(1).
\]
Thus $\delta_0=o(1)$ on the dense branch and $a/h=o(1)$ on the sparse
branch, as required by \cref{lem:dense-candidates,lem:sparse-candidates},
respectively.

\begin{remark}[Entire-ball robustness for sublinear edit budgets]
\label{rem:dense-total-budget}
For a prescribed total budget $E=o(n)$, we use the dense construction
to obtain entire-ball robustness over any allowed alphabet. For separate
budgets, the rule above can select the sparse construction even when
$n-k+i=o(n)$. For example, if $q=n$, $i=0$, and
$n-k=\lfloor n/\sqrt{\log n}\rfloor$, then
\[
  \delta_0\sim\frac{1}{\sqrt{\log n}},
  \qquad
  \frac{a}{h}=\Theta\left(\frac{1}{\log n}\right),
\]
so $\delta_0>a/h$ for all sufficiently large $n$.
\end{remark}

\Needspace{9\baselineskip}
\begingroup
\renewcommand{\proofname}{Proof of \cref{thm:edits}(b)}
\begin{proof}
\leavevmode\par
\noindent\emph{Construction and efficiency.}
\Cref{lem:prf} supplies the PRF from the source code.
Under~\eqref{eq:alphabet-cond}, the rule above selects a construction
for which we can enumerate $\mathcal S(Y)$ in polynomial time
(\cref{lem:dense-candidates,lem:sparse-candidates}). We test each
candidate at all $P\le n$ block indices.

\emph{Fixed-string soundness and ordinary pseudorandomness.}
Both constructions satisfy $b\log q=\omega(L_0)$, so
\cref{lem:packet-soundness,lem:packet-pr} give the two guarantees,
respectively.

\emph{One-observation robustness.}
By \cref{lem:dense-candidates,lem:sparse-candidates}, the list contains
a genuine packet with overwhelming probability under any admissible
one-observation channel. This packet passes at its own index.

\emph{Entire-ball robustness.}
For a prescribed total budget $E=o(n)$, we use the dense construction.
By \cref{lem:dense-candidates}, the deterministic decoder accepts every
$Y\in B_E(X)$ for every key and encoding $X$.

\hypertarget{proof-multi-encoding}{\emph{Adaptive multi-encoding robustness.}}
For the dense construction, \cref{rem:robustness-relations} applies
since $\mathcal B_{k,i}(X)\subseteq B_{n-k+i}(X)$. In the sparse
construction, the pads $v_j$ hide the packet positions in one encoding.
Since we reuse these pads, this argument alone does not cover multiple
observations. We analyze packet survival via the hybrid argument of
\cref{lem:packet-pr}.

Fix any $\mathcal A^F$ allowed by \cref{def:transformation} in the
experiment of \cref{def:additional-robustness}(ii). It adaptively
obtains $X_1,\ldots,X_T$ under one key and outputs $Y$ without
decoding access. For each $t$, test $Y\in\mathcal B_{k,i}(X_t)$ by
computing a longest common subsequence (\cref{sec:edit-channels}).
Whenever the test succeeds, fix a canonical legal alignment using
only $(X_t,Y)$. Choose the lexicographically first maximum list of
matched index pairs and perform deletions before insertions in each
gap. Assign insertions at block boundaries to the piece on the right
and trailing insertions to the last piece.

For each such $t$, let $J_t$ be the set of block indices $j$ for which
all $s$ packet positions in block $j$ of $X_t$ survive and the
corresponding substring of $Y$ has length at most $W$.
Define the bad event
\[
  \mathsf{Bad}
  := \bigl\{\exists t\in[T]\colon
  Y\in\mathcal B_{k,i}(X_t)\ \land\ J_t=\varnothing\bigr\}.
\]
If $j\in J_t$, a sliding window of $Y$ contains the packet from block
$j$ as a subsequence. In Game~0 this packet passes verification at
index $j$. Thus a failure in \cref{def:additional-robustness}(ii)
implies $\mathsf{Bad}$.

Write $\Pr_g$ for probability in Game~$g$ of \cref{lem:packet-pr}.
In Game~2 each reply is uniform for every choice of packet positions.
Thus the positions remain independent and uniform given the entire
transcript, including the stopping time $T$ and $Y$. For each $t$ with
$Y\in\mathcal B_{k,i}(X_t)$, the good-block analysis in the proof of
\cref{lem:sparse-candidates} gives
\[
  \Pr\nolimits_2[J_t=\varnothing\mid X_1,\ldots,X_T,Y]
  \le \exp\left(-\frac{k}{4B}\,2^{-L_0/32}\right)=\negl(n).
\]
A union bound gives $\Pr_2[\mathsf{Bad}]=\negl(n)$ since $T\le\poly(n)$.
Let $\mathcal D_{\mathsf{Bad}}$ run the simulation of
\cref{lem:packet-pr} and output the indicator of $\mathsf{Bad}$.
It knows the sampled positions, so it can test this event from the
transcript without the PRF key. Write $\mathrm{Adv}^{\mathrm{prf}}$
for the absolute difference in acceptance probabilities with the
keyed function and a random function. The same collision and sampling
bounds apply to the joint distribution of transcript and positions, giving
\[
  \Pr\nolimits_0[\text{failure}]
  \le \Pr\nolimits_0[\mathsf{Bad}]
  \le \Pr\nolimits_2[\mathsf{Bad}]
     + \mathrm{Adv}^{\mathrm{prf}}(\mathcal D_{\mathsf{Bad}})
     + \negl(n).
\]
Hence non-negligible failure gives non-negligible PRF advantage.

\emph{A single reduction.}
Both experiments answer the same encoding queries. The reduction
chooses uniformly between the output-bit test of \cref{lem:packet-pr}
and the $\mathsf{Bad}$ test, taking the latter to be zero on dense
lengths. Each test returns zero on malformed outputs.
The reduction uses the same test and cutoff for both independent
copies in \cref{app:prf-reduction}. Thus the signed gaps are squared before
averaging over tests and cutoffs. By \cref{lem:prf}, a break of
either guarantee yields a non-negligible source advantage.
For efficient adversaries, source pseudorandomness therefore implies
both computational guarantees. \qed
\end{proof}
\endgroup

\Needspace{4\baselineskip}
\begin{remark}[Threshold for a total edit budget]
\label{rem:total-edit-threshold}
For a total budget $E<n$ of insertions, deletions, and unit-cost
substitutions, the threshold for one-observation robustness in
\cref{thm:edits} is $\log(n/(n-E))=o(\log q)$. By \cref{sec:edit-channels},
\[
  \mathcal B_{n-E,0}(X)\subseteq B_E(X)\subseteq\mathcal B_{n-E,E}(X).
\]
Applying \cref{thm:edits}(a) to the smallest set gives necessity, and
applying \cref{thm:edits}(b) to the largest gives sufficiency, since
\[
  \frac{n}{n-E}\le\frac{n+E}{n-E}
  \le\left(\frac{n}{n-E}\right)^2.
\]
For bounded $q$, this condition is equivalent to $E=o(n)$.
\end{remark}

\Needspace{8\baselineskip}
\subsection{Multi-bit Edit-Resilient PRCs}
\label{sec:extensions}

We extend the authenticated-packet framework of \cref{sec:dense-sparse} to
construct multi-bit edit-resilient PRCs by placing authenticated
Reed--Solomon shares inside the packets.

\Needspace{10\baselineskip}
\begin{theorem}[Black-box constructions of multi-bit edit-resilient PRCs]
\label{thm:payload}
With explicit-tape access to the source PRC of \cref{thm:edits}, we
obtain the following fully black-box constructions of secret-key PRCs
for every alphabet size \mbox{$2\le q\le\poly(n)$}.
\begin{enumerate}[label=(\alph*),leftmargin=1.8em]
  \item \textbf{Sublinear total edit budgets.}
  For any prescribed total budget $E=o(n)$ of insertions, deletions,
  and unit-cost substitutions, we achieve rate $1-o(1)$ with deterministic
  entire-ball unique recovery. For every message $m$,
  \[
    \Pr_{\Gen,\Enc}\!\left[\forall Y\in B_E(X),\ \Dec(sk,Y)=m\right]
    \ge 1-\negl(n),
  \]
  where $X\leftarrow\Enc(sk,m)$ and $B_E(X)$ is the radius-$E$ edit ball around $X$.
  \item \textbf{General deletion and insertion budgets.}
  For all $k,i$ satisfying~\eqref{eq:alphabet-cond}, we achieve
  statistical one-observation recovery of $n^{1-o(1)}$ message bits.
\end{enumerate}
Both schemes achieve fixed-string soundness and ordinary pseudorandomness
under adaptive chosen-message encoding queries.
\end{theorem}

Unlike zero-bit detection in \cref{thm:edits}(b), unique targeted multi-codeword adaptive recovery is information-theoretically impossible for general profiles: e.g., at $q = k = i = n$, concatenating two distinct-message encodings $Y = X_0 \| X_1$ is a legal $n$-insertion corruption of both.

For part~(a), authenticating shares near the clean codeword and applying
Berlekamp--Welch decoding to a longest chain of disjoint candidate
intervals yields rate $1-o(1)$ entire-ball recovery; for part~(b),
embedding authenticated shares into the sparse packet layout yields
$n^{1-o(1)}$-bit one-observation recovery. Complete constructions and
proofs are given in \cref{app:payload-all}.

%% file: sections/disclosure.tex
\paragraph{AI Disclosure.}
Astra~6.3, Fable~5.2, and Gemini~Neon were used to assist with literature organization,
proof verification and counterexample searching, and editorial polishing of the manuscript.
All mathematical definitions, proofs, and conclusions have been independently reviewed and verified by the authors, who take full academic responsibility for every claim in the paper.

%% file: sections/app_A_sources.tex
\section{Self-Contained Proof of Zero-Bit Sources in \texorpdfstring{$\mathcal{W}$}{W} (\cref{lem:source})}
\label{app:zerobit}

The proof of \cref{lem:source} is adapted from Wang and Wang~\cite{Q4sep26}.
We retain their search radius $r_u$ and shorten both the group label
and the row index from $\lceil\sqrt u\rceil$ to $\lceil\log(2u)\rceil^2$
bits. This keeps the total size of the disclosed short tables polynomial
(\cref{sec:channel-conds}). The resulting circuit bound is
$2^{\Omega(\log^2 u)}$ at level $u$, which suffices for our separation.
The multi-bit extensions in \cref{rem:multibit} are separate.

\subsection{Proof of \cref{lem:source}(a)--(b): Ideal Substitution Security}
\label{app:ideal-sub}
We specialize the masked lookup construction and the adaptive coupling
of~\cite[Thms.~4.1 and~4.2]{Q4sep26} to the parameters of
\cref{sec:oracle-def}.

\paragraph{Ideal security against substitutions.}
Fix a Hamming radius $j$ for a binary secret-key PRC of block length $u$.
Following~\cite[Def.~5]{AACDG25}, a distinguisher may interleave adaptive encoding and decoding queries.
\begin{itemize}[leftmargin=1.5em]
  \item \emph{Real experiment.} Generate a single secret key and answer all queries using $\Enc$ and $\Dec$ under this key.
  \item \emph{Ideal experiment.} Start with an empty transcript $\mathcal T$.
  On an encoding query $m$, draw a fresh uniform $X\in\{0,1\}^u$, record $(m,X)$ in $\mathcal T$, and return $X$.
  On a decoding query $y\in\{0,1\}^u$, form
  \[
    M_y=\{m:\exists X,\ (m,X)\in\mathcal T\ \land\ \dH(X,y)\le j\}.
  \]
  Return $\perp$ if $M_y$ is empty and a uniformly random member of $M_y$ otherwise.
\end{itemize}
For zero-bit PRCs the ideal transcript records only the issued words. The ideal decoder returns $1$ if and only if some recorded word lies within Hamming distance $j$ of $y$.
Ideal security means that every polynomial-size distinguisher has negligible advantage between the two experiments.

\begin{proof}[Proof of \cref{lem:source}(a)--(b)]
For every table $F$, key, and encoding tape, the decoder accepts every word obtained from the resulting codeword by at most $j$ substitutions whenever $j \le r_u$. For any fixed table $F$, received word $y \in \{0,1\}^u$, and group label $v$, the uniform mask $\mu$ makes $y \oplus \mu$ uniform independently of $F_u(v, \cdot)$, so a union bound over $2^{h_u}$ rows bounds fixed-string soundness by $\delta_u$ for \emph{every} $F$.

For fixed-table ideal security, set $S = \lfloor 2^{h_u/16} \rfloor$ (subsuming every polynomial bound $u^d$ for large $u$) and fix a size-$S$ $\mathcal{W}$-circuit $D$ at level $u$ and a permitted radius $j \le r_u$. Condition on all independent levels $u' \neq u$ from the start. Run $T = S^6$ fresh-key trials with an independent fair real-or-ideal bit, scoring $+1$ for a correct guess and $-1$ otherwise, exposing after each trial the entire level-$u$ group behind every level-$u$ table call, the challenge group, and the trial's tapes.

Given the first $k < S^6$ trials (at most $k(S+1)$ exposed groups), pre-sample an independent background table $F^{\mathrm{bg}}$ on unexposed level-$u$ groups, fresh indices $\iota_1, \dots, \iota_S \sim \U_{h_u}$, ideal uniform answers $w_1, \dots, w_S \sim \U_u$, and independent $(v, \mu)$, generating the ideal reference transcript $\tau_{\mathrm{id}}$ (independent of $(v, \mu)$). Write $\mathcal{B}_{\mathrm{pre}}$ for the pre-trial event that $v$ was exposed in an earlier trial or two of $\iota_1, \dots, \iota_S$ collide, and $\mathcal{B}_{\mathrm{dir}}$ for the event that $D$ directly queries $v$ in $\tau_{\mathrm{id}}$:
\begin{enumerate}[label=(\arabic*), leftmargin=1.8em]
  \item \emph{Isolation:} Since $v$ is independent of the $\le k(S+1)$ exposed groups and the $\le S$ direct level-$u$ calls in $\tau_{\mathrm{id}}$, $\Pr[\mathcal{B}_{\mathrm{pre}} \cup \mathcal{B}_{\mathrm{dir}}] \le (k+1)(S+1)2^{-h_u} + S^2 2^{-h_u} = O(S^7 2^{-h_u})$.
  \item \emph{Exact programming on $\neg\mathcal{B}_{\mathrm{pre}}$:} If $v$ was previously exposed, keep its fixed rows (and run the exact conditional real trial); if $\iota_1, \dots, \iota_S$ collide on an unexposed $v$, sample group $(u, v)$ independently from the uniform prior. Otherwise ($\neg\mathcal{B}_{\mathrm{pre}}$), programming $F_u(v, \iota_t) = w_t \oplus \mu$ ($t \in [S]$) and sampling unindexed rows independently produces the exact true conditional law on group $(u, v)$, and outside $\mathcal{B}_{\mathrm{pre}} \cup \mathcal{B}_{\mathrm{dir}}$ real and ideal replies agree identically up to the first decoding discrepancy.
  \item \emph{Unissued rows.} On $\neg\mathcal B_{\mathrm{pre}}$,
  consider a decoding query $y_q$ in the ideal transcript after $t_q$
  encodings. Every ideal acceptance has a matching issued row.
  On ideal rejection, a discrepancy before any direct query to $v$
  requires an unissued row within distance $j$ of $y_q\oplus\mu$.
  Condition on the prior trials, $\neg\mathcal B_{\mathrm{pre}}$,
  $(F^{\mathrm{bg}},v,\mu)$, the indices, $D$'s coins and the ideal
  transcript up to the submission of $y_q$. Leave future queries
  and $\mathcal B_{\mathrm{dir}}$ unconditioned. The unused answers
  $w_{t_q+1},\ldots,w_S$ are still independent and uniform, so the
  unissued rows, including the future slots, are conditionally
  i.i.d.\ uniform. The match probability is at most $\delta_u$ per
  query, hence at most $S\delta_u$ over all queries.
\end{enumerate}
The conditional absolute mean score is $O(S^7 2^{-h_u} + S\delta_u) = o(1/S)$ since $S^8 2^{-h_u} \le 2^{-h_u/2} = o(1)$ and $S^2 \delta_u = o(1)$, falling below $1/(4S)$ eventually. Azuma's inequality gives probability $\le 2\exp(-\Omega(S^4))$ that the empirical average exceeds $1/(2S)$ in magnitude. Conditional on the full table $F$, the $S^6$ trials are i.i.d.\ with mean $\mathrm{adv}_F(D)$; if $|\mathrm{adv}_F(D)| > 1/S$, that empirical event occurs with conditional probability at least $1/2$. Hence $\Pr_F[|\mathrm{adv}_F(D)| > 1/S] \le 4\exp(-\Omega(S^4))$, which stays summable over $u$ after a union bound over all $2^{O(S^2\log S)}$ circuit descriptions and at most $u+1$ integer radii. This proves~(b). In particular, for every fixed $0\le p<1/2$, the radius $j=\lfloor pu\rfloor$ satisfies $j\le r_u$ for all sufficiently large $u$. \qed
\end{proof}

\subsection{Proof of \cref{lem:source}(c): Universal Stochastic-Edit PRC}
\label{app:stochastic-proof}
We adapt the construction and proof of Wang and Wang~\cite[Thm.~6.4
and App.~C.1]{Q4sep26}. Their majority expansion builds on
\cite[Thm.~4]{CG24} and~\cite[Thm.~1]{WY26}. We keep their block lengths,
cut rule and concentration bounds, and use the inner code of
\cref{lem:source}(a)--(b) with the shorter labels above.

\paragraph{Memoryless stochastic edits.}
We use the binary channel of~\cite{CG24,WY26} with fixed rational parameters $a,d_0\ge 0$, $a+d_0<1$, and $0\le f<1/2$.
While input bits remain, the channel independently chooses one of three actions at each step.
With probability $a$, it outputs an independent uniform bit without consuming the current input bit.
With probability $d_0$, it consumes the current bit without producing output.
With the remaining probability $1-a-d_0$, it consumes and transmits the current bit, flipping it independently with probability $f$.

A PRC is \emph{universal} if the same algorithms are robust for every fixed admissible triple $(a,d_0,f)$. The negligible error bound and the minimum block length $n_0$ may depend on the triple.

For the zero-bit construction of \cref{lem:source}(c), we also allow
$a=f=0$ and any fixed real $d_0=p\in(0,1)$, giving the random deletion
channel of \cref{sec:edit-channels}. The proof below applies to each
such $p$ separately.

\paragraph{Majority expansion.}

Let $u=\lfloor n^{1/4}\rfloor$ and take $L_{\mathrm{blk}}$ to be the
largest odd integer at most $n/u$. Then $L_{\mathrm{blk}}=\Theta(u^3)$.
For each of the $u$ bits from \cref{lem:source}(a), draw a fresh
uniform block of $L_{\mathrm{blk}}$ bits and complement it if its
majority differs from the encoded bit. Append $n-uL_{\mathrm{blk}}<2u$
independent uniform bits. For a received word of length $t\le n^2$,
cut at $\lfloor jt/u\rfloor$ for $0\le j\le u$ and pass the $u$
majorities to the inner detector at radius $r_u$. Use a fixed bit for
ties and empty pieces, and reject if $t>n^2$.

\begin{proof}[Proof of \cref{lem:source}(c)]
Complementation pairs blocks of opposite majorities. Each inner bit
therefore expands uniformly over blocks of its majority, and a uniform
inner word expands to a uniform $n$-bit word. Ordinary pseudorandomness
follows from \cref{lem:source}(b) and \cref{sec:tape-resize}.
For any fixed received word the majority vector is independent of the
key, so \cref{lem:source}(a) bounds false acceptance by $\delta_u$.

Fix $(a,d_0,f)$. For one transmission the uniform mask makes the inner
word uniform, so the $n$ input signs are independent and uniform.
For one input sign $X$, let $Z$ sum the signs emitted before the next
input position, including any transmitted copy of $X$. The pairs
$(X,Z)$ are i.i.d.\ and centered. With $p_{\mathrm{tr}}=(1-a-d_0)/(1-a)$,
\[
  \E[X^2]=1,\qquad \E[Z^2]=\frac{a}{1-a}+p_{\mathrm{tr}},\qquad
  \E[XZ]=p_{\mathrm{tr}}(1-2f)>0.
\]
Consider the output of each true block before estimating its boundaries.
By the bivariate central limit theorem, its input and output sums
have the same sign with limiting probability greater than $1/2$.
The additional requirement that the output magnitude exceed $3u^{11/8}$
does not change the limit since $u^{11/8}=o(\sqrt{L_{\mathrm{blk}}})$.
For some constant $c>0$ depending on the channel, each block satisfies
both conditions independently with probability at least $1/2+2c$
for large $n$. Except with probability $\exp(-\Omega(u))$, at least
$(1/2+c)u$ blocks do so by Hoeffding's inequality.

The output counts per input bit have exponential tails. Bernstein's
inequality and a union bound show that all true boundary positions
and $t$ deviate from their means by at most $u^{5/2}$ except with
probability $\exp(-\Omega(u))$. In particular $t\le n^2$ for large $n$.
The filler contributes only $O(u)$ to the expected output length,
so every estimated cut is within $3u^{5/2}$ of its true boundary.
Conditioning only on edit locations and insertion counts leaves the
emitted signs independent and uniform. By Hoeffding's inequality,
the sum between each true and estimated cut has magnitude at most
$u^{11/8}$ except with total probability
$O(u)\exp(-\Omega(u^{1/4}))$. The two endpoint shifts together change
a block sum by at most $2u^{11/8}$, preserving the majorities of all
the blocks counted above. The error fraction is therefore at most
$1/2-c<r_u/u$ for all sufficiently large $n$. Neither algorithm uses
the channel parameters. \qed
\end{proof}

%% file: sections/app_B_prf.tex
\section{Deriving a PRF from a Zero-Bit PRC}
\label{app:prf-from-prc}

We prove \cref{lem:prf} in two steps. We first extract one bit of
stretch from a polynomial number of encodings under a common key.
We then give a single uniform reduction for the GGM tree, allowing
the adversary to have an arbitrary polynomial query bound.

\subsection{A Generator from a Zero-Bit PRC}
\label{app:prg-extraction}

\begin{lemma}[One-bit stretch from a zero-bit PRC]
\label{lem:prg}
Suppose a binary secret-key zero-bit source at parameter $n$ has codeword length $a$ and decoding key length at most $K$ (using padded, unambiguous length encodings per \cref{sec:bb-defs}), admits some key-independent channel giving overwhelming detection, and satisfies fixed-string soundness. With explicit random tapes for local $\Gen$ and $\Enc$, there is a polynomial-seed generator stretching by one bit whose single-sample distinguisher transfers to a multi-sample source distinguisher with the same advantage up to negligible loss.
\end{lemma}

\begin{proof}
Set $T = 64(K + n + 1)$ and $m = aT$. Draw a uniform tape $X \in \{0,1\}^r$ whose fixed length $r \ge m$ covers one key-generation tape and $T$ encoding tapes padded via the interface bounds (appending dummy unused bits to $X$ if those tapes total fewer than $m$ bits, so $r \ge m$). Let $Y = f(X) \in \{0,1\}^m$ be the concatenation of the $T$ encodings produced under the generated key.

For any decoding key $s$ of length at most $K$, define $d_s(x) \in [0, 1]$ to be its acceptance probability on the channel applied to $x$ (used purely in the analysis). By fixed-string soundness and channel independence, $\E_{sk, x \sim \U_a}[d_{sk}(x)] = \negl(n)$; by robustness, $\E_{sk, x \leftarrow \Enc(sk)}[d_{sk}(x)] = 1 - \negl(n)$. By Markov's inequality, except for a negligible fraction of generated keys, the conditional uniform mean of $d_{sk}$ is at most $1/8$ while its conditional real mean is at least $7/8$.

Let $S \subseteq \{0,1\}^m$ consist of all $T$-tuples $(y_1, \dots, y_T)$ satisfying $\frac{1}{T}\sum_{t=1}^T d_s(y_t) \ge 1/2$ for some decoding key $s$ (of length at most $K$, fewer than $2^{K+1}$ candidates) whose uniform mean is at most $1/8$. Conditional independence of $Y_1, \dots, Y_T$ given $sk$ and Hoeffding's inequality give
\[
  \Pr[Y \notin S] \;\le\; \negl(n) + \exp\Bigl(-\frac{9T}{32}\Bigr),
  \qquad
  \frac{|S|}{2^m} \;\le\; 2^{K+1}\exp\Bigl(-\frac{9T}{32}\Bigr).
\]
Independently sample a binary affine two-universal hash $H : \{0,1\}^r \to \{0,1\}^b$ with $b = r - m + 1$, and define $G(X, H) = (f(X), H, H(X))$. Write $N_y = |f^{-1}(y)|$. Conditioned on $Y = y$ ($N_y > 0$), $X$ is uniform in its fiber $f^{-1}(y)$, so two-universality bounds the expected squared $\ell_2$ distance of $H(X)$ from $\U_b$ by $1/N_y$. Applying Cauchy--Schwarz first over $\{0,1\}^b$ and then over fibers $y \in S$ yields
\begin{align*}
  \TV\bigl((Y, H, H(X)),\; (Y, H, \U_b)\bigr)
  &\;\le\; \Pr[Y \notin S] + \frac{1}{2}\sum_{y \in S : N_y > 0} \frac{N_y}{2^r}\sqrt{\frac{2^b}{N_y}} \\
  &\;\le\; \Pr[Y \notin S] + \frac{1}{2}\sqrt{\frac{2|S|}{2^m}} \;=\; \negl(n),
\end{align*}
using $2^b / 2^r = 2 / 2^m$ and $9T/32 = 18(K + n + 1)$. Any distinguisher between $(Y, H, \U_b)$ and $(\U_m, H, \U_b)$ reduces directly to distinguishing $T$ real source encodings from $\U_m$ by appending independent $(H, \U_b)$ (without needing challenge tapes, whereas local evaluation of $G$ uses explicit tapes). \qed
\end{proof}

\subsection{A Single Reduction for Unknown Query Bounds}
\label{app:prf-reduction}

\begin{proof}[Proof of \cref{lem:prf}]
We use the GGM tree~\cite{GGM86} with a randomly chosen query cutoff.
The reduction $\mathcal R$ records nodes only as they are visited.
An independent copy of the adversary prevents cancellation between
the signed advantages at different cutoffs.

Let $\lambda$ be the seed length of $G$ in \cref{lem:prg}. Iterating $G$ $\lambda$ times gives a length-doubling generator with a $\lambda$-step hybrid loss. Applying the binary-tree construction of~\cite{GGM86} at depth $D$ evaluates a leaf seed per input; to produce $b'$ output bits, evaluate on fixed-width encodings of the input and a chunk index, concatenate $\lceil b'/\lambda \rceil$ leaves, and truncate (counting each chunk as a tree query, with $D$ including the chunk index).

Take $D\ge1$, padding the input if needed.
Let $Q\ge 1$ bound the number of tree queries on any execution path.
Without knowing $Q$, $\mathcal R$ draws $c$ uniformly from
$\{0,\ldots,n\}$ and sets $B=2^c$. It returns zero if a query beyond
$B$ is attempted. Let $\alpha_B$ be the probability that this truncated
test outputs one with the keyed function minus the corresponding
probability with a random function. If the reduction first chooses a
test, as in \cref{thm:edits}(b), we condition on that choice throughout
the calculation and average over it at the end.

For $d = 0, \dots, D$, define hybrid $H_d$ by sampling independent seeds lazily at depth $d$ and expanding the true tree below depth $d$. Passing from $H_d$ to $H_{d+1}$, order visited depth-$d$ parents by first access and replace their child pairs with independent uniform strings one parent at a time, caching both children. Choosing a uniform depth $d \in \{0, \dots, D - 1\}$ and uniform rank in $[B]$ embeds the length-doubling generator challenge (unvisited ranks contribute zero signed gap), yielding signed gap $\alpha_B / (DB)$ against the doubling generator; composing with the standard $\lambda$-step hybrid over the $\lambda$ iterations of the one-bit PRG $G$ gives signed gap $\alpha_B / (D B \lambda)$ against $G$.

To prevent cancellation across cutoffs $c$, the reduction runs an independent local copy of the adversary at the same cutoff $B$ against a fair real-or-random bit (scoring $+1$ if correct and $-1$ otherwise, expectation $\alpha_B$), flipping its main guess iff the local sign is $-1$. Averaging over $c \in \{0, \dots, n\}$ gives advantage (up to negligible statistical error)
\[
  \frac{1}{n + 1}\sum_{c=0}^n \frac{\alpha_{2^c}^2}{D\, 2^c\, \lambda}.
\]
For every polynomial bound $Q \ge 1$, eventually some $B = 2^c \in [Q, 2Q]$ leaves the experiment untruncated and realizes the full gap.
Let $L$ be the length of the longer actual interaction with a target
copy. The reduction samples a rank using $c$ bits and stores only
visited nodes. It processes requests as they arrive, using at most
$\poly(n)$ tree queries per request, even if the cutoff interrupts
the last request. Including the final transcript test, its own work
is $\poly(n,1+L)$ regardless of $B$. This excludes the copies' local
work and internal calls to $F$ as in \cref{sec:bb-defs}.
Applying \cref{lem:prg} to the resulting PRG distinguisher gives
one uniform reduction to ordinary pseudorandomness of the source,
as required by \cref{def:transformation}. \qed
\end{proof}

%% file: sections/app_C_multibit.tex
\section{Multi-bit Edit-Resilient PRCs}
\label{app:payload-all}

This appendix gives the constructions and proofs for \cref{thm:payload},
building on the PRF extraction (\cref{sec:prg-prf}) and
authenticated-packet framework (\cref{sec:dense-sparse}) of
\cref{sec:positive}.

\subsection{High-Rate Multi-bit PRCs}
\label{sec:high-rate}

We prove \cref{thm:payload}(a) by extending the dense construction
of \cref{sec:dense-sparse} to encode a message.

\begin{payloadrestated}[Sublinear total edit budgets, restated]
Fix a probability $p\in(0,1)$. The source is a binary secret-key zero-bit
PRC tolerating independent deletions with probability $p$.
Let $q$ and $E$ be polynomial-time computable functions of $n$ with
$2\le q\le\poly(n)$ and $E=o(n)$, where $E$ counts insertions,
deletions, and unit-cost substitutions in total.

With explicit-tape access to the source code, a uniform fully black-box
transformation yields a secret-key PRC over $[q]$ of block length $n$
and rate $1-o(1)$ with deterministic entire-ball unique recovery.
For every message $m$,
\[
  \Pr_{\Gen,\Enc}\!\left[\forall Y\in B_E(X),\ \Dec(sk,Y)=m\right]
  \ge 1-\negl(n),
\]
where $X\leftarrow\Enc(sk,m)$. The code achieves fixed-string
soundness and ordinary pseudorandomness under adaptive chosen-message
encoding queries.
\end{payloadrestated}

\subsubsection{Reed--Solomon shares.}
In \cref{sec:dense-sparse}, one genuine packet sufficed for detection.
Storing the entire message in each of $P$ equal-length packets would
limit the rate to $1/P$. Splitting the message into $P$ disjoint pieces
would leave us unable to recover a missing piece.

We use a Reed--Solomon code of dimension $K_0$ and length $P$.
First suppose the message consists of the $K_0$ coefficients of a
polynomial $f$ of degree less than $K_0$ over a finite field.
Fix $P$ distinct evaluation points $\alpha_1,\ldots,\alpha_P$.
Packet $j$ carries the \emph{share} $m_j=f(\alpha_j)$.
Any $K_0$ correct shares at known, distinct indices determine $f$.
To fill a packet, we encode $\ell_0$ polynomials in parallel and
use their evaluations at $\alpha_j$ as a single share $m_j$.

\Needspace{10\baselineskip}
\begin{lemma}[Recovery from shares]
\label{lem:share-recovery}
Suppose $l$ shares are given at known, distinct indices, and $e'$ are
incorrect. The message can be recovered in deterministic polynomial
time whenever
\[
  (P-l)+2e'\le P-K_0.
\]
\end{lemma}

\begin{proof}
If we knew which shares to discard, Lagrange interpolation would suffice.
Berlekamp--Welch handles unknown errors by introducing a polynomial
that vanishes at the error locations, canceling their contribution to
the interpolation equations. Each of the $\ell_0$ polynomials has at
most $e'\le\lfloor(l-K_0)/2\rfloor$ incorrect evaluations, so we can
decode each separately~\cite[Thms.~8.1.3 and~8.1.6]{GRS26}. \qed
\end{proof}

\Needspace{9\baselineskip}
\subsubsection{Packet format.}
In \cref{sec:dense-sparse}, a packet consists of a random string and
an authentication string. To transmit a message, we additionally
include a Reed--Solomon share in each packet. Before adding a secret
pad, a packet has the following form
\[
  \underbrace{r}_{d\text{ symbols}}
  \quad\Vert\quad
  \underbrace{c}_{b\text{ symbols}}
  \quad\Vert\quad
  \underbrace{t}_{d\text{ symbols}},
\]
where $r$ is a fresh uniform random string, $c$ hides the share $m_j$,
and $t$ authenticates the pair $(r,c)$ at index $j$.

Interpreting strings as integers in base $q$, we set
\begin{align*}
  c &= m_j+F_1(j,r) \pmod{q^b},\\
  t &= F_2(j,r)+H_j(r,c) \pmod{q^d},
\end{align*}
where $F_1,F_2$ are independently keyed PRFs and $H_j$ is sampled
from a pairwise independent hash family.

\begin{remark}[Why a pairwise independent hash?]
A natural alternative is to authenticate the packet using
$t=F_2(j,r,c)$. However, as in \cref{rem:zero-bit-tag-pad},
\cref{def:transformation}(i) requires statistical robustness even when
the source code fails to be pseudorandom. Pairwise independence
allows us to bound the authentication error without relying on PRF
security.
\end{remark}

\Needspace{13\baselineskip}
\subsubsection{Packet parameters.}
Recall that $L_0=\lceil\log(2n)\rceil$ and $h=\lceil\log q\rceil$.
For a total edit budget $E=o(n)$, let $\delta=\max\{E,1\}/n$. We set
\begin{align*}
  b &= \left\lceil\frac{L_0}{h}\min\{\delta^{-1/2},L_0\}\right\rceil,
  & d &= \left\lceil\sqrt{\frac{bL_0}{h}}\right\rceil,\\
  s &= b+2d,
  & P &= \left\lfloor\frac{n}{s}\right\rfloor,\\
  \epsilon &= \delta^{1/4},
  & t_0 &= \left\lfloor\frac{E}{\epsilon P}\right\rfloor,\\
  K_0 &= \lfloor(1-3\epsilon)P\rfloor,
  & \ell_0 &= \left\lfloor\frac{b\log q}{L_0}\right\rfloor.
\end{align*}
\begin{itemize}[leftmargin=1.5em]
  \item \textbf{Packet size and count ($b,d,s,P$).}
  Each of the $P$ packets has $s=b+2d$ symbols, of which $b$ carry
  the share. Achieving rate $1-o(1)$ therefore requires $d=o(b)$.
  As shown below, $q^{-d}=\negl(n)$ suffices to authenticate a
  polynomial-size list of candidates determined by the clean codeword.
  Equivalently, $d\log q=\omega(\log n)$. Since $bh/L_0\to\infty$,
  taking $d$ to be the geometric mean of $b$ and $L_0/h$, rounded up,
  satisfies both conditions.

  \item \textbf{Local decoding radius ($\epsilon,t_0$).}
  At most $\epsilon P$ packets can each suffer more than $t_0$ edits,
  since $\epsilon P(t_0+1)>E$. As shown below, the choice
  $\epsilon=\delta^{1/4}$ permits polynomial-time enumeration of
  candidates even at radius $2t_0$.

  \item \textbf{Reed--Solomon dimension ($K_0$).}
  We will show that, with overwhelming probability, at most
  $\epsilon P$ shares are missing and at most $\epsilon P$ are
  incorrect for every admissible received word.
  By \cref{lem:share-recovery}, it suffices that
  \[
    P-K_0\ge\epsilon P+2\epsilon P=3\epsilon P.
  \]

  \item \textbf{Number of polynomials ($\ell_0$).}
  Each evaluation over $\mathbb F_{2^{L_0}}$ occupies $L_0$ bits.
  A payload of $b$ symbols can therefore accommodate $\ell_0$
  evaluations.
\end{itemize}

\subsubsection{Forming the shares.}
We instantiate the Reed--Solomon code over $\mathbb F_{2^{L_0}}$.
Since $2n\le 2^{L_0}<4n$, the field contains sufficiently many distinct
evaluation points and can be constructed deterministically in
polynomial time.

Interpret the $K_0\ell_0L_0$ message bits as the coefficients of
$\ell_0$ polynomials $f_1,\ldots,f_{\ell_0}$ of degree less than $K_0$.
Fix distinct evaluation points $\alpha_1,\ldots,\alpha_P$.
For each $j\in[P]$, form the share
\[
  m_j=f_1(\alpha_j)\Vert\cdots\Vert f_{\ell_0}(\alpha_j),
\]
where each evaluation is written using $L_0$ bits. Identifying this
string with an integer gives $m_j<2^{\ell_0 L_0}\le q^b$.

\subsubsection{Keys and encoding.}
Both PRFs take fixed-width binary encodings of $(j,r)$.
\begin{itemize}[leftmargin=1.5em]
  \item \textbf{Key generation.}
  Sample two independent PRF keys for $F_1,F_2$ as in \cref{lem:prf}.
  For each $j\in[P]$, independently sample a uniform pad
  $\rho_j\in\Z_{q^d}\times\Z_{q^b}\times\Z_{q^d}$ and a hash function
  from the pairwise independent family
  \[
    H_j(r,c)=\mathrm{int}(A_jx\oplus b_j),
  \]
  where $x$ is the fixed-width binary representation of $(r,c)$ and
  $A_j,b_j$ specify a uniformly random binary affine map.
  The secret key consists of the PRF keys, pads, and hash keys,
  all reused across encodings.

  We use $\lceil b\log q\rceil+n$ output bits for $F_1$ and
  $\lceil d\log q\rceil+n$ output bits for $F_2$ and $H_j$.
  Reducing uniform output bits modulo $q^b$ or $q^d$, respectively,
  incurs statistical error at most $2^{-n}$.

  \item \textbf{Encoding.}
  Given a message $m$, form the shares $m_1,\ldots,m_P$ as above.
  For each $j\in[P]$, independently sample $r\leftarrow\Z_{q^d}$,
  compute $c,t$ as specified above, and output the packet
  $(r,c,t)+\rho_j$, where addition is in the product group and the
  three components are written in base $q$ using $d,b,d$ symbols,
  respectively. Concatenate the $P$ packets in order and fill the
  remaining $n-Ps$ positions with independent uniform symbols.

  \item \textbf{Checking a candidate.}
  Given a candidate packet and a claimed index $j$, subtract $\rho_j$
  to recover $(r,c,t)$. Check whether
  \[
    t=F_2(j,r)+H_j(r,c)\pmod{q^d}.
  \]
  If the check fails, reject. Otherwise, compute
  $v=c-F_1(j,r)\bmod q^b$. Return $v$ as the recovered share if
  $v<2^{\ell_0 L_0}$, and reject otherwise.
\end{itemize}

\Needspace{11\baselineskip}
\subsubsection{Authenticating candidates.}
Let $X$ be the transmitted word and $w_j$ the padded packet sent
at index $j$. A candidate $(j,w)\in[P]\times\Sigma^s$ is
\emph{genuine} if $w=w_j$. For a genuine candidate, the check at
$j$ returns $m_j$ regardless of where $w$ occurs in the received word.

The pads hide the hash keys even from a channel that observes $X$.
We analyze exact uniform sampling of the pads, strings $r$, and
filler symbols. The finite tapes of \cref{sec:tape-resize} add only
negligible error to the final bounds.

\begin{lemma}[Simultaneous local authentication]
\label{lem:packet-auth}
Fix a message, the PRF keys, the packet positions, and the random
string $r$ drawn for each packet. Let $\mathcal L$ be a list of at
most $M$ candidates determined by $X$, the packet positions, and
independent coins. Conditional on $X$ and these coins, the probability
that any non-genuine candidate in $\mathcal L$ passes is at most
$M(q^{-d}+2^{-n})$.
\end{lemma}

\begin{proof}
For every choice of the hash keys, the independent uniform pads and
filler make $X$ uniform. Thus conditioning on $X$ and the list's coins
fixes $\mathcal L$ and all the $w_j$ while leaving the hash keys
uniform and independent.

Fix $(j,w)\in\mathcal L$ with $w\ne w_j$. Subtracting $\rho_j$ from
$w_j$ and $w$ gives triples $(r,c,t)$ and $(r',c',t')$, respectively.
Their difference in the product group is already fixed, since
\[
  (r'-r,c'-c,t'-t)=w-w_j.
\]
The message, PRF keys, and $r$ determine $c$. Hence both $(r,c)$ and
$(r',c')$ are fixed, even though $t$ still depends on $H_j$.

If $(r',c')=(r,c)$, the check would require $t'=t$, contradicting
$w\ne w_j$. Otherwise, subtracting the two tag equations shows that
acceptance requires
\[
  H_j(r',c')-H_j(r,c)
  \equiv (t'-t)+F_2(j,r)-F_2(j,r')\pmod{q^d}.
\]
The right-hand side is fixed. By pairwise independence, even given
$H_j(r,c)$, the value $H_j(r',c')$ is uniform on $\{0,\ldots,U-1\}$
for $U=2^{\lceil d\log q\rceil+n}$. At most $\lceil U/q^d\rceil$
values have the required residue, so the probability of acceptance
is at most $\lceil U/q^d\rceil/U\le q^{-d}+2^{-n}$. A union bound
over $\mathcal L$ proves the claim. \qed
\end{proof}

\Needspace{9\baselineskip}
\subsubsection{Decoding.}
The decoder searches short substrings of the received word $Y$ because
edits can shift packet boundaries. Write $Z[I]$ for the substring
of a word $Z$ on an interval $I$.

\begin{enumerate}[label=(\arabic*),leftmargin=1.9em]
  \item \textbf{Find candidates.}
  Reject unless $n-E\le |Y|\le n+E$. For every nonempty interval $I$
  of $Y$ with $s-t_0\le |I|\le s+t_0$, enumerate all $w\in\Sigma^s$
  satisfying
  \[
    d_{\mathrm{edit}}(w,Y[I])\le t_0.
  \]
  Test each $w$ at every index $j\in[P]$. For each successful test,
  keep $(I,j,w)$ together with the returned share $v$.

  \item \textbf{Select a longest chain.}
  A \emph{chain} is a sequence of these triples with strictly increasing
  indices and pairwise disjoint intervals in left-to-right order.
  Distinct indices give distinct evaluation points. Disjoint intervals
  let us count each edit at most once.

  Use the retained triples as vertices, with an edge from $(I,j,w)$
  to $(I',j',w')$ whenever
  $\max I<\min I'$ and $j<j'$. Find a longest path in this acyclic
  graph, breaking ties deterministically. Its vertices form a longest
  chain.

  \item \textbf{Recover the message.}
  Let $l$ be the length of the selected chain. Reject if $l<K_0$.
  Split the $\ell_0L_0$-bit representation of each selected share into
  $\ell_0$ field elements. Use Berlekamp--Welch decoding as in
  \cref{lem:share-recovery} to recover each polynomial from its
  reported evaluations at the selected points $\alpha_j$.
  Reject if decoding fails, if any polynomial has degree at least
  $K_0$, or if it disagrees with more than $\lfloor(l-K_0)/2\rfloor$
  of its $l$ reported evaluations. Otherwise return the coefficient
  bits in message order.
\end{enumerate}

\Needspace{9\baselineskip}
\subsubsection{Enumerating candidates.}
The decoder searches within $t_0$ edits of $Y[I]$. If $Y[I]$ itself
comes from a substring of $X$ by at most $t_0$ edits, every candidate
found there lies within $2t_0$ edits of that substring of $X$.
We will use this larger radius in the robustness proof.

\begin{lemma}[Efficient enumeration]
\label{lem:share-enumeration}
For any word $Z$ of length $O(n)$, we can enumerate in polynomial
time all triples $(I,j,w)$ with $I$ an interval of $Z$, $j\in[P]$,
$w\in\Sigma^s$, and $d_{\mathrm{edit}}(w,Z[I])\le 2t_0$.
\end{lemma}

\begin{proof}
Since $s=O(b)=O(L_0^2)=o(n)$, we have $P\ge n/(2s)$ for all
sufficiently large $n$. Our choice $\epsilon=\delta^{1/4}$ gives
\[
  t_0\le \frac{E}{\epsilon P}
       \le \frac{2s\delta}{\epsilon}
       =2s\delta^{3/4}=o(s).
\]
If $t_0=0$, each interval yields at most one word. Otherwise,
enumerate the edit positions and new symbols as in the proof of
\cref{lem:dense-candidates}. At radius $2t_0$, this takes at most
$2^{O(t_0\log(1+s/t_0)+t_0h)}$ trials per interval. Since
$x\log(1+s/x)$ is increasing for $x>0$,
\[
  \begin{aligned}
    t_0\log(1+s/t_0)+t_0h
      &=O\bigl(s\delta^{3/4}[\log(1/\delta)+h]\bigr)\\
      &=O\bigl(L_0\delta^{1/4}[\log(1/\delta)+1]\bigr)=O(L_0).
  \end{aligned}
\]
Here $s=O(L_0/(h\sqrt{\delta}))$, and the remaining factor
$\delta^{1/4}\log(1/\delta)$ is bounded. Thus each interval takes
polynomial time. There are $O(n^2)$ choices of endpoints and at most
$n$ indices. \qed
\end{proof}

\Needspace{10\baselineskip}
\subsubsection{Entire-ball robustness.}
The decoder builds its list from $Y$, but the same key and encoding
must work for every $Y\in B_E(X)$. We therefore apply
\cref{lem:packet-auth} once, to a list determined by $X$ alone.
The decoder never needs this list.

\begin{lemma}[Shares in a longest chain]
\label{lem:share-chain}
Fix any message $m$. With overwhelming probability over key generation
and encoding, for every $Y\in B_E(X)$, every longest chain has length
at least $(1-\epsilon)P$ and contains at most $\epsilon P$ incorrect
shares. A share $v$ at index $j$ is incorrect if $v\ne m_j$.
\end{lemma}

\begin{proof}
Consider the list
\[
  \mathcal L(X)=
  \bigl\{(j,w)\in[P]\times\Sigma^s:
    d_{\mathrm{edit}}(w,X[J])\le 2t_0
    \text{ for some interval }J\bigr\}.
\]
By \cref{lem:share-enumeration}, $|\mathcal L(X)|\le M$ for a
polynomial $M$ independent of $X$. Let $\mathsf{Bad}$ be the event
that some $(j,w)\in\mathcal L(X)$ with $w\ne w_j$ passes the check
at $j$. Since $d\log q=\omega(\log n)$, \cref{lem:packet-auth} gives
\[
  \Pr_{\Gen,\Enc}[\mathsf{Bad}]
  \le M(q^{-d}+2^{-n})=\negl(n).
\]

Fix a key and encoding outside $\mathsf{Bad}$. Now take any
$Y\in B_E(X)$ and an alignment of cost at most $E$. We count edits
first by the packets in $X$ and then by the selected intervals in $Y$.
In each count, assign each boundary edit to just one side.

\paragraph{Length of the chain.}
The $P$ packets in $X$ correspond to consecutive substrings of $Y$.
Since $(t_0+1)\epsilon P>E$, at most $\epsilon P$ packets incur more
than $t_0$ edits. For each remaining packet $w_j$, the corresponding
substring $Y[I]$ is nonempty because $t_0<s$. The decoder enumerates
$w_j$ at $I$ and accepts it at index $j$. These triples form a chain
of length at least $(1-\epsilon)P$.

\paragraph{Number of incorrect shares.}
Consider any longest chain. Its intervals in $Y$ are disjoint, so
their total cost is at most $E$. Again, at most $\epsilon P$ of them
incur more than $t_0$ edits. For each other triple $(I,j,w)$, let
$X[J]$ be the substring corresponding to $Y[I]$. Its length is
at least $s-2t_0>0$ for all sufficiently large $n$. We have
\[
  d_{\mathrm{edit}}(w,X[J])
  \le
  \underbrace{d_{\mathrm{edit}}(w,Y[I])}_{\le t_0}
  +\underbrace{d_{\mathrm{edit}}(Y[I],X[J])}_{\le t_0}
  \le 2t_0.
\]
The first bound holds by the decoder's search rule and the second
by the cost of $I$. Hence $(j,w)\in\mathcal L(X)$. Since it passed
the check, $w=w_j$ and the returned share is $m_j$, regardless of
where $J$ lies in $X$. Thus at most $\epsilon P$ selected shares
are incorrect. \qed
\end{proof}

\Needspace{9\baselineskip}
\subsubsection{Fixed-string soundness and ordinary pseudorandomness.}
As in \cref{sec:dense-sparse}, the pad suffices for fixed-string
soundness. We use PRF security only for ordinary pseudorandomness.

\begin{lemma}[Fixed-string soundness]
\label{lem:share-soundness}
For every word $Y$ fixed before key generation,
\[
  \Pr_{\Gen}[\Dec(sk,Y)\ne\perp]\le\negl(n).
\]
\end{lemma}

\begin{proof}
Fix $Y$ of admissible length. By \cref{lem:share-enumeration}, the decoder
tests polynomially many candidates, all determined by $Y$ alone.
For a candidate $(j,w)$, fix the key except the last component of
$\rho_j$. This fixes $r$ and $c$. Exactly one value of the remaining
component satisfies the tag equation, so the test passes with
probability at most $q^{-d}$. Returning a message requires at least
one successful test. A union bound gives the claim. \qed
\end{proof}

\Needspace{9\baselineskip}
\begin{lemma}[Ordinary pseudorandomness]
\label{lem:share-pr}
Ordinary pseudorandomness under adaptive chosen-message encoding
queries reduces to ordinary pseudorandomness of the source code
via a single uniform reduction.
\end{lemma}

\begin{proof}
Fix any distinguisher $\mathcal D$ allowed by \cref{def:transformation}.
Its communication bound gives a polynomial bound $S$ on the total
number of packets across its queries. The games differ only in how the
encoder computes $c$ and $t$.
\[
  \begin{array}{@{}l@{\qquad}c@{\qquad}c@{}}
    & c\bmod q^b & t\bmod q^d\\[2pt]
    \text{Game 0} & m_j+F_1(j,r) & F_2(j,r)+H_j(r,c)\\
    \text{Game 1} & m_j+G_1(j,r) & F_2(j,r)+H_j(r,c)\\
    \text{Game 2} & m_j+G_1(j,r) & G_2(j,r)+H_j(r,c)\\
    \text{Game 3} & m_j+U        & V+H_j(r,c)
  \end{array}
\]
Here $G_1,G_2$ are independent random functions with the same input
and output lengths as $F_1,F_2$, sampled once for all queries.
Game~3 draws fresh independent $U\leftarrow\Z_{q^b}$ and
$V\leftarrow\Z_{q^d}$ for every packet.

Game~0 is the real experiment. In Game~3, even given the previous
replies, the pads, and the hash keys, $r$ is uniform, $c$ is uniform
given $r$ and $m_j$, and $t$ is uniform given $(r,c)$. Adding the
pads preserves uniformity. Together with the independent filler,
this gives a fresh uniform word on every query.

Let $p_i$ be the probability that $\mathcal D$ outputs $1$ in Game~$i$.
By a hybrid argument, the ordinary pseudorandomness advantage of
$\mathcal D$ satisfies
\[
  |p_0-p_3|\le |p_0-p_1|+|p_1-p_2|+
  \binom{S}{2}q^{-d}+2S\,2^{-n}.
\]
Until an input $(j,r)$ repeats, both random functions in Game~2
return fresh uniform bits. The last two terms bound the probability
of such a repetition and the statistical error of the two modular
reductions per packet, respectively. Both are negligible since
$q^{-d}=\negl(n)$.

For $i=1,2$, a PRF distinguisher realizes the gap $|p_{i-1}-p_i|$
by using its oracle for the $i$th function. A single reduction
$\mathcal R$ chooses $i$ uniformly and applies \cref{lem:prf} to
that distinguisher. The independent copy in \cref{app:prf-reduction}
uses the same $i$ and query cutoff, so the signed gaps are squared
before averaging and cannot cancel. \qed
\end{proof}

\Needspace{9\baselineskip}
\begingroup
\renewcommand{\proofname}{Proof of \cref{thm:payload}(a)}
\begin{proof}
\leavevmode\par
\noindent\emph{Construction and efficiency.}
\Cref{lem:prf} supplies the two independently keyed PRFs.
By \cref{lem:share-enumeration}, the decoder constructs the graph
in polynomial time. Both the longest path computation and the
recovery algorithm of \cref{lem:share-recovery} are deterministic
and run in polynomial time.

\emph{Entire-ball robustness.}
Fix any message $m$. By \cref{lem:share-chain}, with overwhelming
probability over $\Gen$ and $\Enc$, for every $Y\in B_E(X)$ the
number $P-l$ of missing shares and the number $e'$ of incorrect
shares satisfy
\[
  (P-l)+2e'\le \epsilon P+2\epsilon P
  =3\epsilon P\le P-K_0.
\]
By \cref{lem:share-recovery}, the decoder recovers $m$ for all such $Y$.

\emph{Rate.}
The message contains $K_0\ell_0L_0$ bits. Its rate is
\[
  \frac{K_0\ell_0 L_0}{n\log q}
  =\frac{K_0}{P}\cdot\frac{Ps}{n}\cdot\frac{b}{s}
   \cdot\frac{\ell_0 L_0}{b\log q}
  =1-o(1).
\]
The first two factors tend to one since $\epsilon=o(1)$ and $s=o(n)$.
The third does so since $d=o(b)$, and the last since packing field
elements leaves fewer than $L_0=o(b\log q)$ bits unused per packet.

\emph{Fixed-string soundness and ordinary pseudorandomness.}
These follow from \cref{lem:share-soundness,lem:share-pr},
respectively. \qed
\end{proof}
\endgroup

\Needspace{14\baselineskip}
\subsection{General Deletion and Insertion Budgets}
\label{sec:general-profiles}

We now prove \cref{thm:payload}(b). When the channel can delete most
of the codeword, we can still recover a message by hiding authenticated
shares at random positions, as in the sparse construction of
\cref{sec:dense-sparse}.

\begin{profilesrestated}[General deletion and insertion budgets, restated]
Fix a probability $p\in(0,1)$. The source is a binary secret-key zero-bit
PRC tolerating independent deletions with probability $p$.
For $q,k,i$ as in \cref{sec:edit-channels}, suppose that the length ratio
$R=(n+i)/k$ satisfies $\log R=o(\log q)$.

With explicit-tape access to the source code, a uniform fully black-box
transformation yields a secret-key PRC over $[q]$ of block length $n$
transmitting $n^{1-o(1)}$ message bits. For every message $m$ and
every one-observation channel $\Ch$ making at most $n-k$ deletions
and $i$ insertions,
\[
  \Pr_{\Gen,\Enc,\Ch}\!\left[\Dec(sk,\Ch(X))=m\right]
  \ge 1-\negl(n),
  \qquad X\leftarrow\Enc(sk,m).
\]
The code achieves fixed-string soundness and ordinary pseudorandomness
under adaptive chosen-message encoding queries.
\end{profilesrestated}

\subsubsection{From detection to recovery.}
The sparse construction in \cref{sec:dense-sparse} needed only one
surviving packet. We now need $K_0$ genuine shares at distinct indices.
For a fixed one-observation channel, the candidates enumerated from
$Y=\Ch(X)$ depend only on $X$ and the channel's independent coins.
We can therefore apply \cref{lem:packet-auth} directly to this list.
Once every passing candidate is genuine, any $K_0$ distinct indices
suffice for interpolation.

\Needspace{10\baselineskip}
\begingroup
\renewcommand{\proofname}{Proof of \cref{thm:payload}(b)}
\begin{proof}
Let $\delta_0=1-1/R$, $a=\lceil\log(4R)\rceil$, and
$h=\lceil\log q\rceil$. As shown in \cref{sec:dense-sparse},
$\min\{\delta_0,a/h\}=o(1)$, so we use the same selection rule.

\emph{Dense construction ($\delta_0\le a/h$).}
Along these block lengths, $E=n-k+i=o(n)$. Since
$\mathcal B_{k,i}(X)\subseteq B_E(X)$, part~(a) gives recovery for
every admissible received word with overwhelming probability.
Its rate $1-o(1)$ gives at least $n^{1-o(1)}$ message bits.

\emph{Sparse construction ($\delta_0>a/h$).}
Here $a=o(h)$. We use the parameters of \cref{app:payload-proof},
with $b=d$, $s=3b$, $B=\lceil 8sR\rceil$, and $W=\lceil 8BR\rceil$.
In each block of length $B$, independently embed one authenticated
packet at a fresh uniform subset of $s$ positions. Fill all unused
positions, including the tail, with independent uniform symbols.

The decoder rejects unless $k\le |Y|\le n+i$. It enumerates the
length-$s$ subsequences of each sliding window of length
$\min\{W,|Y|\}$ and tests each candidate at every index.
It rejects if two checks at the same index return different shares
or if fewer than $K_0$ distinct indices remain. Otherwise it interpolates
from the first $K_0$ indices in increasing order and rejects if any
remaining share is inconsistent.

Fix a message. The pads and filler make $X$ uniform for every choice
of packet positions. Thus these positions remain independent and
uniform across blocks given $X$, $Y=\Ch(X)$, and a legal alignment
determined by $(X,Y)$. Since $B\le k/8$ for large $n$,
\cref{lem:good-blocks} gives at least $k/(4B)$ good blocks whose
packets survive independently with probability at least $(4R)^{-s}$
each. The expected number of surviving packets in good blocks is at least
\[
  \frac{k}{4B}(4R)^{-s}\ge 2K_0,
  \qquad
  K_0=\left\lfloor\frac{k}{8B(4R)^s}\right\rfloor.
\]
By a Chernoff bound, fewer than $K_0$ survive with probability at
most $\exp(-K_0/4)$. Each such packet spans at most $W$ positions
in $Y$, so the decoder finds it in a window and obtains a share at
its own index.

As verified in \cref{app:payload-proof}, $K_0=n^{1-o(1)}$,
$q^{-d}=\negl(n)$, and enumeration takes polynomial time.
Thus \cref{lem:packet-auth} rules out any non-genuine passing
candidate except with negligible probability. The decoder recovers
the $K_0\ell_0L_0=n^{1-o(1)}$ message bits by interpolation.

\emph{Fixed-string soundness and ordinary pseudorandomness.}
The proofs of \cref{lem:share-soundness,lem:share-pr} apply to both
constructions. In the sparse case the reduction samples the packet
positions. Each reply in Game~3 remains uniform even given these
positions and all previous replies. \qed
\end{proof}
\endgroup

\begin{remark}[Scope of the recovery guarantees]
For a prescribed total budget $E=o(n)$, part~(a) always uses the
dense construction, even when the rule for separate budgets would
choose the sparse construction (\cref{rem:dense-total-budget}).
For each fixed message, part~(a) guarantees recovery throughout
the edit ball with overwhelming probability. In part~(b), we fix
the channel before sampling the key and encoding, and the channel
chooses its edits after observing $X$. We make no simultaneous claim
for all messages under one key or for adaptive recovery from multiple
encodings under general deletion and insertion budgets.
\end{remark}

\subsection{Parameter Verification for General Edit Profiles}
\label{app:payload-proof}

We complete the proof of \cref{thm:payload}(b) on the sparse branch of
\cref{sec:general-profiles}. We use the notation and authenticated
shares of \cref{sec:high-rate} and the random embedding of
\cref{sec:dense-sparse}. Here the decoder sees a single corrupted
word. We can therefore apply \cref{lem:packet-auth} directly to
the candidates from that word. Once we know that every accepted
share is genuine, it suffices to count how many distinct shares
survive and interpolate from them.

\paragraph{Parameters and encoding.}
Recall that $R=(n+i)/k$, $h=\lceil\log q\rceil$, and
$a=\lceil\log(4R)\rceil$. On this branch $a=o(h)$. Set
\begin{align*}
  b &= d = \left\lfloor\frac{L_0}{96\sqrt{ah}}\right\rfloor,
  & s &= 3b,
  & B &= \lceil 8sR\rceil,\\
  W &= \lceil 8BR\rceil,
  & P &= \left\lfloor\frac{n}{B}\right\rfloor,
  & K_0 &= \left\lfloor\frac{k}{8B(4R)^s}\right\rfloor .
\end{align*}
We have $b\to\infty$, $b\log q=\omega(L_0)$ and
$as=O(L_0\sqrt{a/h})=o(L_0)$. Thus $R,B,(4R)^s=n^{o(1)}$ and
$k\ge n/R$, giving $K_0=n^{1-o(1)}$. The message contains
$K_0\ell_0L_0=n^{1-o(1)}$ bits.
In each of the $P$ length-$B$ blocks, embed the padded packet for that
index in order at an independently chosen uniform $s$-subset of the
positions. Use independent uniform symbols for all other positions,
including the tail.

\paragraph{Decoding.}
Reject unless $k\le |Y|\le n+i$. For each sliding window of $Y$ of
length $\min\{W,|Y|\}$, enumerate its length-$s$ subsequences and
test each candidate at every index as in \cref{sec:high-rate}.
By the enumeration bound in the proof of \cref{lem:sparse-candidates},
each window contributes at most $2^{4as}=n^{o(1)}$ candidates. Keep one share per distinct index, rejecting
conflicts or fewer than $K_0$ distinct indices. Interpolate from the
first $K_0$ indices in increasing order and check all remaining shares
for consistency, rejecting on failure.

\paragraph{One-observation robustness.}
Fix the message. The pads and filler make the transmitted word $X$
uniform for every choice of the embedding subsets. Condition on $X$,
the received word $Y$, and a canonical legal alignment determined
by $(X,Y)$. The embedding subsets remain independent and uniform.
Since $B\le k/8$ for sufficiently large $n$, \cref{lem:good-blocks}
gives at least $k/(4B)$ good blocks. In each good block, all $s$
packet positions survive with probability at least $(4R)^{-s}$,
independently across good blocks. Since the corresponding substring
of $Y$ has length at most $W$, the decoder enumerates every such
surviving packet. The expected number of surviving packets in these
blocks is at least $2K_0$.
By a Chernoff bound, fewer than $K_0$ survive with probability at most
$\exp(-K_0/4)=\negl(n)$.

For this single observation, the candidate list depends only on $X$
and the channel's independent coins. By \cref{lem:packet-auth},
except with negligible probability every accepted candidate is genuine
for its claimed index. The surviving packets therefore give enough
distinct correct shares for unique interpolation.
The fixed-string soundness and ordinary pseudorandomness arguments
in \cref{sec:high-rate} apply unchanged, since the candidate list has
polynomial size and $q^{-d}=\negl(n)$. This completes
\cref{thm:payload}(b). \qed